\documentclass[runningheads]{llncs}
\usepackage{amsmath,amssymb,amsfonts,mathtools,bm}
\usepackage{graphicx,array,tabularx,booktabs,multirow}
\usepackage[dvipsnames]{xcolor}
\usepackage{tikz}
\usetikzlibrary{arrows.meta,positioning,calc}
\definecolor{figink}{HTML}{1C3851}
\definecolor{figteal}{HTML}{006962}
\definecolor{figgold}{HTML}{934311}
\definecolor{figgray}{HTML}{586676}
\tikzset{
 diagram/.style={x=1cm,y=-1cm,>=Stealth,font=\sffamily\footnotesize,
   text=figink,outer sep=0pt,inner sep=0pt,line cap=round,line join=round},
 flow/.style={->,draw=figink,line width=.57pt,>={Stealth[length=1.65mm,width=1.22mm]}},
 skip/.style={flow,draw=figgray,line width=.5pt},
 block/.style={draw=figink!78,fill=figink!4,line width=.52pt,rounded corners=1.6pt,
    minimum height=5.8mm,align=center,inner xsep=2.5pt},
 att/.style={block,draw=figteal!85,fill=figteal!6},
 ffn/.style={block,draw=figgold!85,fill=figgold!6},
 plus/.style={circle,draw=figink,fill=white,line width=.55pt,minimum size=4.8mm,inner sep=0pt},
 heading/.style={font=\sffamily\bfseries\footnotesize,text=figink},
 detail/.style={font=\sffamily\scriptsize,text=figgray,align=center},
 linepanel/.style={rounded corners=3pt,draw=figink!40,line width=.48pt},
 dotpoint/.style={circle,fill=figink,inner sep=1.05pt}
}

\usepackage[ruled,vlined,linesnumbered]{algorithm2e}
\usepackage{lineno}
\usepackage{url}
\definecolor{ink}{RGB}{26,51,71}
\definecolor{sea}{RGB}{0,97,99}
\definecolor{rust}{RGB}{146,61,16}
\usepackage[colorlinks=true,linkcolor=ink,citecolor=sea,urlcolor=sea,bookmarksnumbered=true,
  pdftitle={Full Parameter Extraction on Multilayer Transformers with Discrete Token-ID Inputs},
  pdfauthor={Zirui Chen, Jiaqi Zheng, Shi Tang, Xiaoyang Dong}]{hyperref}
\AtBeginDocument{\def\doi#1{\url{https://doi.org/#1}}}
\allowdisplaybreaks[2]
\newcommand{\R}{\mathbb R}
\newcommand{\C}{\mathbb C}
\newcommand{\co}{\mathcal O}
\newcommand{\Dbl}{\mathcal D}
\newcommand{\one}{\mathbf 1}
\DeclareMathOperator{\diag}{diag}
\DeclareMathOperator{\rank}{rank}
\DeclareMathOperator{\col}{col}
\DeclareMathOperator{\SiLU}{SiLU}
\newcommand{\ov}[1]{\overline{#1}}
\newcommand{\ii}{\mathrm i}
\newcommand{\eps}{\epsilon}
\SetAlFnt{\small}
\SetAlCapFnt{\small}
\SetAlCapNameFnt{\small\bfseries}
\DontPrintSemicolon

\begin{document}
\raggedbottom
\title{Full Parameter Extraction on Multilayer Transformers with Discrete Token-ID Inputs}
\author{Zirui Chen\inst{1} \and
Jiaqi Zheng\inst{1} \and
Shi Tang\inst{2} \and
Xiaoyang Dong\inst{1}}
\authorrunning{Z. Chen et al.}

\institute{Tsinghua University, Beijing, P. R. China \\
\email{$\{$chenzr25, zhengjq23$\}$@mails.tsinghua.edu.cn}, \email{xiaoyangdong@tsinghua.edu.cn}\\
\and
Shandong University, Qingdao, P. R. China \\
\email{shi.tang@mail.sdu.edu.cn}
}
\titlerunning{Multilayer Transformer Extraction with Discrete Token-ID Inputs}

\maketitle

\begin{abstract}
We present a full-parameter extraction attack that achieves high-precision numerical recovery on known-architecture Llama-2-style decoders---comprising token embeddings, sequential attention and feed-forward network (FFN) blocks, and an untied readout---by submitting only discrete token-ID sequences and observing full last-position logits. To the best of our knowledge, this is the first end-to-end extraction of all effective parameters of a multilayer Transformer with discrete token-ID inputs. Prior discrete-token attacks recovered only partial components, whereas existing full-stack extractions required continuous post-embedding vector inputs.

Our key mechanism is \emph{prefix dilution}: repeating a background token forces all prefix states to coincide at every block, so a lag-one replacement injects an $O(1/n)$ perturbation without continuous control. For any fixed depth $L$ and $H$ heads per block, we prove that adjacent-length differences isolate a mixture of $LH$ rotary head profiles with $O(n^{-1})$ error, each traversing its ordered SwiGLU FFN suffix. Combining spectral separation, block assignment, an $\epsilon$-anchored readout metric, iterative SwiGLU peeling, and coupled refinement reconstructs the full decoder in one common orthogonal basis.

We evaluate nine randomly initialized width-$64$ decoders in float64 precision---three at each depth $L\in\{2,3,6\}$---recovering all effective parameters with worst block-level relative Frobenius errors of $1.80\times 10^{-8}$, $3.02\times 10^{-8}$, and $7.49\times 10^{-8}$, held-out relative logit errors below $3.7\times 10^{-9}$, and $100\%$ top-1 agreement across all $88{,}776$ main test positions. In particular, each six-block model is extracted using $2^{20.47}$ distinct queries (worst single head--band error $1.70\times 10^{-7}$), matching top-1 predictions on all $1{,}280$ unseen short sequences and all $12{,}288$ positions of three long sequences.

\keywords{Model extraction \and Transformer \and Token-ID input \and RoPE \and RMSNorm \and SwiGLU}
\end{abstract}

\section{Introduction}\label{sec:intro}

Cryptanalytic model extraction aims to recover a functionally equivalent parameterization of a black-box neural network purely from input--output queries~\cite{Tramer,CJM}. Since Carlini, Jagielski, and Mironov~\cite{CJM} first cast this problem as a differential cryptanalytic attack, extraction techniques have progressed from fully-connected and convolutional neural networks~\cite{Canales24,Foerster24,Liu26,Asselineau26,Chen26} to attention layers and modern autoregressive Transformer decoders~\cite{CarliniHead,Bhattamishra,WangMHA,KimMHA,LinMulti,LinDeep,ShenPythia,Tang,Gemma,GLU,LoRA}. Unlike continuous-domain networks, however, the discrete language-model interface studied here is fundamentally asymmetric: inputs are discrete sequences of integer token IDs mapped through a secret embedding table, transformed across a stack of $L$ serial Transformer blocks---each consisting of a pre-normalized multi-head attention sublayer followed by a feed-forward network (FFN) sublayer with residual connections (Fig.~\ref{fig:architecture})---and observed through our assumed oracle returning full final-position logits behind an unknown readout projection. Because standard differential and scaling probes rely on injecting arbitrary continuous perturbations into the residual space, a sharp boundary persists in existing Transformer extraction literature depending on where the adversary injects queries:

\begin{itemize}
\item \textbf{Discrete token-ID queries have achieved only partial recovery.}
Carlini et al.~\cite{CarliniHead} recovered the vocabulary output projection up to a change of basis from score queries. Ma et al.~\cite{Gemma} recovered the subspace of a tied readout and constrained the effective output head via final RMS normalization, recovering selected single-layer channels or decay spectra under extra controls. When a public base model is available, Che et al.~\cite{LoRA} recovered low-rank LoRA adapter updates across layers. None of these methods jointly recovers an unknown input embedding table, all intermediate Transformer blocks, and an independent output readout.

\item \textbf{Full-stack Transformer extraction has relied on continuous vector inputs.}
Every prior full-stack extraction attack we are aware of assumes the adversary can supply arbitrary real vectors after embedding lookup. Lin et al.~\cite{LinMulti,LinDeep} recovered attention and SwiGLU projections across multilayer stacks from final residual vectors; Shen et al.~\cite{ShenPythia} recovered the six-block backbone of Pythia-14M under a continuous-input interface; and Tang and Wang~\cite{Tang} recovered GPT-2 from last-position logits while retaining continuous input control. Restricting the interface to discrete token IDs removes this entire class of continuous perturbation primitives.
\end{itemize}

\paragraph{Our Main Result.}
To the best of our knowledge, this paper gives the \emph{first end-to-end full parameter recovery of a multilayer Transformer from discrete token-ID inputs and last-position logits alone}. Given the known architecture of a bias-free, untied $L$-block Llama-2-style decoder (Fig.~\ref{fig:architecture}), we recover the unknown input embedding table, every rotary attention head and SwiGLU FFN assigned to its exact block, and the independent readout projection---all in a single common orthogonal basis. We demonstrate end-to-end numerical recovery on nine randomly initialized width-$64$ decoders---three at each depth $L \in \{2, 3, 6\}$---exporting same-shape checkpoints with up to $24$ attention heads, $1{,}056$ SwiGLU neurons, and $334{,}656$ stored scalars (including the absorbed normalization gains fixed to unity). Throughout, \emph{full} refers to numerical recovery of every effective parameter group up to exact functional symmetries (Sect.~\ref{sec:gauge}).

\subsection{Challenges in Discrete Multilayer Extraction}\label{sec:intro-challenges}

Moving from continuous residual-stream inputs to discrete token IDs on an $L$-block untied decoder (Fig.~\ref{fig:architecture}) breaks prior extraction primitives in four coupled ways:

\begin{enumerate}
\item \textbf{Loss of continuous input control.}
FCN attacks~\cite{CJM} rely on small perturbations ($x+\delta$) for finite differences, while RMSNorm-based Transformer attacks~\cite{LinMulti,LinDeep,GLU} rely on large-norm scaling ($\lambda x$, $\lambda\gg 1$), directional stencils, and antipodal queries ($-x$) to decouple layers. A discrete vocabulary only selects which secret embedding row $x$ to invoke---giving no access to $x+\delta$, $\lambda x$, or $-x$.

\item \textbf{Double-ended opacity behind unknown $E$, RMSNorm, and untied $W$.}
Continuous-input attacks~\cite{LinMulti,LinDeep,Tang} anchor both ends to known input coordinates. Under a discrete untied interface, $E$ hides all input coordinates, final RMSNorm discards residual norms up to $\eps$, and $W$ hides an unknown invertible map. Recovering $\col W$~\cite{CarliniHead} still leaves the residual basis unaligned and terminal radii unknown; even knowing a full-column-rank $W$ (which would recover $N(x^L)=W^+\co(s)$ and $x^L$ via~\eqref{eq:norm}) leaves the untied input table $E$ undetermined (unlike tied settings~\cite{Gemma}).

\item \textbf{Separating and ordering $LH$ co-frequency heads.}
Continuous-input attacks use large-norm scaling, short-sequence Jacobians, and antipodal differences to separate heads by rank and read out exact binary layer precedence~\cite{LinMulti,LinDeep}. Without these primitives, every discrete sequence mixes all $LH$ heads ($8,12,24$ at $L=2,3,6$) sharing the identical RoPE frequency schedule, preventing direct separation from linear frequency peaks or direct block ordering.

\item \textbf{Entangled serial SwiGLU FFNs.}
Continuous scaling forces all $L$ FFNs onto a common normalized input, tangential derivatives separate $m>d$ overlapping neurons, and antipodal pairs $(z,-z)$ split even quadratic terms from gate-identifying odd terms~\cite{LinMulti,LinDeep,GLU}. Under discrete IDs, each FFN acts on an unknown serially transformed state, only their sum reaches the readout, and neither continuous derivatives nor $-z$ queries are available.
\end{enumerate}

\subsection{Our Contributions}\label{sec:intro-contrib}

\paragraph{Prefix Repetition as a Discrete Control Variable.}
To regain fine-grained perturbation control without continuous vectors, we vary the \emph{repetition count} $n$ of a single background token $a$ in causal sequences $a^n b$ and $a^{n-1}cb$. Because every prefix position in $a^n$ attends only to identical tokens, causal softmax averages identical value vectors regardless of rotary phases, forcing all prefix positions to share the exact same residual state at every block (Lemma~\ref{lem:prefix}). The terminal token $b$---and any single replacement token $c$ at lag one---therefore carries attention weight $O(1/n)$. Incrementing $n$ by one adds a single new relative lag to each head's softmax denominator, shifting the output by $O(1/n^2)$ along that head's value contrast while encoding its rotary score at lag $n$.

Crucially, depth leaves two distinct signatures on these discrete probes. First, in Block~1 the terminal query for $b$ depends solely on $b$ and is independent of the repeated background $a$, whereas deeper blocks receive states already shifted and transformed by earlier blocks. Second, at leading order a perturbation injected by attention in block $\ell$ bypasses all later attention sublayers along the residual branch and traverses only the ordered FFN suffix from block $\ell$ through block $L$ (Eq.~\eqref{eq:paths}); empirically, across our tested models, earlier heads traversing more FFN Jacobians exhibit stronger output-subspace variation across token pairs $(a,b)$ (cf.\ Remark~\ref{rem:block-assign}).

Building on this insight, our contributions span three methodological components and an extensive end-to-end empirical evaluation:

\begin{itemize}
\item \textbf{Fixed-Depth Asymptotic Response (Sect.~\ref{sec:probes}, Appendix~\ref{app:signal-setup}).}
For any fixed depth $L$, we derive the limiting terminal-grid recursion as $n\to\infty$ and prove Theorem~\ref{thm:response}, giving a unified $O(n^{-1})$ expansion for baseline sweeps $a^n b$ and lag-one replacements $a^{n-1}cb$. Crucially, we prove that not only the remainder ($\|u_n\|=O(n^{-2})$) but also its \emph{adjacent difference} ($\|u_n-u_{n-1}\|=O(n^{-3})$) is controlled, so rescaling adjacent differences by $n(n+1)$ isolates a shared mixture of $LH$ head profiles with $O(n^{-1})$ truncation error.

\item \textbf{Scalable Spectral Separation and Block Assignment (Sect.~\ref{sec:heads}, Appendix~\ref{app:masked-spectra}).}
Softmax exponentiation creates intermodulation frequencies whose amplitudes factor multiplicatively per head. Beyond an $8\times 8$ pencil at $L=2$, we separate $12$ and $24$ co-frequency heads at $L=3,6$ via rank-one $2\times 2$ minors on a collision-free masked spectral array. At $L=6$, the mask supplies at most $267$ independent constraints on $300$ symmetric coordinates (leaving a kernel of dimension $\ge 33$, i.e., $\ge 9$ spurious directions); lifting to a \emph{third-order symmetric tensor} built from measured features filters these spurious directions empirically. We then match heads via augmented output subspaces, calibrate lag-one scores via a Schur-product kernel identity (Proposition~\ref{prop:diag}), and assign blocks via Block-1 rank-one factorization (Property~\ref{prop:rankone}), output-subspace drift, and sequential input-consistency checks.

\item \textbf{Untied Readout Geometry, SwiGLU Peeling, and Coupled Refinement (Sects.~\ref{sec:geometry}--\ref{sec:refine}).}
Given relative terminal radii, the stabilizer $\eps > 0$ yields a linear metric system (Proposition~\ref{prop:metric}) locking the untied readout $W$ and all terminal grid states into one global orthogonal basis, enabling recovery of $E$, its origin, and cumulative attention shifts. Double-centering isolates the summed $L$ FFN updates, which we decompose via serial quadratic grid regression, joint symmetric slice factorization, dual-gate odd-part identification, and iterative \emph{full-nonlinear} residual peeling with adaptive block penalties. Finally, matrix-free coupled grid refinement and pooled multi-pair attention solves resolve even the slowest rotary bands.
\end{itemize}

\paragraph{End-to-End Experiments (Sect.~\ref{sec:eval}, Appendix~\ref{app:evidence}).}
We validate our complete end-to-end extraction on nine randomly initialized width-$64$ decoders in float64 precision---three at each depth $L \in \{2, 3, 6\}$---using last-position logits. Table~\ref{tab:overview} summarizes model sizes, distinct query budgets ($2^{25.19}$ under the dense two-block protocol vs.\ $2^{20.34}$--$2^{20.47}$ under the compact multilayer protocol, a $>26\times$ reduction across protocols), and worst-case parameter and held-out logit errors across all depths. In every case we export a same-shape executable checkpoint (with its $2L+1$ absorbed RMSNorm gain vectors fixed to unity, e.g., $832$ unit gain entries among the $334{,}656$ stored scalars at $L=6$), achieving $100\%$ top-1 agreement across all $88{,}776$ ordinary, short, small-margin, and long-sequence test positions in Table~\ref{tab:logits}. Replays and additional two-block trials under evolving solver versions are reported separately in Appendix~\ref{app:evidence}.

\begin{table}[!htbp]
\caption{Overview of the nine end-to-end reconstructions (three models per depth $L \in \{2, 3, 6\}$). Head, neuron, stored scalar, and distinct query counts are per model (exact ledgers in Appendix~\ref{app:ev-ledger}). Parameter errors are the worst block-level relative Frobenius errors over the three models at each depth (worst individual head--band error at $L=6$ is $1.70\times 10^{-7}$); logit errors show the range on ordinary ($L=2$) or unseen short ($L=3,6$) held-out sequences. The two-block runs use the dense protocol and the deeper runs use the compact protocol.}\label{tab:overview}
\centering\small
\begin{tabular*}{\linewidth}{@{\extracolsep{\fill}}lrrr@{}}
\toprule
 & $L=2$ & $L=3$ & $L=6$\\
\midrule
Models evaluated & 3 & 3 & 3\\
Attention heads ($LH$) & 8 & 12 & 24\\
SwiGLU neurons ($Lm$) & 352 & 528 & 1,056\\
Stored scalars (incl.\ gains) & 133,440 & 183,744 & 334,656\\
Distinct queries & $2^{25.19}$ & $2^{20.34}$ & $2^{20.47}$\\
\midrule
Input embedding $E$ & $6.90\times10^{-10}$ & $4.78\times10^{-11}$ & $1.03\times10^{-11}$\\
Untied readout $W$ & $4.89\times10^{-13}$ & $1.01\times10^{-12}$ & $2.46\times10^{-12}$\\
Worst block rotary $M^{QK}$ & $1.80\times10^{-8}$ & $3.02\times10^{-8}$ & $7.49\times10^{-8}$\\
Worst block value--output $P=OV$ & $3.00\times10^{-9}$ & $5.50\times10^{-9}$ & $1.26\times10^{-8}$\\
Held-out logit error ($\times 10^{-9}$) & $1.615$--$1.703$ & $1.893$--$1.953$ & $3.654$--$3.680$\\
\bottomrule
\end{tabular*}
\end{table}

\subsection{Relation to Prior Work}\label{sec:intro-related}

Table~\ref{tab:oracles} contrasts our threat model and coverage with prior Transformer extraction literature, highlighting the distinction between recovering a residual stack under continuous inputs and recovering the \emph{complete} decoder---including unknown embeddings and an untied readout---from discrete token IDs.

\begin{table}[!ht]
\caption{Comparison of query interfaces and recovered parameters across Transformer extraction works (up to functional symmetries). ``Vectors'' denotes freely chosen continuous inputs injected after token embedding lookup.}\label{tab:oracles}
\centering\small
\renewcommand{\arraystretch}{1.07}
\setlength{\tabcolsep}{3pt}
\begin{tabularx}{\linewidth}{@{}l l l >{\raggedright\arraybackslash}X@{}}
\toprule
Work & Input & Observation & Recovered parameters\\
\midrule
Carlini et al.~\cite{CarliniHead} & Token IDs & Scores & \textbf{Partial.} Output projection up to a change of basis.\\
Ma et al.~\cite{Gemma} & Token IDs & Scores & \textbf{Partial.} Tied readout subspace or effective head; selected channels or decay spectra with extra controls.\\
Che et al.~\cite{LoRA} & Token IDs & Log probs. & \textbf{Partial.} LoRA updates to a known public base model.\\
\midrule
Lin et al.~\cite{LinMulti} & Vectors & Residual & \textbf{Full residual stack.} Attention and SwiGLU projections in all blocks.\\
Lin et al.~\cite{LinDeep} & Vectors & Residual & \textbf{Full residual stack.} Ordered attention and FFN projections.\\
Shen et al.~\cite{ShenPythia} & Vectors & Residual & \textbf{Full residual stack.} All six Pythia-14M blocks.\\
Tang and Wang~\cite{Tang} & Vectors & Last logits & \textbf{Full post-lookup GPT-2.} Position vectors, all blocks, and vocabulary readout.\\
\midrule
\textbf{This work} & Token IDs & Last logits & \textbf{Full decoder.} Unknown embeddings, all attention heads and FFNs, and an untied readout.\\
\bottomrule
\end{tabularx}
\end{table}

While we adopt the logit subspace projection of Carlini et al.~\cite{CarliniHead} as our initial coordinate reduction, linking those output coordinates back to the untied input table $E$ requires tracking how a repeated background token shifts the terminal response. Likewise, inside each FFN we leverage the same even--odd GLU identity exploited by Shi and Fu~\cite{GLU} via antipodal pairs $(z,-z)$, but without ever querying $-z$: we infer the even quadratic map across the discrete terminal grid and separate layers via their serial input shifts.

Closest to our probing mechanism, a recent line of work extracts isolated softmax attention layers and single-layer ReLU blocks from continuous vector queries and scalar outputs. Bhattamishra et al.~\cite{Bhattamishra} recover single-head attention via length-two sigmoid inversion and establish the non-identifiability of raw multi-head parameters, which Wang et al.~\cite{WangMHA} and Kim et al.~\cite{KimMHA} resolve by targeting canonical multi-head representatives via \emph{repeated-token queries} (pairing one perturbed vector $z + ta$ with $s$ copies of $z$). Without positional encoding, all $s$ copies share the same score, yielding an exact rational function of $s$ solvable by short-sequence interpolation and root-finding, while continuous probes align heads across queries. Under RoPE, however, each lag $j=1,\ldots,n$ introduces a distinct rotary phase that breaks this rational structure; our adjacent-length differences instead cancel the prefix sum and exploit the resulting rotary intermodulation spectrum to separate up to $24$ heads across six pre-RMSNorm SwiGLU blocks using discrete token IDs alone.

\section{Preliminaries: Model, Symmetries, and Recovery Criterion}\label{sec:model}

This section formalizes the $L$-block Llama-2-style architecture in algebraic form, lists the functional symmetries used for evaluation, and states our adversarial goals and assumptions. All notations are summarized in Table~\ref{tab:notations} in Appendix~\ref{app:insertion}.

\subsection{Architecture and Algebraic Formulation}\label{sec:model-arch}

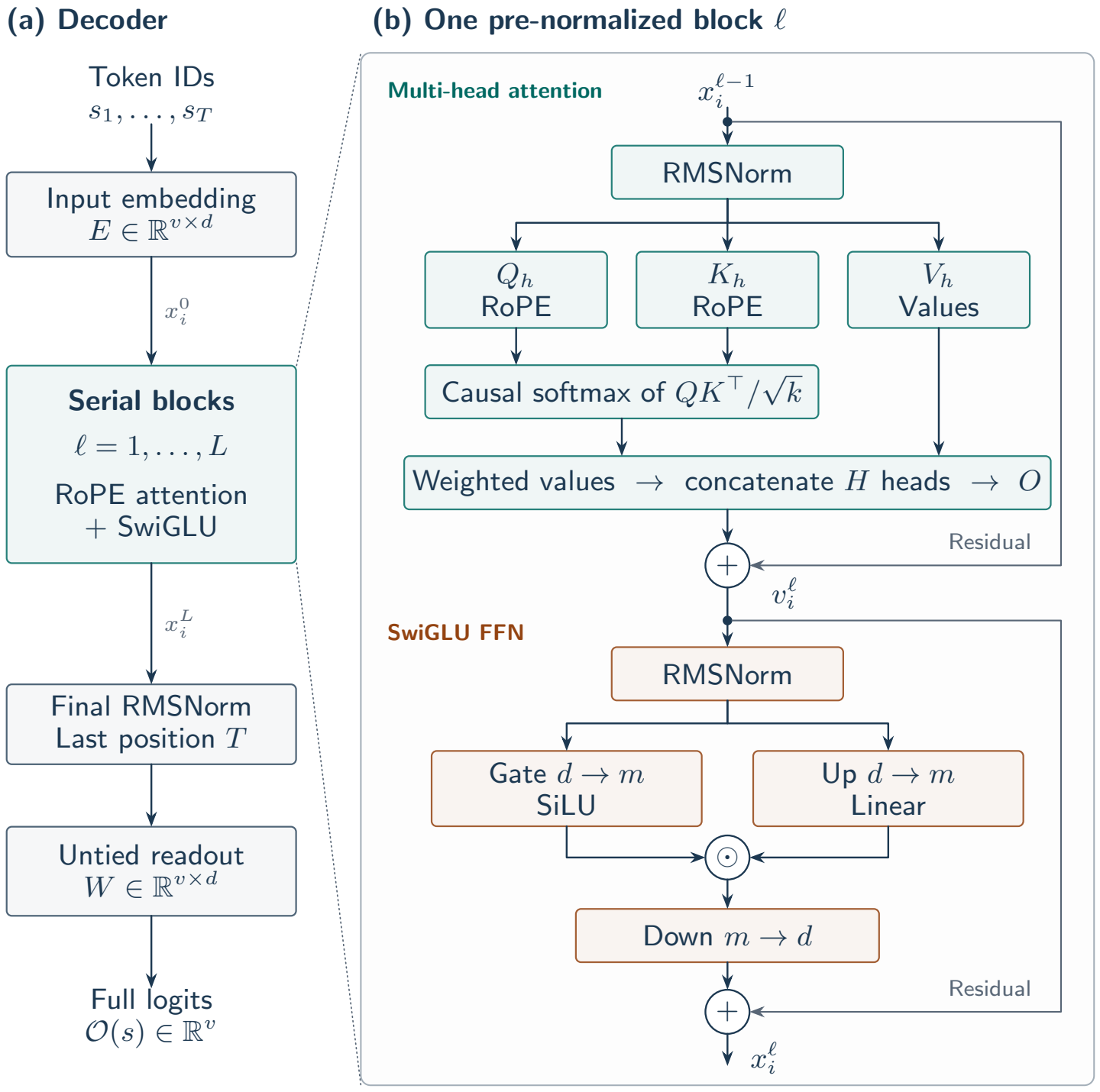
\begin{figure}[!htbp]
\centering
\resizebox{0.78\linewidth}{!}{\begin{tikzpicture}[diagram]
\node[heading,anchor=west] at (0,0) {(a) Decoder};
\node[heading,anchor=west] at (3.98,0) {(b) One pre-normalized block $\ell$};
\draw[linepanel,fill=figink!1] (3.86,.34) rectangle (11.84,11.58);
\node[align=center] (ids) at (1.58,.8) {Token IDs\\[-1pt]$s_1,\ldots,s_T$};
\node[block,minimum width=3.15cm,minimum height=9.2mm] (emb) at (1.58,2.1)
 {Input embedding\\[-1pt]$E\in\mathbb{R}^{v\times d}$};
\node[att,minimum width=3.15cm,minimum height=2.15cm] (stack) at (1.58,4.82)
 {\textbf{Serial blocks}\\[3pt]$\ell=1,\ldots,L$\\[4pt]RoPE attention\\[-1pt]$+$ SwiGLU};
\node[block,minimum width=3.15cm,minimum height=8.7mm] (normf) at (1.58,7.65)
 {Final RMSNorm\\[-1pt]Last position $T$};
\node[block,minimum width=3.15cm,minimum height=9.7mm] (read) at (1.58,9.25)
 {Untied readout\\[-1pt]$W\in\mathbb{R}^{v\times d}$};
\node[align=center] (out) at (1.58,10.85) {Full logits\\[-1pt]$\mathcal O(s)\in\mathbb{R}^{v}$};
\draw[flow] (ids)--(emb);
\draw[flow] (emb)--node[right=4pt,detail] {$x_i^0$} (stack);
\draw[flow] (stack)--node[right=4pt,detail] {$x_i^L$} (normf);
\draw[flow] (normf)--(read);
\draw[flow] (read)--(out);
\draw[figgray,densely dotted] (3.16,3.745)--(3.86,.34) (3.16,5.895)--(3.86,11.58);
\node[detail,anchor=west,text=figteal] at (4.15,.74) {\textbf{Multi-head attention}};
\node (x) at (7.85,.75) {$x_i^{\ell-1}$};
\node[dotpoint] (fork1) at (7.85,1.09) {};
\node[att,minimum width=2.52cm] (n1) at (7.85,1.64) {RMSNorm};
\draw[flow] (x)--(n1);
\node[att,minimum width=1.98cm,minimum height=8.3mm] (qq) at (5.55,2.92) {$Q_h$\\[-1pt]RoPE};
\node[att,minimum width=1.98cm,minimum height=8.3mm] (kk) at (7.85,2.92) {$K_h$\\[-1pt]RoPE};
\node[att,minimum width=1.98cm,minimum height=8.3mm] (vv) at (10.15,2.92) {$V_h$\\[-1pt]Values};
\foreach \b in {qq,kk,vv}{\draw[flow] (n1.south)--(7.85,2.19)-|(\b.north);}
\node[att,minimum width=4.28cm] (soft) at (6.7,4.03) {Causal softmax of $QK^\top/\sqrt{k}$};
\draw[flow] (qq.south)--(qq.south|-soft.north);
\draw[flow] (kk.south)--(kk.south|-soft.north);
\node[att,minimum width=6.58cm] (mix) at (7.85,5.02) {Weighted values $\ \to\ $ concatenate $H$ heads $\ \to\ O$};
\draw[flow] (soft.south)--(soft.south|-mix.north);
\draw[flow] (vv.south)--(vv.south|-mix.north);
\node[plus] (sum1) at (7.85,5.92) {$+$};
\draw[flow] (mix)--(sum1);
\draw[skip] (fork1)--(11.48,1.09)|-(sum1.east);
\node[detail,anchor=east] at (11.16,5.66) {Residual};
\node[dotpoint] (fork2) at (7.85,6.52) {};
\node[anchor=west] at (8.33,6.22) {$v_i^\ell$};
\node[detail,anchor=west,text=figgold] at (4.15,6.65) {\textbf{SwiGLU FFN}};
\node[ffn,minimum width=2.52cm] (n2) at (7.85,7.1) {RMSNorm};
\draw[flow] (sum1)--(n2);
\node[ffn,minimum width=2.94cm,minimum height=8.2mm] (gate) at (6.1,8.35) {Gate $d\to m$\\[-1pt]SiLU};
\node[ffn,minimum width=2.94cm,minimum height=8.2mm] (up) at (9.6,8.35) {Up $d\to m$\\[-1pt]Linear};
\foreach \b in {gate,up}{\draw[flow] (n2.south)--(7.85,7.64)-|(\b.north);}
\node[plus] (prod) at (7.85,9.1) {$\odot$};
\draw[flow] (gate.south)|-(prod.west);
\draw[flow] (up.south)|-(prod.east);
\node[ffn,minimum width=3.3cm] (down) at (7.85,9.95) {Down $m\to d$};
\draw[flow] (prod)--(down);
\node[plus] (sum2) at (7.85,10.78) {$+$};
\draw[flow] (down)--(sum2);
\draw[skip] (fork2)--(11.48,6.52)|-(sum2.east);
\node[detail,anchor=east] at (11.16,10.52) {Residual};
\draw[flow] (sum2)--(7.85,11.37);
\node[anchor=west] at (8.1,11.28) {$x_i^\ell$};
\end{tikzpicture}}
\caption{Architecture of the $L$-block causal Llama-2-style decoder. (a)~Complete forward computation through $L$ serial blocks to the last-position readout $\co(s)\in\R^v$. (b)~Internal structure of pre-normalized block $\ell$, applying multi-head RoPE attention followed by a SwiGLU FFN with residual connections.}\label{fig:architecture}
\end{figure}

Write $[v] = \{0, \ldots, v-1\}$ for the discrete token vocabulary. We study a dense, bias-free $L$-block causal decoder following Llama~2~\cite{Llama}, comprising multi-head self-attention with rotary positional embeddings (RoPE)~\cite{RoPE}, pre- and final root-mean-square layer normalization (RMSNorm)~\cite{RMS}, SwiGLU feed-forward networks~\cite{SwiGLU}, and independent (untied) input embedding and output readout tables (Figure~\ref{fig:architecture}). All evaluated instances use vocabulary size $v=256$, residual width $d=64$, $H=4$ attention heads of dimension $k=16$ (so $Hk=d$ with even $k$), and SwiGLU intermediate width $m=176$. Depth $L$ counts complete blocks in forward order ($\ell=1,\ldots,L$), giving $L$ attention sublayers and $L$ FFN sublayers, each with independent parameters.

\begin{definition}[RMS Normalization and Gain Absorption]\label{def:rmsnorm}
For any column vector $x \in \R^d$ and stabilizer $\eps = 10^{-5}$, the RMS radius $r(x)$ and normalized state $N(x)$ are
\begin{equation}\label{eq:norm}
 r(x)=\sqrt{x^\top x/d+\eps},\qquad N(x)=x/r(x).
\end{equation}
Each RMSNorm layer multiplies $N(x)$ by a learned diagonal gain vector. Because every normalization is immediately followed by linear maps, we absorb each diagonal gain into every immediately downstream linear map throughout our analysis. Under this convention, all $2L+1$ gain vectors in a recovered checkpoint are fixed to unity without loss of generality.
\end{definition}

Let $E_t \in \R^d$ denote the input embedding of token ID $t \in [v]$ (the transpose of row $t$ of $E \in \R^{v \times d}$), and let $W \in \R^{v \times d}$ denote the independent readout matrix. Given an input sequence $s = (s_1,\ldots,s_T)$, the initial residual vector at position $i$ is $x_i^0 = E_{s_i}$.

\begin{definition}[Rotary Multi-Head Attention in Bilinear Form]\label{def:attn}
Within block $\ell \in \{1,\ldots,L\}$, let $Z_i = N(x_i^{\ell-1})$ denote the pre-attention normalized state at position $i$. For head $h \in \{1,\ldots,H\}$, the linear maps $Q_{\ell h}, K_{\ell h}, V_{\ell h} \in \R^{k \times d}$ and $O_{\ell h} \in \R^{d \times k}$ define the rank-at-most-$k$ value--output product $P_{\ell h} = O_{\ell h} V_{\ell h} \in \R^{d \times d}$. Grouping consecutive rows $(2p, 2p+1)$ ($0 \le p < k/2$, zero-based) into complex column vectors $q_p = (Q_{\ell h})_{2p,:}^\top + \ii (Q_{\ell h})_{2p+1,:}^\top$ and $\kappa_p = (K_{\ell h})_{2p,:}^\top + \ii (K_{\ell h})_{2p+1,:}^\top$, the rotary attention score at relative lag $j = i - t \ge 0$ is the real part of a complex bilinear sum:
\begin{align}
 M_{\ell hp}^{QK}&=q_p\ov{\kappa_p}^{\,\top}/\sqrt{k},
 &\omega_p&=10000^{-2p/k},\quad 0\leq p<k/2,\nonumber\\
 s_{\ell h}(z,w;j)&=\Re\sum_{p=0}^{k/2-1}
             e^{\ii \omega_p j}\,z^\top M_{\ell hp}^{QK}w .
 \label{eq:score}
\end{align}
With causal masking over $t \le i$, the attention weights and post-attention residual state are
\begin{align}
 \alpha_{\ell h,it}&=\frac{\exp s_{\ell h}(Z_i,Z_t;i-t)}
                           {\sum_{u\leq i}\exp s_{\ell h}(Z_i,Z_u;i-u)},&
 v_i^\ell&=x_i^{\ell-1}+\sum_{h=1}^H
                P_{\ell h}\sum_{t\leq i}\alpha_{\ell h,it}Z_t .
 \label{eq:attn}
\end{align}
\end{definition}

Defining the lag as $j = i - t$ fixes every rotary phase sign unambiguously. Below, we reserve a three-argument scalar notation $K_{\ell h}(b,t;j)$ for exponentiated scores to distinguish them from the key projection matrix $K_{\ell h}$.

\begin{definition}[SwiGLU Sublayer and Untied Readout]\label{def:ffn}
For $\sigma(t) = (1+e^{-t})^{-1}$ and $\SiLU(t) = t\sigma(t)$, the SwiGLU map $F_\ell : \R^d \to \R^d$, residual update $G_\ell : \R^d \to \R^d$, and observed last-position logits $\co(s) \in \R^v$ are
\begin{align}
 F_\ell(z)&=\sum_{j=1}^m d_{\ell j}\,
             \SiLU(g_{\ell j}^\top z)\,(u_{\ell j}^\top z),\nonumber\\
 x_i^\ell&=G_\ell(v_i^\ell),\qquad G_\ell(v)=v+F_\ell(N(v)),&
 \co(s)&=W N(x_{|s|}^{L}),
 \label{eq:ffn}
\end{align}
where $g_{\ell j}, u_{\ell j}, d_{\ell j} \in \R^d$ ($j=1,\ldots,m$) denote the gate, up, and down projection vectors of neuron $j$ in block $\ell$.
\end{definition}

Including all $2L+1$ RMSNorm gain vectors prior to symmetry reduction, the total number of stored raw scalar entries is
\begin{equation}\label{eq:size}
 n_{\rm raw}(L) = 2vd + L(4d^2 + 3md) + (2L+1)d,
\end{equation}
which equals $133{,}440$, $183{,}744$, and $334{,}656$ scalars for $L=2, 3$, and $6$, respectively.

\subsection{Parameter Symmetries and Full Representatives}\label{sec:gauge}

Because internal residual states are unobserved, parameters are identifiable at best up to exact functional symmetries of~\eqref{eq:norm}--\eqref{eq:ffn}.

\begin{property}[Global Orthogonal Gauge and Intra-Block Symmetries]\label{prop:sym}
For any orthogonal matrix $U \in O(d)$, transforming every residual state by $x \mapsto Ux$ preserves $r(Ux) = r(x)$ and commutes with $N(\cdot)$. By induction through~\eqref{eq:attn}--\eqref{eq:ffn}, the simultaneous global transformation
\begin{align*}
 E_t &\mapsto U E_t,& W &\mapsto W U^\top,&
 P_{\ell h} &\mapsto U P_{\ell h} U^\top,\\
 M_{\ell hp}^{QK} &\mapsto U M_{\ell hp}^{QK} U^\top,&
 (g_{\ell j}, u_{\ell j}, d_{\ell j}) &\mapsto (U g_{\ell j}, U u_{\ell j}, U d_{\ell j})
\end{align*}
leaves $\co(s)$ identically unchanged for every sequence $s$. Inside each block, the logits are additionally invariant under: (i)~permuting heads $h$ or neurons $j$; (ii)~changing a head's value basis via $(V_{\ell h}, O_{\ell h}) \mapsto (R V_{\ell h}, O_{\ell h} R^{-1})$ for invertible $R \in \R^{k\times k}$; (iii)~inversely rescaling rotary factors $(q_p, \kappa_p) \mapsto (c q_p, \ov{c}^{-1}\kappa_p)$ for $c \in \C\setminus\{0\}$; and (iv)~inversely rescaling $(u_{\ell j}, d_{\ell j}) \mapsto (\alpha u_{\ell j}, \alpha^{-1} d_{\ell j})$ for $\alpha \neq 0$.
\end{property}

Two further structural properties guide extraction: a general \emph{non-orthogonal} change of residual basis violates RMSNorm~\eqref{eq:norm}, and for an isolated non-degenerate neuron, the gate vector $g_{\ell j}$ cannot be independently rescaled or negated because $\SiLU(\cdot)$ is nonlinear and asymmetric. Note, however, that multi-neuron cancellations or duplicate gate--up pairs preclude universal per-instance uniqueness (e.g., two neurons sharing identical gate and up vectors admit arbitrary redistributions of their summed down vector).

\begin{definition}[Full Parameter Representative]\label{def:rep}
A \emph{full parameter representative} consists of $(E, W)$, all effective attention products $\{M_{\ell hp}^{QK}, P_{\ell h}\}$, and all effective SwiGLU invariants $\{(g_{\ell j}, d_{\ell j} u_{\ell j}^\top)\}$ expressed in a single common orthogonal residual basis. A complex rank-one factorization of each $M_{\ell hp}^{QK}$, a rank-$k$ factorization of each $P_{\ell h}$, and a real rank-one factorization of each $d_{\ell j} u_{\ell j}^\top$---paired with unit RMSNorm gains---directly yield executable checkpoint arrays for arbitrary sequence inference.
\end{definition}

Definition~\ref{def:rep} specifies effective invariants sufficient to reconstruct and execute the full decoder; additional functional equivalences may exist over a finite discrete input domain.

\subsection{Adversarial Goals and Assumptions}\label{sec:model-adv}

\paragraph{Adversarial Goal.}
Inspired by cryptanalytic model extraction~\cite{CJM}, our goal is \emph{high-precision numerical recovery} of an executable full parameter representative in a single common orthogonal basis (Definition~\ref{def:rep}), rather than exact bitwise weight replication or strict equivalence on every possible input. Because functional fidelity and aligned parameter accuracy are distinct claims, Sect.~\ref{sec:eval} evaluates recovered models along two criteria: (1)~\emph{End-to-End Logit Fidelity}, measured by relative Frobenius error $\|\widehat{Y}_{\mathcal{S}} - Y_{\mathcal{S}}\|_F / \|Y_{\mathcal{S}}\|_F$ and top-1 agreement on held-out sequences $\mathcal{S}$; and (2)~\emph{Global-Gauge Parameter Accuracy}, where a separate evaluator folds all $2L+1$ gains, fits a single $U \in O(d)$ via readout Procrustes alignment~\cite{Schoenemann}, and scores every effective parameter group per block (no block permutations permitted).

\paragraph{Assumptions.}
We assume:
\begin{itemize}
\item \textbf{Known Architecture, Untied Secret Weights.} $(L, v, d, H, k, m)$, causal masking, activations, $\eps = 10^{-5}$, and RoPE frequencies $\omega_p$ are public; all weight arrays (including untied $E$ and $W$) and gains are secret.
\item \textbf{Discrete Token-ID Queries and Float64 Last-Position Logits.} Each logical query submits a discrete sequence $s$ of length $1 \le |s| \le 4{,}096$ over $[v]$ (with no continuous input channel~\cite{LinMulti,LinDeep,Tang}) and receives the full unnormalized last-position logit vector $\co(s) \in \R^v$ in IEEE-754 float64 precision. While $\co(s)$ is mathematically deterministic, equivalent prefix-sharing collector paths can differ by last-bit rounding (Appendix~\ref{app:ev-archive}).
\item \textbf{Black-Box Solver Boundary and Exact vs.\ Finite Analysis.} The solver uses only observed logit coordinates (or projections thereof) and public architecture constants---never intermediate states, gradients, or reference weights (an audit removing seed metadata from an early $L=2$ acquisition plan appears in Appendix~\ref{app:ev-archive}). Asymptotic proofs (Sect.~\ref{sec:probes}, Appendix~\ref{app:signal-setup}) operate in exact real arithmetic over unbounded lengths, whereas experiments query only finite strings ($|s|\le 4{,}096$).
\end{itemize}

\section{Prefix Dilution and the Multilayer Response}\label{sec:probes}

Without continuous embedding access, we turn the discrete repetition count $n$ of a background token $a$ into a controllable perturbation parameter at any fixed depth $L$. Below we outline the end-to-end pipeline, derive the limiting terminal grid, and prove the fixed-depth response theorem (Theorem~\ref{thm:response}).

\subsection{End-to-End Reconstruction Road Map}\label{sec:probes-roadmap}

Our discrete probes extract three complementary views of the decoder:
\begin{enumerate}
\item \textbf{Length sweeps} $a^n b$ vary the prefix length $n$ to expose a mixture of $r_{\rm h} = LH$ head-specific scalar rotary profiles, enabling spectral head separation (Sect.~\ref{sec:heads-spectral}).
\item \textbf{Single replacements} $a^{n-1}cb$ substitute one token at lag one while holding length fixed, attaching value contrasts---across all $v$ tokens in the dense $L=2$ protocol, or $96$ chosen replacement IDs per anchor in the compact $L=3,6$ protocol---together with depth-ordered downstream FFN suffixes to each separated head (Sect.~\ref{sec:heads-replace} and Appendix~\ref{sec:ffn-paths}).
\item \textbf{Limiting terminal grids} over pairs $(a,b)$ eliminate attention dilution ($n \to \infty$) to lock the untied readout metric, unknown input embeddings, cumulative attention shifts, and summed FFN updates into one global orthogonal basis (Sects.~\ref{sec:geometry} and~\ref{sec:ffn}).
\end{enumerate}

A fundamental circularity arises because aligning the residual geometry requires knowing the FFN updates, while fitting the FFNs requires knowing the residual coordinates. Algorithm~\ref{alg:road} breaks this cycle by initializing from additive grid effects and identity FFN Jacobians ($J_\ell = I$), iteratively peeling out the serial FFNs across scheduled grid passes, and finishing with coupled damped least-squares refinement.

\begin{algorithm}[!htbp]
\caption{End-to-end reconstruction of an $L$-block decoder from discrete token-ID queries}\label{alg:road}
\KwIn{Known architecture $(L,v,d,H,k,m)$, chosen token strings, and last-position logits}
\KwOut{Executable full parameter representative in a single global orthogonal basis}
Compute readout basis $B_0$ and project responses (Sect.~\ref{sec:heads-spectral})\;
Separate $LH$ rotary profiles per anchor pair: pencil ($L=2$), masked minors ($L=3$), or minors + third-order tensor lift ($L=6$) (Sect.~\ref{sec:heads-spectral})\;
Regress contrasts $\nabla_n\Delta(c)$, calibrate relative scores, and match heads across pairs (Sects.~\ref{sec:heads-replace}--\ref{sec:heads-layer})\;
Initialize readout metric $M=D^\top D$ and centered embeddings from the terminal grid (Sect.~\ref{sec:geometry})\;
Assign $H$ heads per block: rank-one rectangles ($L=2$); rank-one Block~1 + geometry-assisted input consistency ($L=3$); output drift + rank-one check ($L=6$) (Sect.~\ref{sec:heads-layer})\;
Initialize block maps $P_\ell$, shifts $S_{\ell,a}$, and $F_\ell=0$ ($J_\ell=I$) (Sect.~\ref{sec:geometry-radii})\;
\ForEach{scheduled FFN initialization pass}{
  Build serial quadratic features $\Phi_\ell$, subtract retained neurons ($L=3,6$), and solve the centered grid system; for $L=2$, refine slices and gates in reverse order via paths (Sects.~\ref{sec:ffn-quad}, \ref{sec:refit-units}, Appendix~\ref{sec:ffn-paths})\;
  Factor residual slices into atoms, estimate signed gates, and refresh states, origin, and metric (Sects.~\ref{sec:ffn-factor}--\ref{sec:ffn-gate})\;
}
For $L=3,6$, initialize per-head $P_{\ell h}$ (via row scales, rank-$k$ regression, and $P_\ell$ block-sum scaling) and full-band $M_{\ell hp}^{QK}$ via pooled pairs (Sects.~\ref{sec:refine-qk}--\ref{sec:refine-vo})\;
\ForEach{scheduled refinement pass}{
  Jointly refine $E$, $S$, and all $L$ FFNs on the grid; propagate through FFN suffixes to update $P_{\ell h}$ and $M_{\ell hp}^{QK}$; refresh finite-length residuals and grid extrapolation bias (Sect.~\ref{sec:refine})\;
}
Factor effective products into executable arrays with all $2L+1$ gains set to one\;
\end{algorithm}

\paragraph{Two Protocol Instantiations ($L=2$ vs.\ $L=3,6$).}
Sects.~\ref{sec:heads}--\ref{sec:refine} present the general \emph{compact multilayer protocol} used at $L=3,6$, which restricts sweeps and replacements to $16$ anchor pairs and $96$ replacement IDs ($2^{20.34}$--$2^{20.47}$ distinct queries per model) and relies on joint grid peeling and coupled refinement. Our earlier \emph{dense two-block protocol} at $L=2$ instead collects full-vocabulary replacements across many pairs ($2^{25.19}$ distinct queries) to perform reverse-order path separation; its $L=2$-specific stages are collected in Appendix~\ref{app:numerics}.

\subsection{Prefix Invariance and the Limiting Terminal Grid}\label{sec:probes-grid}

\begin{definition}[Baseline Sweep and Single-Replacement Queries]\label{def:queries}
For token IDs $a,b,c \in [v]$ and integer prefix length $n \ge 1$, let $a^n$ denote $n$ consecutive copies of the \emph{background} token $a$. Define the baseline sweep output, lag-one single-replacement output, and their contrast by
\[
 Y_n = \co(a^n b), \qquad
 Y_n(c) = \co(a^{n-1} c b), \qquad
 \Delta_n(c) = Y_n(c) - Y_n.
\]
\end{definition}

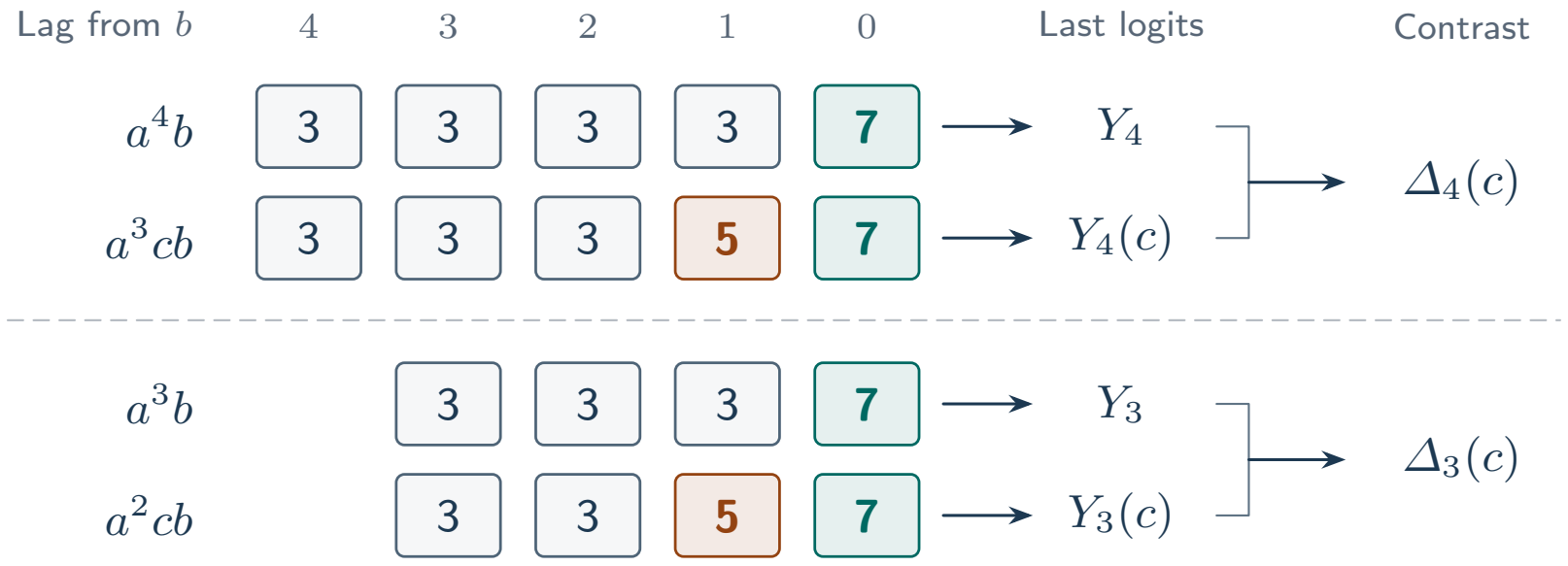
\begin{figure}[!tbp]
\centering
\begin{tikzpicture}[diagram,
 cell/.style={block,minimum width=7.1mm,minimum height=5.6mm,inner sep=0pt},
 repl/.style={cell,fill=figgold!11,draw=figgold,text=figgold},
 last/.style={cell,fill=figteal!10,draw=figteal,text=figteal}]
\node[detail,anchor=east] at (1.86,0) {Lag from $b$};
\foreach \l/\x in {4/2.65,3/3.6,2/4.55,1/5.5,0/6.45}{
 \node[detail] at (\x,0) {$\l$};}
\node[detail] at (8.18,0) {Last logits};
\node[detail] at (10.5,0) {Contrast};
\foreach \r/\labelname/\logits in {.68/{a^4 b}/{Y_4},1.44/{a^3 c b}/{Y_4(c)},2.57/{a^3 b}/{Y_3},3.33/{a^2 c b}/{Y_3(c)}}{
 \node[anchor=east] at (1.86,\r) {$\labelname$};
 \foreach \xx in {3.6,4.55}{\node[cell] at (\xx,\r) {3};}
 \node[last] at (6.45,\r) {\textbf{7}};
 \draw[flow] (6.97,\r)--(7.58,\r);
 \node at (8.18,\r) {$\logits$};}
\foreach \r in {.68,1.44}{\node[cell] at (2.65,\r) {3};}
\foreach \r in {.68,2.57}{\node[cell] at (5.5,\r) {3};}
\foreach \r in {1.44,3.33}{\node[repl] at (5.5,\r) {\textbf{5}};}
\foreach \r/\n in {1.06/4,2.95/3}{
 \draw[figink!70] (8.83,\r-.38)--(9.05,\r-.38)--(9.05,\r+.38)--(8.83,\r+.38);
 \draw[flow] (9.05,\r)--(9.71,\r);
 \node at (10.5,\r) {$\Delta_{\n}(c)$};}
\draw[figgray!45,densely dashed] (.6,2)--(11.17,2);
\end{tikzpicture}
\caption{Four legal discrete queries with $(a,b,c)=(3,7,5)$, aligned at the terminal token $b$. Within each pair only lag~$1$ changes (giving $\Delta_n(c)$); between pairs one background copy is removed on the left, yielding $\nabla_4\Delta(c)=20(\Delta_4(c)-\Delta_3(c))$. Longer prefixes ($n\le 4095$) are used for estimation.}\label{fig:strings}
\end{figure}

Replacing one token at lag~$1$ preserves the total sequence length $n+1$; in particular, $Y_n(a)=Y_n$ and $\Delta_n(a)=0$. For example, with $(a,b,c)=(3,7,5)$, $\Delta_4(5)$ compares $(3,3,3,5,7)$ against $(3,3,3,3,7)$ (Figure~\ref{fig:strings}).

The entire discrete probing method rests on an exact structural invariance of causal attention over repeated tokens.

\begin{lemma}[Prefix Invariance]\label{lem:prefix}
In exact arithmetic, every position within an initial run $a^m$ of identical tokens carries the exact same residual vector after every attention and FFN sublayer, equal to the corresponding state on the single-token sequence $(a)$.
\end{lemma}
\begin{proof}
Embedding lookup gives $x_i^0 = E_a$ for all $i \le m$. Proceed by induction across sublayers: by causality, any position $i \le m$ attends only to positions $t \le i$, which by hypothesis carry identical value vectors in every head. Because softmax weights sum to one regardless of rotary positional scores, their weighted average reproduces that exact value vector. Residual addition and the pointwise FFN preserve equality across positions and depend on no other token, matching $(a)$.
\end{proof}

\paragraph{The Limiting Terminal Grid ($n \to \infty$).}
For any pair $(a,t) \in [v]^2$, let $x_{\ell,at}$ denote the limiting residual vector after block $\ell$ at the terminal position of $a^n t$ as $n \to \infty$. Starting from $x_{0,at} = E_t$, the limiting trajectory obeys the exact $L$-block recurrence ($\ell = 1, \ldots, L$):
\begin{align}
 Z_{\ell,at}&=N(x_{\ell-1,at}),&
 U_{\ell,a}&=\sum_{h=1}^H P_{\ell h} Z_{\ell,aa},\nonumber\\
 v_{\ell,at}&=x_{\ell-1,at}+U_{\ell,a},&
 z_{\ell,at}&=N(v_{\ell,at}),\nonumber\\
 x_{\ell,at}&=G_\ell(v_{\ell,at}),&
 p_{at}&=x_{L,at}.
 \label{eq:grid}
\end{align}
Here uppercase $Z_{\ell,at}$ denotes the pre-attention normalized state and lowercase $z_{\ell,at}$ the pre-FFN normalized state. To verify convergence inductively, suppose the terminal input to block $\ell$ converges to $x_{\ell-1,at}$. By Lemma~\ref{lem:prefix}, all $n$ prefix positions hold the exact state $x_{\ell-1,aa}$. Because $\|N(x)\| \le \sqrt{d}$ and rotations are isometries, all exponentiated attention scores are uniformly bounded above and away from zero across all lags; thus in each head $h$, the single terminal position carries attention weight $O(n^{-1})$ and vanishes as $n \to \infty$, while the remaining $1 - O(n^{-1})$ prefix mass multiplies that head's constant background value vector $P_{\ell h} Z_{\ell,aa}$; summing across $h = 1, \ldots, H$ converges to the block background shift $U_{\ell,a} = \sum_{h=1}^H P_{\ell h} Z_{\ell,aa}$ independently of $t$. Continuity of $G_\ell$ closes the induction---importantly, without requiring the oscillating rotary lag weights to converge.

\subsection{The Observable Response at Fixed Depth}\label{sec:probes-response}

To isolate the leading $O(n^{-1})$ signal before the limit $n \to \infty$, fix a pair $(a,b)$ and define the \emph{frozen} exponential scores, cumulative denominators, and value contrasts evaluated at the limiting states~\eqref{eq:grid}:
\begin{align}
 K_{\ell h}(b,t;j)&=\exp s_{\ell h}(Z_{\ell,ab},Z_{\ell,at};j),\nonumber\\
 S_{\ell h,n}&=K_{\ell h}(b,b;0)+\sum_{j=1}^n K_{\ell h}(b,a;j),\nonumber\\
 D_{\ell h,t}&=P_{\ell h}(Z_{\ell,at}-Z_{\ell,aa}).
 \label{eq:frozen}
\end{align}
Write $w_{\ell h,n} = K_{\ell h}(b,b;0) / S_{\ell h,n}$. In Block~1, the terminal query $Z_{1,ab} = N(E_b)$ does not depend on $n$, so the pre-FFN residual on $a^n b$ equals $v_{1,ab} + \sum_h w_{1h,n} D_{1h,b}$ \emph{exactly}. In every deeper block $\ell \ge 2$, the actual terminal query differs from its limit $Z_{\ell,ab}$ by $O(n^{-1})$, making $w_{\ell h,n}$ a leading-order approximation. Crucially, because $S_n - S_{n-1} = K(b,a;n)$, subtracting consecutive weights cancels the entire shared prefix sum and isolates the newly added rotary lag $n$ (suppressing head and block indices):
\begin{equation}\label{eq:newlag}
 w_{n-1} - w_n = w_{n-1} w_n \, \frac{K(b,a;n)}{K(b,b;0)}.
\end{equation}

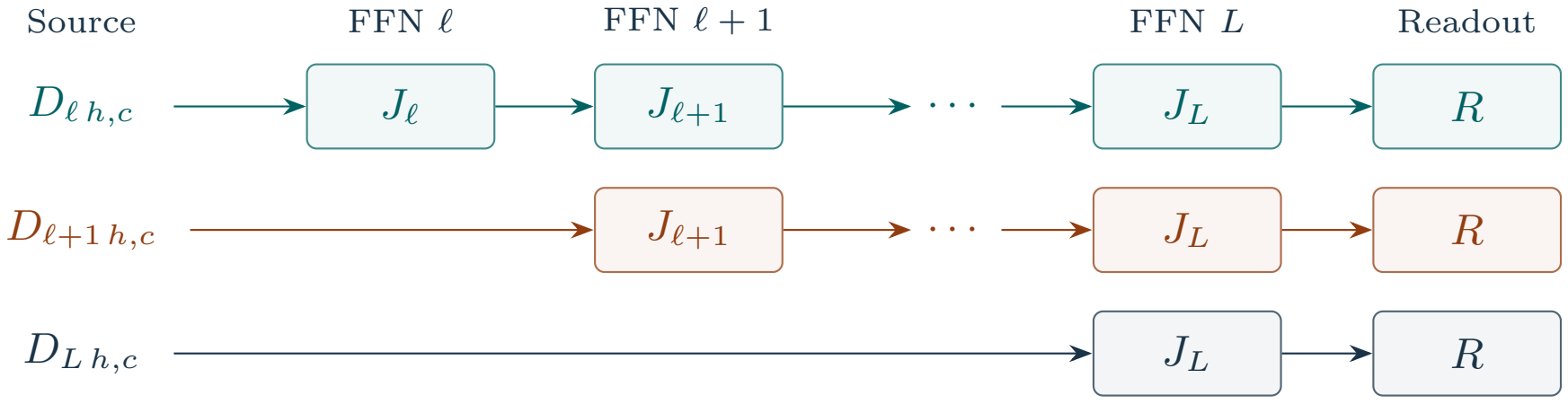
\begin{figure}[!tbp]
\centering
\begin{tikzpicture}[x=1cm,y=1cm,>=Stealth,font=\small,
 box/.style={draw=ink!60,rounded corners=2pt,inner sep=3pt,minimum height=6.2mm,minimum width=1.38cm,fill=ink!4},
 lab/.style={font=\scriptsize,text=ink}]
\foreach \x/\desc in {0/{Source},2.35/{FFN $\ell$},4.47/{FFN $\ell+1$},6.44/{},8.14/{FFN $L$},10.2/{Readout}}{
 \node[lab] at (\x,.63) {\desc};}
\foreach \y/\start/\clr in {0/{\ell}/sea,-.91/{\ell+1}/rust,-1.82/{L}/ink}{
 \node[text=\clr] (src) at (0,\y) {$D_{\start\,h,c}$};
 \node[box,draw=\clr!75,fill=\clr!5,text=\clr] (end) at (8.14,\y) {$J_L$};
 \node[box,draw=\clr!75,fill=\clr!5,text=\clr] (out) at (10.2,\y) {$R$};
 \draw[\clr,->] (end)--(out);
}
\node[box,draw=sea!75,fill=sea!5,text=sea] (j) at (2.35,0) {$J_\ell$};
\draw[sea,->] (.68,0)--(j);
\foreach \y/\clr in {0/sea,-.91/rust}{
 \node[box,draw=\clr!75,fill=\clr!5,text=\clr] (next) at (4.47,\y) {$J_{\ell+1}$};
 \node[text=\clr] (dots) at (6.44,\y) {$\cdots$};
 \draw[\clr,->] (next)--(dots);
 \draw[\clr,->] (dots)--(7.44,\y);
}
\draw[sea,->] (j)--(3.77,0);
\draw[rust,->] (.8,-.91)--(3.77,-.91);
\draw[ink,->] (.68,-1.82)--(7.44,-1.82);
\end{tikzpicture}
\caption{Leading responses at the terminal position. Each row starts immediately after one attention update. Reading from left to right gives the action $R J_L\cdots J_\ell D_{\ell h,c}$ for a source in block $\ell$. At this order later attention sublayers transmit the perturbation along the residual connection. Scalar score weights are omitted.}\label{fig:paths}
\end{figure}

To trace how an $O(n^{-1})$ attention perturbation in block $\ell$ reaches the final logits, define the local Jacobians along~\eqref{eq:grid} and their ordered suffix products:
\begin{equation}\label{eq:paths}
 \begin{aligned}
 J_\ell &= DG_\ell(v_{\ell,ab}), & R &= D(WN)(p_{ab}),\\
 L_{L+1} &= R, & L_\ell &= L_{\ell+1} J_\ell = R J_L \cdots J_\ell .
 \end{aligned}
\end{equation}
As illustrated in Figure~\ref{fig:paths}, at first order a perturbation injected by attention in block $\ell$ passes through $J_\ell$, travels directly past every subsequent attention sublayer along the residual connection (because its $O(n^{-1})$ effect on later attention weights is multiplied by another $O(n^{-1})$ exceptional mass), and exits through all subsequent FFNs and the readout ($L_\ell = R J_L \cdots J_\ell$).

\begin{theorem}[Asymptotic Response at Fixed Depth]\label{thm:response}
Fix any positive integer depth $L$ and all weights of the model in Sect.~\ref{sec:model}. In exact real arithmetic, extend~\eqref{eq:score} to arbitrary nonnegative integer lags. For all $a,b,c \in [v]$, the baseline sweep $Y_n = \co(a^n b)$ and lag-one replacement contrast $\Delta_n(c) = Y_n(c) - Y_n$ admit the expansions
\begin{align}
 Y_n &= W N(p_{ab}) + \sum_{\ell=1}^L \sum_{h=1}^H L_\ell D_{\ell h,b}
              \frac{K_{\ell h}(b,b;0)}{S_{\ell h,n}} + e_n, \label{eq:base}\\
 \Delta_n(c) &= \sum_{\ell=1}^L \sum_{h=1}^H L_\ell D_{\ell h,c}
              \frac{K_{\ell h}(b,c;1)}{S_{\ell h,n}} + f_n(c),
 \label{eq:delta}
\end{align}
where both remainders $u = e$ and $u = f(c)$ satisfy $\|u_n\| = O(n^{-2})$ and $\|u_n - u_{n-1}\| = O(n^{-3})$ for $n \ge 2$. The implicit constants are uniform over token IDs and may depend on $L$ and the weights.
\end{theorem}

\begin{proof}[Proof Sketch]
Analyze $Y_n(c) = \co(a^{n-1}cb)$ by induction over $\ell=1,\ldots,L$ across all triples $(a,b,c)$, tracking both pointwise errors $O(n^{-k})$ and adjacent differences $O(n^{-k-1})$. Subtracting each head's constant background value leaves nonzero numerators only at lags $0$ and $1$. Although an $O(n^{-1})$ query drift shifts all $n-1$ background denominator terms by $O(n^{-1})$ (giving an $O(1)$ denominator shift $\delta_n$), its adjacent difference $\delta_n - \delta_{n-1}$ stays $O(n^{-1})$ because the new lag contributes $O(n^{-1})$ while each shared lag changes by $O(n^{-2})$. Dividing by the $\Theta(n)$ denominators replaces $1/(S_n+\delta_n)$ with $1/S_n$ up to $O(n^{-2})$ error and $O(n^{-3})$ adjacent difference. Smooth linearization of $G_\ell$ then propagates incoming perturbations through $J_\ell$ with the same remainder orders; unrolling through block $L$ and applying $WN$ yields~\eqref{eq:app-joint} (complete proof in Appendix~\ref{app:signal-setup}), from which $c=a$ gives~\eqref{eq:base} and subtracting it gives~\eqref{eq:delta}.
\end{proof}

\paragraph{Adjacent-Length Differencing and Shared Head Profiles.}
For $n \ge 2$, define the rescaled adjacent-length difference $\nabla_n X = n(n+1)(X_n - X_{n-1})$ and the common scalar profile of head $(\ell,h)$:
\begin{equation}\label{eq:profile}
 \psi_{\ell h}(n)
 = n(n+1)\left(\frac{1}{S_{\ell h,n}} - \frac{1}{S_{\ell h,n-1}}\right)
 = -\frac{n(n+1)\, K_{\ell h}(b,a;n)}{S_{\ell h,n}\, S_{\ell h,n-1}}.
\end{equation}
Applying $\nabla_n$ to~\eqref{eq:base} and~\eqref{eq:delta} eliminates the constant limiting logit $WN(p_{ab})$ and scales the $O(n^{-3})$ remainder differences to $O(n^{-1})$:
\begin{align*}
 \nabla_n Y &= \sum_{\ell=1}^L \sum_{h=1}^H \bigl(K_{\ell h}(b,b;0)\, L_\ell D_{\ell h,b}\bigr)\,\psi_{\ell h}(n) + O(n^{-1}),\\
 \nabla_n \Delta(c) &= \sum_{\ell=1}^L \sum_{h=1}^H \bigl(K_{\ell h}(b,c;1)\, L_\ell D_{\ell h,c}\bigr)\,\psi_{\ell h}(n) + O(n^{-1}).
\end{align*}
Crucially, for a fixed anchor pair $(a,b)$, the \emph{exact same} $r_{\rm h} = LH$ scalar profiles ($8$, $12$, and $24$ profiles at $L=2,3,6$) govern both the baseline sweep and every replacement $c \in [v]$. Once separated from $\nabla_n Y$, these profiles form the linear regression design that isolates each head's response vector in $\nabla_n \Delta(c)$. Note that Theorem~\ref{thm:response} controls the asymptotic approximation error, but does not guarantee that all $LH$ heads are separable or well conditioned at finite lengths $n \le 4{,}095$: for instance, when $a=b$ every baseline value contrast $D_{\ell h,b}$ vanishes identically, and if two heads in the same block share identical query and key projections their scalar profiles $\psi_{\ell h}(n)$ are linearly dependent.

\begin{remark}[Asymptotic Bias vs.\ Rounding Noise]\label{rem:tradeoff}
The factor $n(n+1)$ normalizes $|\psi_{\ell h}(n)| = \Theta(1)$ and keeps truncation error at $O(n^{-1})$, but amplifies any oracle rounding error of norm $\eta$ across the four queries in $\nabla_n\Delta(c)$ by up to $4n(n+1)\eta$. Practical length selection must therefore balance $O(n^{-1})$ asymptotic bias against $O(n^2\eta)$ rounding amplification within the legal horizon $n \le 4{,}095$ (Sect.~\ref{sec:limits}, Appendix~\ref{app:num-round}).
\end{remark}

\section{From Length Profiles to Labeled Attention Heads}\label{sec:heads}

For a fixed anchor pair $a \neq b$, Theorem~\ref{thm:response} expresses $\nabla_n Y$ and $\nabla_n \Delta(c)$ as linear mixtures of $r_{\rm h} = LH$ head profiles $\psi_{\ell h}(n)$. Turning these raw mixtures into labeled, calibrated attention heads requires solving three progressively harder problems as depth grows from $L=2$ ($8$ heads) to $L=6$ ($24$ heads): (1)~\emph{how to separate $r_{\rm h}$ co-frequency sources sharing the exact same rotary schedule?} (2)~\emph{how to extract and calibrate per-head value and score tables from single replacements?} and (3)~\emph{how to match heads across anchor pairs and assign them to blocks $1, \ldots, L$?}

\subsection{Readout Subspace Reduction and Scalable Spectral Separation}\label{sec:heads-spectral}

\paragraph{Step 1: Lossless Reduction to the Readout Subspace.}
Every observed logit lies in $\col W \subset \R^v$ ($\dim \le d=64$). Stacking observed logit vectors as columns and taking the top $d$ left singular vectors yields an orthonormal basis $B_0 \in \R^{v\times d}$ whenever $W$ has full column rank and the sampled states span $\R^d$. In exact arithmetic under these rank conditions, writing $W = B_0 C$ (for unknown invertible $C \in \R^{d\times d}$) and $y = B_0^\top \co(s) \in \R^d$ reduces the observation dimension from $256$ to $64$ without information loss; in floating-point arithmetic, retaining the leading $d$-dimensional singular subspace discards small rounding components. For $L=2$, $B_0$ is estimated from short random strings; for $L=3,6$, we incur zero extra queries by reusing $30$ lengths from the $16$ anchor sweeps on $\{3,4,5,6\}\times\{7,8,9,10\}$ (including the $n=0$ singletons) plus all $96$ replacements at the first sampled length for $(3,7)$.

In these compressed coordinates, head $(\ell,h)$ contributes along the fixed direction $B_0^\top L_\ell D_{\ell h,b}$. The separation methods below assume $r_{\rm h} \le d$ with sufficiently independent head directions and profiles, estimating a local $r_{\rm h}$-dimensional span per anchor pair and mapping the recovered directions back into the common basis $B_0$.

\paragraph{Step 2: Multiplicative Intermodulation from Softmax Exponentiation.}
Because all $r_{\rm h}$ heads share the identical rotary frequencies $\{\omega_p\}$, linear Fourier filtering at $\omega_p$ mixes all heads together. The key algebraic lever is that exponentiating a head's background score $s(n) = \Re \sum_p C_p e^{\ii\omega_p n}$ (where $C_p = Z_{\ell,ab}^\top M_{\ell hp}^{QK} Z_{\ell,aa}$) factors across bands as $\prod_p \exp\bigl(\Re(C_p e^{\ii\omega_p n})\bigr)$ and generates \emph{combination frequencies} whose amplitudes factor multiplicatively.

Approximating the slow envelope in~\eqref{eq:profile} as constant and treating rotary phases as independent, the Jacobi--Anger expansion of $\exp(t\cos\theta)$ gives the first harmonic of band $p$ relative to the zero-frequency (DC) term in terms of modified Bessel functions $I_j$:
\begin{equation}\label{eq:bessel}
 u_p = \frac{C_p}{|C_p|} \frac{I_1(|C_p|)}{I_0(|C_p|)}
 \quad (C_p \neq 0), \qquad u_p = 0 \quad (C_p = 0).
\end{equation}
Consequently, distinct bands $j, p$ generate sum and difference lines with relative amplitudes $u_j u_p$ (at $\omega_j+\omega_p$) and $u_j\ov{u_p}$ (at $\omega_j-\omega_p$), while the second harmonic at $2\omega_j$ has amplitude $u_j^2/2 + O(|u_j|^4)$ for small $|u_j|$---and every combination line of head $i$ scales that head's exact same output direction.

\paragraph{Step 3: Separating $LH$ Sources via Masked Rank-One Minors and Tensor Lift.}
At $L=2$ ($r_{\rm h}=8$), shifting an $8$-column matrix of single-band Fourier sums by $\omega_j$ ($j\in\{0,1\}$) directly yields an $8\times 8$ joint matrix pencil~\eqref{eq:pencil} whose eigenvectors separate the eight heads (detailed in Appendix~\ref{app:num-freq}). Once $r_{\rm h} = LH > 8$, however, eight frequency columns can no longer span all source directions. Instead, we arrange all pairwise sums of the $9$ signed fast frequencies $(0, \pm\omega_0, \ldots, \pm\omega_3)$ into a symmetric $9\times 9$ spectral array. After removing colliding lines (such as opposite-frequency pairs summing to zero and the near-collision $2\omega_3 \approx \omega_2 - \omega_3$) and doubling second harmonics, $37$ upper-triangular entries remain; in the product approximation, each source contributes an approximately rank-one matrix $\zeta\zeta^\top$ on these observed entries.

A real separating vector $w \in \R^{r_{\rm h}}$ isolating one source must therefore annihilate every fully observed $2\times 2$ minor of the projected array, yielding linear equations in the symmetric outer product $A = ww^\top$:
\begin{itemize}
\item \textbf{Three Blocks ($r_{\rm h}=12$):} Symmetric matrices $A \in \R^{12\times 12}$ have $12\cdot 13/2 = 78$ independent entries, which are overdetermined by the minor equations; numerically, we take the $12$-dimensional subspace spanned by the eigenvectors corresponding to the $12$ smallest eigenvalues of the resulting Gram matrix as our estimate of $\operatorname{span}\{w_j w_j^\top\}_{j=1}^{12}$.
\item \textbf{Six Blocks ($r_{\rm h}=24$):} Symmetric matrices $A \in \R^{24\times 24}$ have $24\cdot 25/2 = 300$ coordinates, but a combinatorial count on the $37$ retained upper-triangular entries proves that the minor equations span at most $267$ dimensions (Appendix~\ref{app:masked-spectra}), so the kernel has dimension \emph{at least} $33$---leaving at least $9$ spurious directions beyond the $24$ true heads. Retaining the $33$ smallest-eigenvalue quadratic directions $(B_1,\ldots,B_{33})$ numerically, we observe that whenever $ww^\top \in \operatorname{span}(B_1,\ldots,B_{33})$, every matrix slice of the third-order symmetric tensor $w^{\otimes 3}$ also lies in that span. Penalizing symmetry violation $T_{ijk} - T_{jik}$ over $33\cdot 24 = 792$ coordinates and selecting the $24$ smallest-eigenvalue tensors numerically filters the spurious directions in our tests (without an unconditional proof that all spurious directions are eliminated); contracting each selected tensor with the DC vector $z_0$ yields $24$ symmetric matrices for joint diagonalization.
\end{itemize}
Full derivations of the $267$-constraint bound, the tensor symmetry lift, and the joint diagonalization are provided in Appendix~\ref{app:masked-spectra}.

\begin{remark}[Role and Limitations of Spectral Initialization]\label{rem:pencil-limit}
At all depths we invert~\eqref{eq:bessel} via the small-amplitude approximation $C_p \simeq (2+|u_p|^2)u_p$. Because varying denominators, finite windows, and exact schedule resonances ($\omega_p = 10\,\omega_{p+2}$ for $k=16$) perturb the product approximation---and anchor pairs alone cannot determine full $d\times d$ rotary matrices---spectral separation serves strictly as an initializer for the multi-pair pooled solves of Sect.~\ref{sec:refine}.
\end{remark}

\subsection{Single-Replacement Regressions and Score Calibration}\label{sec:heads-replace}

\paragraph{Step 1: Extracting Per-Head Replacement Matrices.}
Index the $r_{\rm h}$ separated components at anchor pair $(a,b)$ by $j = 1,\ldots,r_{\rm h}$. Projecting the baseline differences $\nabla_n y$ onto the estimated directions by least squares gives scalar profiles $\widehat{\psi}_j(n)$ up to scale. We then regress the reduced replacement contrasts $B_0^\top \nabla_n \Delta(c)$ onto the $2r_{\rm h}$ columns $[\widehat{\psi}_j(n),\, \widehat{\psi}_j(n)/n]_{j=1}^{r_{\rm h}}$, where the $\widehat{\psi}_j(n)/n$ columns absorb part of the $O(n^{-1})$ finite-length bias. In the dense $L=2$ protocol, column-pivoted QR picks $64$ adjacent-length pairs from the sweep across all $c \in [v]$; in the compact $L=3,6$ protocol, the $16$ anchor pairs use $88$ ($L=3$) or $128$ ($L=6$) predetermined adjacent-length pairs over $c \in \{0,\ldots,95\}$.

Stacking the fitted leading coefficients over $c$ as rows yields one matrix $\mathcal{M}_{b,j}$ per component. If component $j$ corresponds to head $(\ell,h)$, Theorem~\ref{thm:response} gives its ideal asymptotic structure (suppressing $j$):
\begin{equation}\label{eq:insmat}
 \begin{aligned}
 \mathcal{M}_b &= \alpha_b \diag(e^{s_b})\, X_{\ell,a} V_{\ell h}^\top O_{\ell h}^\top L_\ell^\top B_0,\\
 (X_{\ell,a})_{c,:} &= (Z_{\ell,ac} - Z_{\ell,aa})^\top, \qquad
 s_b(c) = s_{\ell h}(Z_{\ell,ab}, Z_{\ell,ac}; 1),
 \end{aligned}
\end{equation}
where $\alpha_b$ is the unknown profile scale. Crucially, because $V_{\ell h}$ and $O_{\ell h}$ factor through $\R^k$, every $\mathcal{M}_b$ has \emph{rank at most $k = 16$}. Its left singular vectors encode variation across replacement tokens $c$, while its right singular vectors capture the output subspace after propagating through the FFN suffix $L_\ell$.

\paragraph{Step 2: Rank-$k$ Tangent-Space De-Leaking.}
To clean up residual cross-head mixing in $\{\mathcal{M}_j\}_{j=1}^{r_{\rm h}}$ for a fixed pair $(a,b)$, let $U_j, T_j$ contain the top $k$ left and right singular vectors of $\mathcal{M}_j$. For each component $j$, we minimize the energy normal to its rank-$k$ tangent space:
\[
 \min_{\lambda_i,\ i \neq j}
 \left\| (I - U_j U_j^\top)
 \left( \mathcal{M}_j + \sum_{i \neq j} \lambda_i \mathcal{M}_i \right)
 (I - T_j T_j^\top) \right\|_F^2,
\]
and apply the identical linear recombinations to the baseline directions (two passes for $L=2$; three passes for $L=3,6$).

\paragraph{Step 3: Calibrating Relative Lag-One Scores via a Schur-Product Identity.}
Once components are matched across terminals $b$ (Sect.~\ref{sec:heads-layer}), observe from~\eqref{eq:insmat} that at fixed background $a$, varying the terminal token $b$ alters the diagonal score weights $\diag(e^{s_b})$ while keeping the underlying value-contrast column space $X_{\ell,a} V_{\ell h}^\top$ strictly unchanged---even though the right-hand suffix $L_\ell$ varies with $b$. This invariance determines the relative lag-one scores algebraically:

\begin{proposition}[Diagonal Score Calibration]\label{prop:diag}
Fix a background $a$ and head $(\ell,h)$, and delete row $c = a$ (where $(X_{\ell,a})_{a,:} = 0$). Assume every matrix $\mathcal{M}_b$ in~\eqref{eq:insmat} has exact rank $k$, and let $P_0$ be the orthogonal projector onto $\col(\mathcal{M}_{b_0})$ for a reference terminal $b_0$. Then the positive vector $u$ with entries $u_c = e^{s_{b_0}(c) - s_b(c)}$ lies in the kernel of the positive semidefinite Schur-product matrix
\begin{equation}\label{eq:schur}
 (I - P_0) \circ (\mathcal{M}_b \mathcal{M}_b^\top),
\end{equation}
where $\circ$ denotes the entrywise (Hadamard) product. If this kernel is one-dimensional, the log-score differences $s_b(c) - s_{b_0}(c)$ are uniquely determined up to an additive constant independent of $c$.
\end{proposition}
The proof follows directly from the Frobenius identity $\|(I - P_0)\diag(t)\mathcal{M}_b\|_F^2 = t^\top [(I - P_0) \circ (\mathcal{M}_b \mathcal{M}_b^\top)] t$ (Appendix~\ref{app:masked-spectra}). Numerically, we replace $\mathcal{M}_b$ with an orthonormal basis of $\col(\mathcal{M}_b)$, row-equilibrate~\eqref{eq:schur}, extract the smallest eigenvector across anchor references $b_0$, and double-center the negative log ratios over $(b,c)$ to remove reference scores and additive constants. Setting $c=b$ repeats the baseline contrast $D_{\ell h,b}$ to give the lag-one/lag-zero ratio $\nu \simeq e^{s_{bb}(1)-s_{bb}(0)}$, which combines with a length-profile amplitude fit to fix $\alpha_b$ (Appendix~\ref{app:num-insert}). The dense $L=2$ protocol then removes the remaining common token-dependent row scale via shared-space deweighting (Appendix~\ref{app:num-insert}), whereas the compact $L=3,6$ protocol carries the partially scaled contrasts into Sect.~\ref{sec:geometry-radii} and resolves per-row and per-head scales explicitly in Sect.~\ref{sec:refine-vo}.

\subsection{Cross-Pair Head Matching and Block Assignment}\label{sec:heads-layer}

Before pooling across pairs, we match the $r_{\rm h} = LH$ separated components across anchors $(a,b)$ and assign them to blocks $\ell = 1, \ldots, L$. One algebraic property isolates Block~1 at any depth:

\begin{property}[Block-1 Rank-One Factorization vs.\ Deeper Coupling]\label{prop:rankone}
For every head $h$ and rotary band $p$ in \textbf{Block~1}, the terminal query $Z_{1,ab} = N(E_b)$ is independent of the repeated background $a$. Hence the complex background score table across $(a,b)$,
\begin{equation}\label{eq:rankone}
 C_{hp}(a,b) = \ov{\kappa_p^\top N(E_a)}\,\bigl(q_p^\top N(E_b)\bigr)/\sqrt{k},
\end{equation}
has complex rank at most one. Thus~\eqref{eq:rankone} is a \emph{necessary} condition for Block~1 (not sufficient in general: e.g., if all value--output maps and FFNs in earlier blocks vanished, deeper blocks would satisfy~\eqref{eq:rankone} as well). Generically, in every deeper block $\ell \ge 2$, the limiting query $Z_{\ell,ab}$ depends on $a$ through the preceding shifts $U_{1,a},\ldots,U_{\ell-1,a}$ and FFN maps, breaking~\eqref{eq:rankone}.
\end{property}

\paragraph{Two-Block Matching and Assignment ($L=2$).}
In the dense two-block protocol, checking the $2\times 2$ cross-product identity $C_p(a,b)C_p(a',b') = C_p(a,b')C_p(a',b)$ across anchor rectangles isolates the four Block-1 heads and simultaneously extracts $64$ real features spanning $\col N(E)$, while left singular subspace overlap matches the remaining Block-2 heads (full details in Appendix~\ref{app:num-freq}).

\paragraph{Multilayer Head Matching via Augmented Output Subspaces ($L=3,6$).}
At $L=3,6$, we first match all $r_{\rm h}$ components across the $16$ anchor pairs using the \emph{output} side ($T_j$) of~\eqref{eq:insmat} before assigning block indices. Because final RMSNorm attenuates radial perturbations along the terminal state direction, we augment the span of $T_j$ with the extrapolated terminal direction $B_0^\top(2Y_{4095} - Y_{2047})$ and form the orthogonal projector $Q_{ab,j}$ onto this enlarged subspace. Initializing templates $\{\overline{Q}_j\}_{j=1}^{r_{\rm h}}$ from the first anchor pair, we iteratively find for each pair $(a,b)$ the permutation $\pi_{ab}$ maximizing total subspace overlap,
\[
 \max_{\pi_{ab}} \sum_{j=1}^{r_{\rm h}} \operatorname{tr}\!\bigl(\overline{Q}_j\, Q_{ab,\pi_{ab}(j)}\bigr),
\]
and update each template $\overline{Q}_j$ to the mean of its matched projectors across three passes. These matched indices immediately feed into Proposition~\ref{prop:diag}.

\paragraph{Multilayer Block Assignment: Output Drift and Input Consistency.}
Once $L \ge 3$, Property~\ref{prop:rankone} isolates Block~1 but does not order Blocks $2,\ldots,L$ among themselves. We resolve deeper block membership using two complementary mechanisms:
\begin{enumerate}
\item \textbf{Ordering by Output-Subspace Drift ($L=6$):} By~\eqref{eq:paths}, a head in an earlier block $\ell$ propagates through \emph{more} context-dependent FFN Jacobians ($J_L \cdots J_\ell$), which empirically causes its output subspace $Q_{ab,j}$ to vary more strongly across pairs $(a,b)$. Measuring this variation via the top-$k$ eigenvalue deficiency of the mean projector $\overline{Q}_j$,
\[
 s_j^{\rm drift} = 1 - \frac{1}{k}\sum_{i=1}^k \lambda_i(\overline{Q}_j)
\]
(which vanishes if the $k$-dimensional output subspace is constant across pairs), we sort all $24$ matched heads in \emph{decreasing} order of $s_j^{\rm drift}$ and assign consecutive groups of $H=4$ heads to blocks $1, \ldots, 6$. At $L=6$, the rank-one residual of Property~\ref{prop:rankone} serves as an auxiliary check on Block~1 computed from the same anchor data.

\item \textbf{Sequential Input-Consistency Verification ($L=3$):} A provisional assignment can also be checked directly against the predicted inputs of the next block. At $L=3$, we first fit a separate complex rank-one matrix to each matched head's $4\times 4$ coefficient table in each of the four fast bands, aggregate the relative Frobenius residuals across bands, and assign the four heads with smallest combined residual to Block~1. Using the initial geometry of Sect.~\ref{sec:geometry}, we estimate Block~1's aggregate value map $P_1$ and background shifts $\widehat{U}_{1,a}$, then form the approximate Block-2 input table with rows $N(\widehat{E}_c + \widehat{U}_{1,a})^\top$ (omitting $F_1$). Centering this predicted input table and each remaining head's value contrasts over $c$ per background and stacking across backgrounds, the four heads with smallest relative projection residual onto the predicted input column space form Block~2, leaving the remaining four heads for Block~3.
\end{enumerate}

\begin{remark}[Conditions for Reliable Block Assignment]\label{rem:block-assign}
Both assignment tests are empirical criteria on the measured model rather than unconditional theorems: a deeper head with background-independent queries can pass Property~\ref{prop:rankone}, nearly coincident input spaces across layers can blur input-consistency residuals, and uneven FFN Jacobians could in principle invert the drift order $s_j^{\rm drift}$. Theorem~\ref{thm:response} does not imply strict monotonicity of subspace drift with depth.
\end{remark}

\section{Recovering the Untied Readout, Embeddings, and Residual Geometry}\label{sec:geometry}

At this point, the logit subspace provides an orthonormal basis $B_0 \in \R^{v \times d}$ satisfying $W = B_0 C$ for an unknown invertible matrix $C$, while each separated attention head carries its own $k$-dimensional value coordinate basis. Moreover, final RMS normalization discards residual vector lengths up to $\eps$, and the input embeddings $E$ are untied from $W$. In this section, we unify all of these coordinate systems into a single global orthogonal basis: we first initialize ray lengths and provisional shifts, then prove an $\eps$-anchored readout metric identity (Proposition~\ref{prop:metric}) that locks $W$ and the terminal grid $p_{ab}$ into one orthogonal frame, next recover $E$ and its translation origin, and finally project all attention inputs and outputs into this shared residual stream.

\subsection{Initializing Ray Lengths, Embeddings, and Provisional Shifts}\label{sec:geometry-radii}

Because the compact ($L=3,6$) and dense ($L=2$) protocols collect different replacement sets, they use two tailored initializers before entering the common metric fit of Sect.~\ref{sec:geometry-metric}.

\paragraph{Compact Multilayer Initialization ($L=3, 6$).}
Ignoring FFN curvature initially, we model the terminal grid rays $y_{ab}$ by an additive row-plus-column effect (background shift plus terminal embedding). Working in the coordinates of the observed rays, we alternate between fitting these additive effects and updating one positive ray length per cell (normalized to unit mean), producing provisional states $\widehat{p}_{ab}$. Taking column means minus the grand mean gives an initial centered embedding table.

To connect the replacement matrices~\eqref{eq:insmat} to the residual stream and initialize each block's aggregate value map $P_\ell = \sum_{h=1}^H P_{\ell h}$ and background shifts $U_{\ell,a}$ sequentially ($\ell = 1, \ldots, L$), we first calibrate each head's scalar length amplitude on the anchor sweeps, transform the resulting replacement responses into the provisional orthogonal coordinates, apply radial projection $\Pi_i$ to remove the final-RMSNorm radial derivative~\eqref{eq:dn}, and solve jointly across the four anchor terminals per background to estimate each head's value contrasts (which still retain an uncalibrated per-row token scale until Sect.~\ref{sec:refine-vo}). Initially treating all downstream FFNs as identity maps ($J_\ell = I$), we sum the estimated contrasts of the $H$ heads assigned to block $\ell$ into rows of $D_\ell^{\rm val}$ and stack the predicted normalized inputs across the same anchor backgrounds and replacement tokens into $Z_\ell^{\rm val}$. Centering both arrays over replacement tokens separately per background yields the ridge regression
\[
 P_\ell^\top \simeq
 \bigl(Z_\ell^{{\rm val}\,\top} Z_\ell^{\rm val} + \eta I\bigr)^{-1}
 Z_\ell^{{\rm val}\,\top} D_\ell^{\rm val},
 \qquad P_\ell = \sum_{h=1}^H P_{\ell h},
\]
with $\eta = 0.002$ times the mean diagonal of the Gram matrix. Advancing the states by the predicted shift $\widetilde{U}_{\ell,a} = P_\ell Z_{\ell,aa}$ builds the input table for block $\ell+1$. If the resulting cumulative shifts $\widetilde{S}_{\ell,a} = \sum_{j=1}^\ell \widetilde{U}_{j,a}$ do not exactly match the observed grid row mean $\bar{p}_a$ at the final block $L$, we linearly distribute the discrepancy across blocks:
\[
 S_{\ell,a} = \widetilde{S}_{\ell,a}
 + \frac{\ell - 1}{L - 1}\bigl(\bar{p}_a - \widetilde{S}_{L,a}\bigr).
\]
This interpolation preserves the first-block shift ($\ell=1$) while matching the observed total shift at $\ell=L$; subsequent coupled solves release the interpolation completely.

\paragraph{Dense Two-Block Initialization ($L=2$).}
With $2^{13}$ short random strings and full-vocabulary Block-1 features available at $L=2$, we instead fit an interior starting metric $M_0$ from the short strings and initialize relative embedding radii via a three-background affine ray model~\eqref{eq:rays}--\eqref{eq:eradii} (recovering initial relative embedding lengths within $1.31\%$--$1.58\%$ on models A, B, and C; see Appendix~\ref{app:num-insert}).

\subsection{Recovering the Untied Readout Behind Final RMSNorm}\label{sec:geometry-metric}

For each terminal-grid cell $(a,b)$, write $y_{ab} = B_0^\top W N(p_{ab}) = C N(p_{ab})$. We obtain a first estimate of this infinite-prefix limit via Richardson extrapolation, $2 B_0^\top Y_{4095} - B_0^\top Y_{2047}$ (canceling an exactly constant $1/(n+1)$ decay term); in later refinement passes, we subtract the exact finite-length extrapolation bias computed on the current candidate~\eqref{eq:bias}.

A striking algebraic property of RMSNorm is that a known, strictly positive stabilizer $\eps > 0$ allows \emph{relative} terminal radii to fix both the untied readout $W$ and the \emph{absolute} residual scale up to a single global orthogonal gauge:

\begin{proposition}[Untied Readout Metric from Relative Radii]\label{prop:metric}
Assume $W = B_0 C$ with invertible $C \in \R^{d \times d}$, and suppose $r(p_{ab}) = s_0 \rho_{ab}$ for known positive relative radii $\rho_{ab}$ and an unknown global scale $s_0 > 0$. Consider the linear system in a symmetric matrix $M \in \R^{d \times d}$ and scalar $\gamma \in \R$:
\begin{equation}\label{eq:metric}
 \frac{1}{d}\, y_{ab}^\top M y_{ab} + \frac{\gamma}{\rho_{ab}^2} = 1.
\end{equation}
If the linear design over $(a,b)$ has full column rank, exact observations $y_{ab}$ uniquely determine $W$ and every terminal state $p_{ab}$ up to a single global orthogonal basis $U \in O(d)$.
\end{proposition}
\begin{proof}
By~\eqref{eq:norm}, $\|N(p_{ab})\|^2 / d = 1 - \eps / r(p_{ab})^2$. Substituting $N(p_{ab}) = C^{-1} y_{ab}$ and $r(p_{ab}) = s_0 \rho_{ab}$ shows that $M = C^{-\top} C^{-1}$ and $\gamma = \eps / s_0^2$ solve~\eqref{eq:metric} identically, and full column rank gives uniqueness. Factoring $M = D^\top D$ and setting $U = D C$ yields $U^\top U = C^\top D^\top D C = I$, so $U \in O(d)$. Thus $D y_{ab} = U N(p_{ab})$, $B_0 D^{-1} = W U^\top$, and scaling $D y_{ab}$ by $r(p_{ab}) = \sqrt{\eps/\gamma}\,\rho_{ab}$ recovers $U p_{ab}$ in the exact same orthogonal basis.
\end{proof}

For $d=64$,~\eqref{eq:metric} has $d(d+1)/2 + 1 = 2{,}081$ columns, and we verify both $M \succ 0$ and $\gamma > 0$. Observe why $\eps > 0$ is indispensable: if $\eps = 0$, then $\gamma = 0$ identically and the absolute scale $s_0$ would remain undetermined. Importantly, Proposition~\ref{prop:metric} holds conditionally on known relative radii $\rho_{ab}$ and a full-column-rank design; because true radii are unknown in practice, the alternating estimate~\eqref{eq:dual} below requires numerical verification.

\paragraph{Alternating Metric and Unknown Radius Estimation.}
In practice, the terminal radii $r(p_{ab})$ are not known in advance. To estimate them numerically, we exploit the exact additive decomposition of the $L$-block grid~\eqref{eq:grid}:
\begin{equation}\label{eq:add}
 p_{ab} = E_b + S_{L,a} + C^{\rm ffn}_{ab}, \qquad
 S_{\ell,a} = \sum_{j=1}^{\ell} U_{j,a}, \qquad
 C^{\rm ffn}_{ab} = \sum_{\ell=1}^L F_\ell(z_{\ell,ab}).
\end{equation}
Let $\Dbl$ denote the \emph{double-centering} operator (subtracting row and column means and adding back the grand mean), so $I - \Dbl$ projects onto purely additive row-plus-column effects. Starting from the current metric, relative radii, and $\widehat{C}^{\rm ffn} = 0$ (later updated with the estimated FFNs), we alternate fitting~\eqref{eq:metric} with updating the radii via
\begin{align}
 A &= (I - \Dbl)\!\left[(r_{ab} D y_{ab})_{ab} - \widehat{C}^{\rm ffn}\right] + \widehat{C}^{\rm ffn}, \nonumber\\
 r_{ab}^{\rm new} &\propto \frac{\|A_{ab}\|^2}{\langle A_{ab}, D y_{ab} \rangle}.
 \label{eq:dual}
\end{align}
Geometrically, $A_{ab}$ projects the current residual grid onto the additive-plus-FFN manifold~\eqref{eq:add}, and~\eqref{eq:dual} chooses the ray length along $D y_{ab}$ whose difference from $A_{ab}$ is orthogonal to $A_{ab}$. Whenever the denominator is safely positive, we renormalize relative radii to unit mean and refit~\eqref{eq:metric} with row weights $\rho_{ab}^6$ (compensating to first order for the $\rho^{-3}$ sensitivity of $\rho^{-2}$ to additive errors). We emphasize that~\eqref{eq:dual} is a numerical alternating scheme; Proposition~\ref{prop:metric} guarantees uniqueness conditional on known radii.

\paragraph{Recovering the Untied Embedding Table $E$ and Fixing Its Origin.}
Subtracting $\widehat{C}^{\rm ffn}_{ab}$ from $\widehat{p}_{ab} = r_{ab} D y_{ab}$ in~\eqref{eq:add} and averaging column differences across backgrounds $a$ directly recovers the centered embeddings $E_b^0 = E_b - \mu$, leaving one global $d$-dimensional mean translation $\mu \in \R^d$ undetermined: subtracting $\mu$ from every embedding ($E_b^0 = E_b - \mu$) while simultaneously adding $\mu$ to every cumulative shift ($S_{\ell,a}^0 = S_{\ell,a} + \mu$) leaves the sum $E_b + S_{L,a} = E_b^0 + S_{L,a}^0$ invariant. However, shifting $\mu$ alters all normalized inputs $N(E_a^0 + \mu)$ nonlinearly and hence breaks the self-consistency of the attention shifts. In the compact multilayer protocol ($L=3,6$), we pin down $\mu$ using the exact first-block shift relation $U_{1,a} = P_1 N(E_a)$:
\begin{equation}\label{eq:origin}
 \min_{\mu,\, P_1} \sum_a \big\| S_{1,a}^0 - \mu - P_1 N(E_a^0 + \mu) \big\|^2,
 \qquad S_{1,a}^0 = S_{1,a} + \mu.
\end{equation}
For fixed $\mu$, eliminating $P_1$ by linear least squares leaves a $d$-variable regularized nonlinear solve for $\mu$ (whereas the two-block protocol linearizes the total predicted shift across both blocks). Once the origin $\mu$ is fixed, linear regression on $S_{\ell,a} - S_{\ell-1,a} \simeq P_\ell Z_{\ell,aa}$ (with $S_{0,a} = 0$) yields aggregate value maps $P_\ell$ that constrain subsequent per-head refinements. Separately, applying $\Dbl$ to~\eqref{eq:add} annihilates $E_b + S_{L,a}$ identically, supplying the double-centered FFN target $\Dbl p = \Dbl C^{\rm ffn}$ for Sect.~\ref{sec:ffn}.

\subsection{Attaching Attention Factors to the Residual Stream}\label{sec:geometry-attn}

With the global orthogonal basis fixed by $D$ and the embeddings $\widehat{E}_b$ recovered, it remains to transform every attention head's input and output factors into this shared coordinate system.

\paragraph{Step 1: Input-Side Projections ($Q, K, V$).}
Stack the estimated normalized inputs row-wise into $\mathcal{Z}_\ell$, with rows $Z_{\ell,at}^\top = N(\widehat{x}_{\ell-1,at})^\top$. At Block~1 these rows depend only on $t$; at every deeper block $\ell \ge 2$ they are recomputed in forward serial order for each background. Whenever a calibrated coordinate table $\mathcal{Q}_\ell = \mathcal{Z}_\ell Q^\top$ is available and $\mathcal{Z}_\ell$ has full column rank, $Q^\top = \mathcal{Z}_\ell^+ \mathcal{Q}_\ell$ recovers the projection directly (and analogously for key and value tables, with matching centering on both sides for contrast tables). When only $96$ replacement IDs are collected per anchor ($L=3,6$), we instead pool bilinear score measurements across $4{,}096$ pairs in Sect.~\ref{sec:refine-qk}.

\paragraph{Step 2: Output-Side Projections Through Ordered FFN Suffixes ($O$).}
For each anchor sample $i = (a,b)$ and block $\ell$, concatenate the $H$ calibrated replacement matrices in their head value bases, apply $D B_0^\top$ to map into the global orthogonal basis, and multiply by $r(\widehat{p}_{ab})$ to form $T_{\ell,i} \in \R^{d \times Hk}$. Differentiating final RMSNorm~\eqref{eq:norm} yields
\begin{equation}\label{eq:dn}
 DN(p) = \frac{1}{r(p)}\left(I - \frac{N(p)N(p)^\top}{d}\right).
\end{equation}
With $\xi_i = D y_{ab} \neq 0$, applying the orthogonal projector $\Pi_i = I - \xi_i \xi_i^\top / \|\xi_i\|^2$ cleanly eliminates the rank-one radial term in~\eqref{eq:dn}. Letting $K_{\ell,i} = J_{L,i} \cdots J_{\ell+1,i}$ denote the FFN Jacobian suffix following block $\ell$ (with $K_{L,i} = I$), the ideal calibrated responses obey
\begin{equation}\label{eq:pathfit}
 M_{\ell,i} = \Pi_i T_{\ell,i}
 = \underbrace{\Pi_i K_{\ell,i} J_{\ell,i}}_{D_{\ell,i}} A_\ell,
 \qquad A_\ell \in \R^{d \times Hk},
\end{equation}
where $A_\ell$ maps the concatenated head value coordinates into the residual basis. Pooling all samples yields the closed-form normal equations
\[
 \left(\sum_i D_{\ell,i}^\top D_{\ell,i}\right) A_\ell
 = \sum_i D_{\ell,i}^\top M_{\ell,i},
\]
which are invertible whenever the composite operators $\{D_{\ell,i}\}$ have trivial common null space, i.e., $\bigcap_i \ker(D_{\ell,i}) = \{0\}$ (because the FFN suffixes $K_{\ell,i} J_{\ell,i}$ vary with $i$, merely having non-parallel terminal rays $\xi_i$ does not by itself guarantee invertibility). We initialize with $J_{\ell,i} = I$, then refresh the suffixes using the FFN maps recovered in Sect.~\ref{sec:ffn}. Combining each $d\times k$ column block of $A_\ell$ with head $h$'s value map produces $P_{\ell h} = O_{\ell h} V_{\ell h}$, which is subsequently refined in Sect.~\ref{sec:refine-vo}.

\section{Recovering SwiGLU Parameters Across Blocks}\label{sec:ffn}

Double-centering the terminal grid~\eqref{eq:add} exposes the \emph{sum} of all $L$ nonlinear SwiGLU feed-forward updates ($\Dbl p = \Dbl \sum_{\ell=1}^L F_\ell(z_{\ell,ab})$). Extracting every individual neuron across all $L$ blocks ($352$, $528$, and $1{,}056$ neurons at $L=2,3,6$) poses three fundamental ambiguities:
\begin{enumerate}
\item \textbf{Cross-Block Entanglement:} How do we separate the summed grid output into individual maps $F_1, \ldots, F_L$?
\item \textbf{Intra-Block Superposition:} Within each block, how do we disentangle $m = 176$ neurons in residual dimension $d = 64$?
\item \textbf{Gate--Up Symmetry:} At leading quadratic order, each neuron is symmetric under exchanging its gate and up directions---how do we identify which vector drives $\SiLU(\cdot)$, together with its exact sign and scale?
\end{enumerate}
We resolve all three ambiguities via serial $L$-block quadratic grid regression, joint symmetric slice factorization, odd-part dual-gate estimation, and iterative full-nonlinear residual peeling (with the reverse-order path-based variant used in the dense $L=2$ protocol detailed in Appendix~\ref{sec:ffn-paths}).

\subsection{Even--Odd Decomposition and Multilayer Quadratic Grid Regression}\label{sec:ffn-quad}

Suppress the block index $\ell$ and write $t_j = g_j^\top z$ and $w_j = u_j^\top z$. Applying the exact sigmoid identity $2\sigma(t) = 1 + \tanh(t/2)$ splits every SwiGLU layer into an \emph{even} quadratic component $B(z,z)$ and an \emph{odd} higher-order residual:
\begin{align}
 F(z) &= \frac{1}{2}\sum_{j=1}^m d_j\, t_j w_j \bigl(1 + \tanh(t_j/2)\bigr),\nonumber\\
 B(z,z) &= \frac{1}{2}\bigl(F(z) + F(-z)\bigr)
         = \frac{1}{2}\sum_{j=1}^m d_j\, t_j w_j .
 \label{eq:ffneven}
\end{align}
Crucially, $-z$ enters only as an algebraic identity; unlike continuous antipodal attacks~\cite{GLU}, we never query $-z$ directly. For each output coordinate $k \in \{1,\ldots,d\}$, the symmetric matrix slice $B_k = \frac{1}{4}\sum_{j=1}^m (d_j)_k (g_j u_j^\top + u_j g_j^\top)$ satisfies $B(z,z)_k = z^\top B_k z$. Because $|\tanh s| \le |s|$, the $j$-th neuron's odd term has norm at most $\|d_j\||t_j|^2|w_j|/4$, motivating a quadratic initialization when gate pre-activations are modest (without implying a relative bound under cancellation).

\paragraph{Serial $L$-Block Quadratic Design.}
Let $q = d(d+1)/2 = 2{,}080$, let $\phi(z) \in \R^q$ stack the $d$ squares $z_i^2$ and scaled cross-products $\sqrt{2}\,z_i z_j$ ($i < j$), and pack each symmetric slice $B_k^{(\ell)}$ with the same off-diagonal scaling into column $k$ of $\Theta_\ell \in \R^{q \times d}$. From~\eqref{eq:grid}, the pre-FFN input to block $\ell$ depends serially on all preceding updates:
\begin{equation}\label{eq:serialff}
 v_{\ell,ab} = E_b + S_{\ell,a} + \sum_{j < \ell} F_j(z_{j,ab}),
 \qquad z_{\ell,ab} = N(v_{\ell,ab}).
\end{equation}
On the initial pass we omit unknown nonlinear updates $F_j$; in every subsequent pass we recompute~\eqref{eq:serialff} in forward order using the current FFN estimates. Defining $(\Phi_\ell)_{ab,:} = \phi(\widehat{z}_{\ell,ab})^\top$, stacking $\Theta_1,\ldots,\Theta_L$ vertically into $\Theta \in \R^{Lq \times d}$, and double-centering each column yields the joint ridge regression
\begin{equation}\label{eq:ffngrid}
 X = \Dbl \bigl[\,\Phi_1 \;\; \cdots \;\; \Phi_L\,\bigr], \qquad
 (X^\top X + \Lambda)\widehat{\Theta} = X^\top \Dbl\widehat{p},
\end{equation}
where $\Lambda$ is a block-diagonal ridge matrix (initialized at $0.005$ times the mean diagonal of $X^\top X$ for $L=2$). With $A = 224$ backgrounds and $v = 256$ terminals, $X$ has $57{,}344$ rows and $2{,}080 L$ columns ($4{,}160$, $6{,}240$, and $12{,}480$ columns for $L=2,3,6$), sharing one normal matrix across all $64$ outputs.

\begin{remark}[Why Input Variation Separates Blocks and Dimension Limits]
The only mechanism separating $\Theta_1, \ldots, \Theta_L$ in~\eqref{eq:ffngrid} is the variation among block inputs $z_{1,ab}, \ldots, z_{L,ab}$ induced by the cumulative shifts $S_{\ell,a}$ and earlier FFNs. If every block shared the same input $N(p_{ab})$, then $\Phi_1 = \cdots = \Phi_L$ and only the sum $\sum_\ell \Theta_\ell$ would be observable. Furthermore, double-centering limits $\rank X \le (A-1)(v-1)$, so unregularized recovery of arbitrary quadratic slices requires $Lq \le (A-1)(v-1)$ ($12{,}480 \le 56{,}865$ at $L=6$). Strong correlation between neighboring blocks can still leave substantial cross-block leakage on pass~1, which we eliminate via iterative full-nonlinear peeling in Sect.~\ref{sec:refit-units} (or, in the dense $L=2$ protocol, by reverse-order path separation via backward fixed-point inversion~\eqref{eq:ffnback}, rank-one Jacobian lifting~\eqref{eq:ffnlift}, and symmetric Sylvester extraction~\eqref{eq:ffnsyl}; see Appendix~\ref{sec:ffn-paths}).
\end{remark}

\subsection{Joint Symmetric Slice Factorization into Neuron Atoms}\label{sec:ffn-factor}

Within each block, the exact same $m = 176$ neurons contribute across all $d = 64$ output slices. Because $m > d$, no individual slice $B_k$ can resolve all neurons; we jointly factor the $3$-way tensor $B = \sum_{j=1}^m c_j \otimes H_j$, where each symmetric atom $H_j = (\alpha_j \beta_j^\top + \beta_j \alpha_j^\top)/2$ has rank two with one positive eigenvalue $\lambda_+ > 0$ and one negative eigenvalue $\lambda_- < 0$ for linearly independent $(\alpha_j, \beta_j)$. We apply a two-phase heuristic (iteration counts and batch sizes are listed in Appendix~\ref{app:ffn-details}):
\begin{enumerate}
\item \textbf{Greedy Alternating Atom Extraction:} From random unit output vectors $q \in \R^d$, alternate contracting the residual tensor along $q$ (retaining only its largest positive and most negative eigenpairs, normalized in Frobenius norm to form $H$) with contracting back against $H$ to update $q$. Opposite-sign candidates are ranked by final contraction norm weighted by $(-2\lambda_-\lambda_+)^{1/4}$; near duplicates are discarded, a batch of top atoms is admitted, all $\{c_j\}$ are refit by linear least squares, and the process repeats until $m = 176$ atoms are collected.
\item \textbf{Joint Tangent-Space Refinement:} Simultaneously update all pairs $(c_j, H_j)$ via the linearization $\sum_j (\delta c_j \otimes H_j + c_j \otimes \delta H_j)$, constraining $\delta H_j$ to the rank-two tangent space $PY + YP - PYP$ (orthogonal to $H_j$ to fix Frobenius scale, where $P$ projects onto the range of $H_j$), followed by rank-two truncation, merging overlapping atoms, and refilling vacancies. Weak or nearly coincident neurons can defeat this non-convex step and are repaired in Sect.~\ref{sec:refit-units}.
\end{enumerate}

\subsection{Identifying Each Neuron's Gate Direction, Sign, and Scale}\label{sec:ffn-gate}

\begin{figure}[!tbp]
\centering
\begin{tikzpicture}[x=1cm,y=1cm,>=Stealth,font=\sffamily\scriptsize,text=figink,
 gatea/.style={draw=figteal,very thick},gateb/.style={draw=figgold,thick,dashed}]
\foreach \offset/\name in {0/{(a) Even component},6.03/{(b) Odd component}}{
 \begin{scope}[shift={(\offset,0)}]
 \node[font=\sffamily\footnotesize\bfseries] at (2.55,3.55) {\name};
 \draw[figink!16] (.3,.2) rectangle (4.8,3.14);
 \draw[figink!16] (.3,1.67)--(4.8,1.67);
 \foreach \x/\txt in {.3/{$-2$},1.425/{$-1$},2.55/{$0$},3.675/{$1$},4.8/{$2$}}{
  \draw[figink!18] (\x,.2)--(\x,3.14);
  \node[below=2pt] at (\x,.2) {\txt};}
 \node at (5.1,.18) {$t$};
 \end{scope}}
\foreach \y/\v/\w in {.2/0/{-4},1.67/2/0,3.14/4/4}{
 \node[left=2pt] at (.3,\y) {$\v$};
 \node[left=2pt] at (6.33,\y) {$\w$};}
\draw[gatea,domain=-2:2,samples=81] plot ({2.55+1.125*\x},{.2+.735*\x*\x});
\draw[gateb,domain=-2:2,samples=81] plot ({2.55+1.125*\x},{.2+.735*\x*\x});
\draw[gatea,domain=-2:2,samples=81] plot ({8.58+1.125*\x},{1.67+.3675*\x*\x*(2/(1+exp(-\x))-1)});
\draw[gateb,domain=-2:2,samples=81] plot ({8.58+1.125*\x},{1.67+.3675*\x*\x*(2/(1+exp(-2*\x))-1)});
\node[fill=white,inner sep=2pt] at (2.55,2.27) {Both equal $t^2$};
\draw[gatea] (1.44,-.57)--(2.12,-.57);
\node[anchor=west] at (2.24,-.57) {Gate along $\alpha$};
\draw[gateb] (6.33,-.57)--(7.01,-.57);
\node[anchor=west] at (7.13,-.57) {Gate along $\beta$};
\end{tikzpicture}
\caption{Why a quadratic atom cannot distinguish gate from up directions. Along an illustrative line ($u=t$, $v=2t$, $s=1$, $c=1/2$), assigning the gate to $\alpha$ vs.\ $\beta$ yields the identical even quadratic part $t^2$ (left), whereas their odd parts $t^2\tanh(t/2)$ and $t^2\tanh(t)$ diverge (right). The plot illustrates the even--odd function-value decomposition~\eqref{eq:ffneven} and dual-gate parameterization~\eqref{eq:oddcols} (whereas~\eqref{eq:ffngate} gives the corresponding odd derivative); the estimator never queries continuous lines.}\label{fig:gates}
\end{figure}
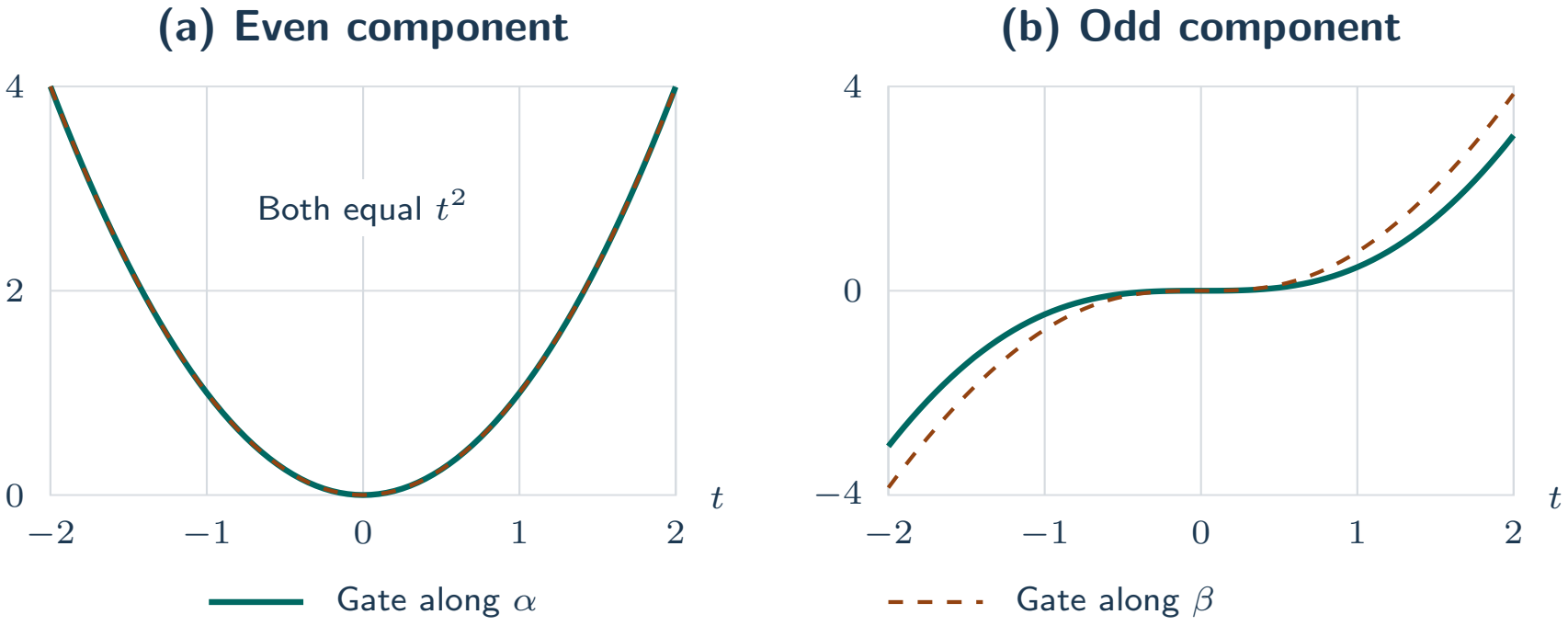

For each recovered rank-two atom $H = \lambda_+ w w^\top + \lambda_- q q^\top$ ($\lambda_+ > 0 > \lambda_-$, orthonormal $w,q$), setting $\alpha = \sqrt{\lambda_+}w + \sqrt{-\lambda_-}q$ and $\beta = \sqrt{\lambda_+}w - \sqrt{-\lambda_-}q$ yields $z^\top H z = u v$ ($u = \alpha^\top z$, $v = \beta^\top z$). As illustrated in Figure~\ref{fig:gates}, the quadratic term is invariant under swapping $\alpha \leftrightarrow \beta$, so the \emph{odd} part of SwiGLU must break the symmetry.

\paragraph{Grid-Based Dual-Gate Estimation ($L=3, 6$).}
In the compact multilayer protocol, we identify all $Lm$ gates directly from the terminal grid residual (after subtracting the quadratic approximation) by temporarily allowing \emph{two} competing gate scales $(s,t)$ per neuron:
\begin{align}
 f(z; s, t) &= c\, u v \Bigl[1 + \tanh\!\bigl((su + tv)/2\bigr)\Bigr], \nonumber\\
 \partial_s f(z; 0, 0) &= \tfrac{1}{2} c\, u^2 v, \qquad
 \partial_t f(z; 0, 0) = \tfrac{1}{2} c\, u v^2 .
 \label{eq:oddcols}
\end{align}
Evaluating these two cubic columns on the estimated block inputs $\widehat{z}_{\ell,ab}$, a joint least-squares solve estimates $(s, t)$ simultaneously with small adjustments to the output and input directions. For unit $(\alpha, \beta)$, we keep whichever coefficient has the larger magnitude---swapping $\alpha \leftrightarrow \beta$ if needed so $t = 0$---and then switch to the exact nonlinear SwiGLU map. Crucially, the cubic columns in~\eqref{eq:oddcols} are computed purely on local estimates without querying continuous lines or third derivatives from the oracle. (In the dense $L=2$ protocol, gates are instead selected from the odd-derivative residual along the calibrated insertion paths~\eqref{eq:ffngate}; see Appendix~\ref{sec:ffn-paths}.)

Under either estimator, setting
\[
 g_j = s\alpha_j, \qquad u_j = 2\beta_j/s, \qquad d_j = c_j
\]
preserves the quadratic atom for either sign of $s$ (transferring a gate norm $\kappa$ via $|s| = \kappa/\|\alpha_j\|$, where $\|\alpha_j\|^2 = \lambda_+ - \lambda_-$; a fixed scalar can be balanced between $u_j$ and $d_j$ without altering $d_j u_j^\top$).

\subsection{Iterative Nonlinear Subtraction and Weak-Neuron Repair ($L=3, 6$)}\label{sec:refit-units}

At $L=3$ and $L=6$, a good fit to the \emph{total} quadratic sum $\sum_\ell B^{(\ell)}$ on pass~1 can still mask canceling errors of opposite sign across adjacent blocks, leaving weak or mixed neurons unrecovered. To peel out these remaining neurons cleanly, we exploit an iterative \emph{full-nonlinear subtraction} strategy:

\paragraph{Full-Nonlinear Residual Peeling.}
For each block $\ell$, let $\mathcal{T}_\ell$ denote the subset of currently recovered neurons judged reliable based on gate strength, output norm, and pairwise correlation. We subtract their \emph{complete nonlinear} SwiGLU outputs---not merely their quadratic parts, which would leave their odd residuals behind to contaminate the next factorization---to form the unexplained terminal residual:
\begin{equation}\label{eq:subtract}
 R_{\rm rem} = \Dbl\!\left[\widehat{p} - \sum_{\ell=1}^L \sum_{j \in \mathcal{T}_\ell} \widehat{f}_{\ell j}(\widehat{z}_\ell)\right].
\end{equation}
We then re-solve~\eqref{eq:ffngrid} with $R_{\rm rem}$ in place of $\Dbl\widehat{p}$, \emph{increasing the ridge penalty $\Lambda_\ell$ on blocks that already have a high retained fraction $f_\ell = |\mathcal{T}_\ell|/m$} so that well-recovered blocks absorb less of the remaining signal and force it into the under-recovered blocks. For each block $\ell$, we factor $m - |\mathcal{T}_\ell|$ replacement atoms, estimate their signed gates, and recompute all downstream inputs via~\eqref{eq:serialff}.

Across passes, suspect units---flagged by anomalous output norms, weak gate strengths, or high pairwise correlations---are temporarily removed and replaced only when the residual orthogonal to the observed rays decreases (the full $L=3$ and $L=6$ threshold schedules and adaptive penalty formula $\Lambda_\ell$ are documented in Appendix~\ref{app:ffn-details}). On six-block model~A, this peeling schedule reduced the diagnostic relative quadratic tensor error in Block~5 monotonically from $0.801$ after pass~1 to $0.668$, $0.537$, $0.383$, and $0.251$ across the next four passes (measured against reference weights strictly for diagnosis; the solver itself uses only estimated quantities). Achieving $10^{-11}$--$10^{-8}$ final accuracy requires the coupled refinement in Sect.~\ref{sec:refine}.

\section{Coupled Numerical Refinement from Archived Logits}\label{sec:refine}

After Sects.~\ref{sec:heads}--\ref{sec:ffn}, the dense two-block protocol already yields a complete executable candidate, whereas the compact three- and six-block protocols have recovered the grid geometry, all $L$ SwiGLU FFNs, and block-level aggregate value maps $P_\ell$---leaving per-head value--output products $P_{\ell h}$ and full-band rotary products $M_{\ell hp}^{QK}$ to be initialized and refined below. Across all depths, two major error sources remain: (i)~quadratic initializers omit odd SwiGLU components and propagate input errors down the serial stack; and (ii)~the slowest rotary frequency $\omega_7$ completes only $\approx 1.29$~radians over the entire $4{,}096$-token context, making single-pair estimation severely ill-conditioned. Without issuing any new oracle queries, we eliminate both error sources by alternating damped local least-squares (Levenberg--Marquardt~\cite{Marquardt}) updates across the terminal grid and the finite-length sweep residuals.

\subsection{Coupled Multilayer FFN and Geometry Refinement on the Grid}\label{sec:refine-ffn}

Reparameterize each neuron by unit directions $\alpha, \beta \in \R^d$, positive gate length $\kappa > 0$, and output vector $c \in \R^d$ (absorbing scalar factors). Writing $u = z^\top \alpha$, $v = z^\top \beta$, and $s = \sigma(\kappa u)$, the neuron outputs $2 s u v c$, whose exact parameter differential at fixed $z$ is
\begin{align}
 \delta f ={}& 2 s u v\, \delta c + 2 c \Bigl[
 s v \bigl(1 + \kappa u (1-s)\bigr)\, z^\top \delta\alpha
 + s u\, z^\top \delta\beta \nonumber\\
 &\hspace{42mm}{}+ s(1-s) u^2 v\, \delta\kappa \Bigr],
 \label{eq:localff}
\end{align}
subject to the tangency constraints $\alpha^\top\delta\alpha = \beta^\top\delta\beta = 0$.

\paragraph{Triangular Serial Coupling ($L=3, 6$).}
In deeper stacks, holding downstream FFN inputs fixed ignores how corrections in early blocks shift the inputs to later blocks. Let $b_{\ell,i}$ denote the sum of direct parameter differentials~\eqref{eq:localff} over all neurons in block $\ell$ at grid cell $i = (a,b)$. Differentiating the serial recurrence~\eqref{eq:serialff} couples all $L$ blocks, the input embeddings, and the cumulative shifts into a triangular forward recurrence (suppressing $i$):
\begin{align}
 \delta v_\ell &= \delta E_b + \delta S_{\ell,a} + \sum_{j < \ell} t_j, \nonumber\\
 t_\ell &= b_\ell + (J_\ell - I)\,\delta v_\ell, \qquad
 \delta p = \delta E_b + \delta S_{L,a} + \sum_{\ell=1}^L t_\ell,
 \label{eq:coupled}
\end{align}
where $t_\ell$ is the total output change of block $\ell$'s FFN. Let $\mathcal{L}$ be the linear operator mapping all parameter increments $(\delta E, \delta S, \{\delta\text{FFN}_\ell\})$ to $\delta p$, and let $\mathcal{P}$ apply the radial projector $\Pi_i$ cell-wise (which eliminates unknown terminal radius errors since $\Pi_i \xi_i = 0$). Comparing the current candidate $p^{\rm cand}$ against the ray target $\widehat{p}$, we solve the damped normal equations
\begin{equation}\label{eq:cg}
 \bigl(\mathcal{L}^* \mathcal{P} \mathcal{L} + \lambda I\bigr)\delta
 = \mathcal{L}^* \mathcal{P}\bigl(\widehat{p} - p^{\rm cand}\bigr)
\end{equation}
via matrix-free conjugate gradients, applying $\mathcal{L}$ in forward block order and its adjoint $\mathcal{L}^*$ in reverse order without ever forming the dense Jacobian. After each outer step, we renormalize $(\alpha,\beta)$, update the readout metric~\eqref{eq:metric}, refresh the embedding origin via~\eqref{eq:origin}, and re-regress the aggregate maps $P_\ell$.

\paragraph{Two-Block Variant ($L=2$).}
In the dense two-block protocol, inner solves instead freeze both FFN input grids on a $128\times 128$ subgrid and replace $\mathcal{P}$ in~\eqref{eq:cg} by $(\Dbl\mathcal{P}\Dbl)^2$, refreshing inputs via fixed-point substitution~\eqref{eq:ffnback} between rounds (details in Appendix~\ref{app:num-round}).

\subsection{Pooled Multi-Pair Refinement of Rotary Products}\label{sec:refine-qk}

Because a single pair $(a,b)$ provides only one scalar per rotary band and poorly constrains slow frequencies, we pool length-sweep residuals across many pairs to update every complex rank-one factor $(q_p, \kappa_p)$ directly.

\paragraph{Step 1: Channel Separation and Arbitrary-Gap Linearization.}
For each pair $i = (a,b)$, form the $d \times LH$ matrix $A_i$ of limiting head directions in normalized residual coordinates:
\begin{equation}\label{eq:axes}
 A_{i,\ell h} = T_{\ell,i}^{\rm suf} D_{\ell h,b}, \qquad
 T_{\ell,i}^{\rm suf} = DN(p_{ab})\, J_{L,i} \cdots J_{\ell,i}.
\end{equation}
Whenever $A_i$ has full column rank, applying $A_i^+$ to the metric-aligned logit differences separates all $LH$ scalar channels (adopting the sign convention $Y_{n-1} - Y_n$, the negative of Sect.~\ref{sec:probes}). For one head with frozen query, write $s_* = s(b,b;0)$, $s(b,a;j) = c^\top f_j$ (cosine and negative sine features), $S_n = e^{s_*} + \sum_{j=1}^n e^{c^\top f_j}$, $w_n = e^{s_*}/S_n$, and $H_n = S_n^{-1}\sum_{j=1}^n e^{c^\top f_j} f_j$. To avoid catastrophic cancellation, the scaled contrast $a_n = n(n+1)(w_{n-1} - w_n)$ is evaluated directly as $n(n+1) e^{s_* + c^\top f_n} / (S_{n-1} S_n)$. Differentiating $w_n$ gives $\delta w_n = w_n[(1-w_n)\delta s_* - H_n^\top \delta c]$, and subtracting across any length gap $m' < n$ yields the exact log-sensitivity:
\begin{align}
 \delta\log(w_{m'} - w_n)
 &= (1 - w_{m'} - w_n)\,\delta s_* \nonumber\\
 &\quad + \left(\frac{w_n H_n - w_{m'} H_{m'}}{w_{m'} - w_n}\right)^\top \delta c,
 \label{eq:wide}
\end{align}
which simplifies at adjacent lengths ($m' = n-1$) to $(f_n - H_n - H_{n-1})^\top \delta c$ plus the self-score term.

\paragraph{Step 2: Multi-Pair Pooling Across Fast and Slow Bands.}
For inputs $x = Z_{\ell,ab}$ and $y = Z_{\ell,aa}$, the complex band-$p$ coefficient is $C_{ip} = x^\top M_{\ell hp}^{QK} y = (x^\top q_p)\ov{(y^\top \kappa_p)} / \sqrt{k}$, with differential
\[
 \delta C_{ip} = \frac{1}{\sqrt{k}}\Bigl[
 (x^\top \delta q_p)\,\ov{(y^\top \kappa_p)}
 + (x^\top q_p)\,\ov{(y^\top \delta\kappa_p)}
 \Bigr].
\]
In the compact multilayer protocol ($L=3,6$), we pool $4{,}096$ calibration pairs: for the first six rotary bands, whitened spectral initialization and alternating linear solves recover the rank-one complex factors directly; for the slowest two bands (where temporal columns are nearly collinear), we first extract $2$-dimensional real subspaces from the better-conditioned temporal combinations and then fit the small complex matrices inside those subspaces, rebalancing factor norms without changing $M_{\ell hp}^{QK}$. (In the dense $L=2$ protocol, two bands are instead updated jointly per head via the projected damped normal system~\eqref{eq:qkupdate}; see Appendix~\ref{app:num-round}.)

\subsection{Joint Attention Corrections and Finite-Length Bias Refresh}\label{sec:refine-vo}

Once the FFN suffixes are known, individual value--output products $P_{\ell h}$ are initialized from the replacement equations~\eqref{eq:pathfit}. In the dense two-block protocol, regressing the calibrated insertion equations on centered normalized inputs and truncating to rank $k$ yields $P_{\ell h}$ directly. In the compact three- and six-block protocols, because the replacement rows retain an uncalibrated token-dependent scale, we first estimate each head's per-row scale factors and solve the rank-$k$-truncated regression to recover each $P_{\ell h}$ up to a single per-head scalar; we then fit the four per-head scalar ratios within block $\ell$ against the grid-estimated block sum $P_\ell = \sum_{h=1}^H P_{\ell h}$. Thereafter, length sweeps further distinguish individual heads because their scalar contrasts $a_{\ell h,n}$ differ across $h$.

\paragraph{Joint QK + VO Linear Solve ($L=3, 6$).}
Holding limiting inputs and suffixes fixed during an inner step and writing $\Delta Z_\ell = Z_{\ell,ab} - Z_{\ell,aa}$, the first-order change in a scaled length difference couples score updates and value updates linearly:
\begin{equation}\label{eq:vo}
 \sum_{\ell=1}^L \sum_{h=1}^H a_{\ell h,n}
 \Bigl[A_{i,\ell h}\,\delta\log a_{\ell h,n}
       + T_{\ell,i}^{\rm suf}\,\delta P_{\ell h}\,\Delta Z_\ell\Bigr].
\end{equation}
At $L=6$, the solver evaluates $a_{\ell h,n}$ at the current scores, approximates the log derivative~\eqref{eq:wide} at zero scores, and compresses temporal measurements into $19$ contrasts, forming a joint linear system over $49{,}152$ real score-factor coordinates and $98{,}304$ value-product coordinates. Letting $Q_{\ell h}^\perp$ and $R_{\ell h}^\perp$ project onto the orthogonal complements of the current column and row spaces of $P_{\ell h}$, the objective adds two structural regularizers for $P'_{\ell h} = P_{\ell h} + \delta P_{\ell h}$:
\[
 \sum_{\ell=1}^L \left\|\sum_{h=1}^H P'_{\ell h} - P_\ell\right\|_F^2
 \quad\text{and}\quad
 \sum_{\ell=1}^L \sum_{h=1}^H \bigl\|Q_{\ell h}^\perp\, P'_{\ell h}\, R_{\ell h}^\perp\bigr\|_F^2,
\]
enforcing consistency with the grid-estimated block sum $P_\ell$ while penalizing motion normal to the rank-$k$ manifold, followed by rank-$k$ truncation. (The two-block variant instead projects out the current score-response span during value regression and restores one scalar per head from the linearized grid shifts.)

\paragraph{Exact Finite-Length Residuals and Candidate Extrapolation Bias.}
To eliminate the $O(n^{-1})$ frozen-query approximation error during outer iterations, we recompute the exact finite-length forward trajectory of the candidate on every measured length:
\[
 v_\ell(n) = x_{\ell-1}(n) + U_{\ell,a}
 + \sum_{h=1}^H w_{\ell h}(n)\, P_{\ell h}\bigl[N(x_{\ell-1}(n)) - Z_{\ell,aa}\bigr],
\]
where $w_{\ell h}(n)$ uses the actual length-dependent query. Deeper runs use this exact forward residual directly, and also subtract the candidate's finite-length extrapolation bias
\begin{equation}\label{eq:bias}
 b^{\rm cand}_{ab} = 2 Y^{\rm cand}_{4095} - Y^{\rm cand}_{2047}
                    - W^{\rm cand} N(p^{\rm cand}_{ab})
\end{equation}
from the observed grid extrapolate before refitting the metric, FFNs, and attention heads (using only the candidate to compute the infinite-prefix limit). The dense two-block schedule instead uses a $20$-round schedule with a second-order moment expansion for Block-2 query drift and wide-gap final rounds (Appendix~\ref{app:num-round}). No stage accesses target gradients, and convergence of the coupled iteration is verified empirically in Sect.~\ref{sec:eval}.

\section{Experimental Evaluation}\label{sec:eval}

We evaluate end-to-end full-decoder extraction on nine randomly initialized models---three at each depth $L \in \{2, 3, 6\}$, labeled A, B, and C within each depth. Every run produces an executable decoder containing an independent embedding table, an independent untied readout, and distinct rotary attention and SwiGLU parameters in every block. Table~\ref{tab:overview} in Sect.~\ref{sec:intro} summarizes model scale, logical query budgets, and worst-case errors across depths; detailed per-block parameter and logit breakdowns appear in Tables~\ref{tab:layers}--\ref{tab:logits}, with per-family query ledgers and per-model results in Appendix~\ref{app:evidence}.

\subsection{Target Models, Observation Boundary, and Query Cost}\label{sec:eval-setup}

\paragraph{Target Architecture and Precision.}
All nine models share $v = 256$, $d = 64$, $H = 4$ heads of dimension $k = 16$ per block, FFN intermediate width $m = 176$, and untied input/output tables. The models are untrained: embedding and linear projection entries are drawn i.i.d.\ from $\mathcal{N}(0, 0.02^2)$, and all $2L+1$ RMSNorm gain vectors are drawn from $\mathcal{N}(1, 0.05^2)$. Every oracle query returns all $256$ last-position logits in float64. Inside the deeper solvers ($L=3,6$), selected intermediate matrix operations use float32 for speed while all outer residuals are evaluated in float64.

\paragraph{Logical Query Accounting.}
Reference weights were used strictly for diagnostics during method design and for independent scoring of the reconstructed models; during reconstruction, the estimator consumes only architecture constants, discrete token strings, and functions of their final logits. On the oracle side, a local collector exploits Lemma~\ref{lem:prefix} to share repeated-prefix computation across queries; this accelerates simulation without leaking internal states. Whenever a projected difference is stored, we charge \emph{both} complete endpoint strings. Duplicate strings are counted once per model, while evaluation tests and unused diagnostics are excluded (full per-family breakdown in Table~\ref{tab:cost}, Appendix~\ref{app:ev-ledger}). The $>26\times$ query difference between $L=2$ and $L=3,6$ stems strictly from switching between the two query protocols---not from increasing depth: the dense $L=2$ design queries full-vocabulary replacements over many pairs ($2^{25.19}$ distinct strings; $2^{25.20}$ before deduplication), whereas the compact $L=3,6$ protocol restricts replacements to $16$ anchor pairs and $96$ replacement IDs and shifts initial FFN extraction onto the joint grid ($2^{20.34}$ distinct / $2^{20.35}$ raw strings at $L=3$; $2^{20.47}$ distinct / $2^{20.48}$ raw strings at $L=6$, differing only in the number of replacement lengths). At $L=6$, these $2^{20.47}$ distinct strings span $2^{31.55}$ input tokens; these counts reflect logical sequence queries rather than live API wall-clock time. Replays and additional two-block trials under evolving solver versions are documented separately in Appendix~\ref{app:evidence}.

\subsection{Global-Gauge Parameter Recovery by Depth and Block}\label{sec:eval-params}

To evaluate parameter fidelity without leaking alignment information into the solver, a separate evaluator holds the ground-truth weights, folds all $2L+1$ gains into downstream maps, fits a \emph{single} global orthogonal matrix $U \in O(d)$ via the readout Procrustes alignment~\cite{Schoenemann}, and applies this same $U$ to both tables and all $L$ blocks. Heads are matched one-to-one \emph{within each block} (using the same head permutation across all eight rotary bands and $P_{\ell h}$), with \textbf{no permutation of blocks permitted}. Each block-level error equals the Frobenius norm of stacked parameter differences divided by the Frobenius norm of stacked reference arrays.

\paragraph{Neuron Matching Conventions.}
At $L=2$, neurons are matched by similarity of their output-weighted symmetric atoms and scored on signed gates $g_{\ell j}$ and outer products $d_{\ell j} u_{\ell j}^\top$; all $3 \times 352 = 1{,}056$ neurons across A, B, and C were assigned the correct gate role and sign (with small nonzero numerical direction error). At $L=3,6$, the evaluator matches neurons by maximizing the sum of gate cosine similarity and the product of up and down cosine similarities, then normalizes $u_{\ell j}$ (inversely rescaling $d_{\ell j}$ and aligning their joint sign) while leaving every gate's scale and sign completely untouched. Table~\ref{tab:layers} keeps these two FFN reporting conventions distinct, while Table~\ref{tab:overview} reports the corresponding worst-case embedding ($E$) and untied readout ($W$) errors across depths.

\begin{table}[!htbp]
\caption{Per-block worst relative Frobenius errors (in units of $10^{-9}$) over the three models at each depth. Dashes reflect the two FFN scoring conventions described in the text; every model recovers all gate, up, and down matrices. Embedding ($E$) and readout ($W$) errors appear in Tables~\ref{tab:overview} and~\ref{tab:individual}.}\label{tab:layers}
\centering\small
\begin{tabular*}{\linewidth}{@{\extracolsep{\fill}}crrrrrrr@{}}
\toprule
Depth & Block & $M^{QK}$ & $P$ & Gate & $d_j u_j^\top$ & Up & Down\\
\midrule
2 & 1 & 4.55 & 1.93 & 1.29 & 1.37 & --- & ---\\
  & 2 & 18.0 & 3.00 & 0.730 & 0.943 & --- & ---\\
\midrule
3 & 1 & 6.57 & 2.89 & 0.193 & --- & 0.172 & 0.178\\
  & 2 & 13.0 & 4.50 & 0.261 & --- & 0.228 & 0.255\\
  & 3 & 30.2 & 5.50 & 0.279 & --- & 0.240 & 0.275\\
\midrule
6 & 1 & 8.19 & 4.20 & 0.0441 & --- & 0.0423 & 0.0413\\
  & 2 & 19.2 & 6.19 & 0.0628 & --- & 0.0589 & 0.0583\\
  & 3 & 31.5 & 8.42 & 0.0861 & --- & 0.0825 & 0.0832\\
  & 4 & 46.5 & 9.62 & 0.106 & --- & 0.100 & 0.100\\
  & 5 & 57.5 & 11.4 & 0.121 & --- & 0.115 & 0.118\\
  & 6 & 74.9 & 12.6 & 0.119 & --- & 0.116 & 0.118\\
\bottomrule
\end{tabular*}
\end{table}

\paragraph{Depth Trends and Worst Individual Components.}
Two clear patterns emerge from Tables~\ref{tab:overview} and~\ref{tab:layers}:
\begin{itemize}
\item \textbf{Attention errors increase with block index:} At every depth, the largest block-level $M^{QK}$ and $P$ errors appear in the final block $L$ (for instance, at $L=6$, the worst block-level $M^{QK}$ error increases from $8.19\times 10^{-9}$ in Block~1 to $7.49\times 10^{-8}$ in Block~6). Note that these values are maxima across targets per block and describe an empirical trend rather than isolating a single causal mechanism. Individual head--band products can exceed block aggregates: across all $3 \times 192$ head--band products in the six-block exports, the single worst component error is $1.70\times 10^{-7}$.
\item \textbf{Coupled full-grid refinement achieves $10^{-11}$--$10^{-10}$ FFN and embedding accuracy:} Thanks to the triangular coupled grid solve~\eqref{eq:coupled}--\eqref{eq:cg}, embeddings and all $1{,}056$ SwiGLU neurons per six-block model achieve $10^{-11}$--$10^{-10}$ accuracy, with the single worst individual neuron component across all three six-block targets at $3.24\times 10^{-10}$.
\end{itemize}

\subsection{End-to-End Logit Fidelity and Replay}\label{sec:eval-logits}

Loading each exported representative back into the original decoder architecture (running from its own recovered table $\widehat{E}$), Table~\ref{tab:logits} evaluates end-to-end logit fidelity and top-1 agreement. At $L=2$, we test $2{,}360$ ordinary strings ($1{,}700$ random plus $660$ structured) and $96$ screened small-margin strings (Appendix~\ref{app:ev-eval}). At $L=3,6$, we test $1{,}280$ unseen short random strings ($256$ each at lengths $4$--$64$, no repeated IDs) plus all $4{,}096$ positions of three long strings per model (random, period-$31$, and concentrated-ID). Scoring all positions of long strings is strictly an owner-side test (prefixes are correlated and may overlap acquisition strings); the solver never observes non-terminal logits.

\begin{table}[!htbp]
\caption{End-to-end relative Frobenius logit errors (in units of $10^{-9}$) and top-1 agreement across all nine models ($88{,}776$ evaluated positions in total). Ranges span the three models at each depth; top-1 agreement counts pool all three models. ``Long strings, all positions'' scores every position of three length-$4{,}096$ strings per model (positions within a string are correlated).}\label{tab:logits}
\centering\small
\begin{tabular*}{\linewidth}{@{\extracolsep{\fill}}clrrr@{}}
\toprule
$L$ & Test suite & Rows / model & Relative error & Top-1 agreement\\
\midrule
2 & Ordinary, last position & 2,360 & 1.615--1.703 & 7,080 / 7,080\\
2 & Small margin, last position & 96 & 1.800--1.857 & 288 / 288\\
\midrule
3 & Short unseen, last position & 1,280 & 1.893--1.953 & 3,840 / 3,840\\
3 & Long strings, all positions & 12,288 & 1.473--1.689 & 36,864 / 36,864\\
\midrule
6 & Short unseen, last position & 1,280 & 3.654--3.680 & 3,840 / 3,840\\
6 & Long strings, all positions & 12,288 & 3.138--3.594 & 36,864 / 36,864\\
\bottomrule
\end{tabular*}
\end{table}

Across all nine models, ordinary and short-test relative logit errors stay within $1.615$--$3.680\times 10^{-9}$, with $100\%$ top-1 agreement on all $88{,}776$ positions in Table~\ref{tab:logits} ($7{,}368$ at $L=2$; $40{,}704$ each at $L=3,6$).

\paragraph{Archive Replays.}
Independent reconstructions from archived observations confirm post-collection stability (without enlarging the set of independent targets): two-block replays on A, B, and C reproduce ordinary logit errors of $1.571$--$1.702\times 10^{-9}$ and preserve all $7{,}368$ ordinary and small-margin top-1 predictions; six-block replays on models~B and~C (including a deduplicated-rounding sensitivity check) and additional two-block trials are reported in Appendix~\ref{app:evidence}.

\section{Conclusion}\label{sec:limits}
Repeating a discrete token ID turns prefix length into a controllable perturbation parameter via causal attention dilution, even when both the input embedding table and the untied readout are unknown. Analytically, our fixed-depth response theorem proves that for any depth $L$, rescaled adjacent-length differences isolate a shared mixture of $LH$ head profiles traversing ordered FFN suffixes with $O(n^{-1})$ truncation error, while the limiting terminal grid links the readout metric, embeddings, and summed nonlinear updates.

Empirically, combining spectral separation (up to $24$ co-frequency heads via masked minors and a third-order symmetric tensor lift), block assignment, iterative full-nonlinear SwiGLU peeling, and coupled damped least-squares refinement recovers executable full-decoder representatives across nine randomly initialized width-$64$ models ($3$ each at $L \in \{2, 3, 6\}$). Worst block-level relative Frobenius parameter errors are $1.80\times 10^{-8}$ ($L=2$), $3.02\times 10^{-8}$ ($L=3$), and $7.49\times 10^{-8}$ ($L=6$), held-out relative logit errors stay below $3.7\times 10^{-9}$, and top-1 agreement reaches $100\%$ across all $88{,}776$ evaluated test positions (Table~\ref{tab:logits}).

\bibliographystyle{splncs04}
\bibliography{bib}

@inproceedings{Tramer,
author={Florian Tram{\`e}r and Fan Zhang and Ari Juels and Michael K. Reiter and Thomas Ristenpart},
title={Stealing Machine Learning Models via Prediction {APIs}},
booktitle={25th USENIX Security Symposium},publisher={USENIX Association},
pages={601--618},year={2016}}

@inproceedings{CJM,
author={Nicholas Carlini and Matthew Jagielski and Ilya Mironov},
title={Cryptanalytic Extraction of Neural Network Models},
booktitle={Advances in Cryptology -- CRYPTO 2020},series={LNCS},volume={12172},publisher={Springer},
pages={189--218},year={2020}}

@inproceedings{CarliniHead,
author={Nicholas Carlini and Daniel Paleka and Krishnamurthy Dvijotham and Thomas Steinke and Jonathan Hayase and A. Feder Cooper and Katherine Lee and Matthew Jagielski and Milad Nasr and Arthur Conmy and Eric Wallace and David Rolnick and Florian Tram{\`e}r},
title={Stealing Part of a Production Language Model},
booktitle={Proceedings of the 41st International Conference on Machine Learning},series={Proceedings of Machine Learning Research},
volume={235},pages={5680--5705},publisher={PMLR},year={2024}}

@misc{LinMulti,
author={Xiaoen Lin and Ruijie Ma and Yi Chen and Hongbo Yu and Anyu Wang and Xiaoyun Wang},
title={Cryptanalytic Extraction of Multilayer {Transformers}},
howpublished={Cryptology ePrint Archive, Paper 2026/3082},year={2026}}

@misc{LinDeep,
author={Xiaoen Lin and Ruijie Ma and Jiaming Liu and Yi Chen and Hongbo Yu and Anyu Wang and Xiaoyun Wang},
title={Extracting Parameters from Deep {Transformers}},
howpublished={arXiv:2612.10685v1},year={2026}}

@misc{ShenPythia,
author={Yantian Shen and Yi Chen and Anyu Wang and Xiaoyun Wang},
title={Parameter Recovery of Parallel-Residual {Transformers} under Finite Precision: Attack on {Pythia-14M}},
howpublished={arXiv:2612.13092},year={2026}}

@misc{Tang,
author={Shi Tang and Sunan Wang},
title={Full-parameter Extraction of {GPT-2}},
howpublished={arXiv:2612.10948v1},year={2026}}

@misc{Gemma,
author={Ruijie Ma and Yi Chen and Hongbo Yu and Anyu Wang and Xiaoyun Wang},
title={Partial Parameter Recovery from {Gemma}-Style Architectures via Black-Box Queries: Identifiability and Limits},
howpublished={arXiv:2612.04026},year={2026}}

@misc{GLU,
author={Chunhui Shi and Xinwen Fu},
title={Cryptanalytic Extraction of Isolated Bias-Free {GLU} Feed-Forward Blocks by Antipodal Separation},
howpublished={arXiv:2608.06631},year={2026}}

@misc{LoRA,
author={Xujun Che and Xi Niu and Haopeng Zhang and Depeng Xu},
title={Recovering {LoRA} Adapter Weights from Log-Probabilities},
howpublished={arXiv:2612.00549},year={2026}}

@misc{Llama,
author={Hugo Touvron and Louis Martin and Kevin Stone and Peter Albert and Amjad Almahairi and others},
title={{Llama 2}: Open Foundation and Fine-Tuned Chat Models},
howpublished={arXiv:2307.09288},year={2023}}

@misc{SwiGLU,author={Noam Shazeer},title={{GLU} Variants Improve Transformer},
howpublished={arXiv:2002.05202},year={2020}}

@article{RoPE,
author={Jianlin Su and Murtadha Ahmed and Yu Lu and Shengfeng Pan and Wen Bo and Yunfeng Liu},
title={{RoFormer}: Enhanced Transformer with Rotary Position Embedding},
journal={Neurocomputing},volume={568},pages={127063},year={2024}}

@inproceedings{RMS,
author={Biao Zhang and Rico Sennrich},title={Root Mean Square Layer Normalization},
booktitle={Advances in Neural Information Processing Systems},volume={32},year={2019}}

@article{Marquardt,author={Donald W. Marquardt},
title={An Algorithm for Least-Squares Estimation of Nonlinear Parameters},
journal={Journal of the Society for Industrial and Applied Mathematics},
volume={11},number={2},pages={431--441},year={1963}}

@article{Schoenemann,author={Peter H. Sch{\"o}nemann},
title={A Generalized Solution of the Orthogonal {Procrustes} Problem},
journal={Psychometrika},volume={31},pages={1--10},year={1966}}

@inproceedings{Canales24,
author={Isaac Andr{\'e}s Canales-Mart{\'i}nez and Jorge Ch{\'a}vez-Saab and Anna Hambitzer and Francisco Rodr{\'i}guez-Henr{\'i}quez and Nitin Satpute and Adi Shamir},
title={Polynomial Time Cryptanalytic Extraction of Neural Network Models},
booktitle={Advances in Cryptology -- EUROCRYPT 2024},series={LNCS},volume={14653},publisher={Springer},
pages={3--33},year={2024}}

@inproceedings{Foerster24,
author={Hanna Foerster and Robert Mullins and Ilia Shumailov and Jamie Hayes},
title={Beyond Slow Signs in High-Fidelity Model Extraction},
booktitle={Advances in Neural Information Processing Systems},volume={37},
pages={19496--19522},year={2024}}

@inproceedings{Liu26,
author={Haolin Liu and Adrien Siproudhis and Samuel Experton and Peter Lorenz and Christina Boura and Thomas Peyrin},
title={Navigating the Deep: End-to-End Extraction on Deep Neural Networks},
booktitle={Advances in Cryptology -- EUROCRYPT 2026},series={LNCS},volume={16546},publisher={Springer},
pages={482--512},year={2026}}

@inproceedings{Asselineau26,
author={Roderick Asselineau and Patrick Derbez and Pierre-Alain Fouque and Brice Minaud},
title={Cryptanalytic Extraction of Deep Neural Networks with Non-Linear Activations},
booktitle={Advances in Cryptology -- CRYPTO 2026},series={LNCS},volume={16806},publisher={Springer},
pages={36--66},year={2026}}

@inproceedings{Chen26,
author={Zirui Chen and Shi Tang and Zhengchao Gao and Yongjia Su and Lingyue Qin and Xiaoyang Dong},
title={Algebraic Attack on Convolutional Neural Networks with Max Pooling},
booktitle={Advances in Cryptology -- CRYPTO 2026},series={LNCS},volume={16806},publisher={Springer},
pages={3--35},year={2026}}

@inproceedings{Bhattamishra,
author={Satwik Bhattamishra and Kulin Shah and Michael Hahn and Varun Kanade},
title={Provably Learning Attention with Queries},
booktitle={Proceedings of the 43rd International Conference on Machine Learning},series={Proceedings of Machine Learning Research},
volume={306},pages={7980--7998},publisher={PMLR},year={2026}}

@misc{WangMHA,
author={Sunan Wang and Hao Lei and Longxiang Wei and Qun Liu and Kai Hu and Meiqin Wang},
title={Cryptanalytic Extraction of Multi-Head Softmax Attention Models},
howpublished={Cryptology ePrint Archive, Paper 2026/1678},year={2026}}

@misc{KimMHA,
author={Sunyeop Kim and Insung Kim and Jian Guo},
title={Provably Learning Multi-Head Attention with Queries},
howpublished={arXiv:2608.03294v2},year={2026}}
\clearpage
\appendix
\renewcommand*{\theHsection}{appendix.\Alph{section}}
\renewcommand*{\theHsubsection}{\theHsection.\arabic{subsection}}
\section{Notation, Fixed-Depth Response Proof, and Masked Spectral Separation}\label{app:insertion}

\subsection{Summary of Notations}\label{app:notations}

Table~\ref{tab:notations} summarizes the main symbols for an $L$-block decoder, explicitly distinguishing pre-attention normalized states ($Z$) from pre-FFN normalized states ($z$). Throughout the proof below, the background $a$ and terminal ID $b$ are implicit in the frozen quantities and Jacobians.

\begin{table}[!htbp]
\caption{Summary of notations for an $L$-block decoder. Values in parentheses indicate the experimental configuration.}\label{tab:notations}
\centering\small
\begin{tabularx}{\linewidth}{@{}l X@{}}
\toprule
Symbol & Meaning\\
\midrule
$L,H,r_{\rm h}$ & Blocks ($2,3,6$), heads per block ($4$), total heads $r_{\rm h}=LH$\\
$v,d,k,m$ & Vocabulary size ($256$), residual width ($64$), head dimension ($16$), FFN width ($176$)\\
$E_t,W,B_0$ & Embedding of token $t$, untied readout $W=B_0 C$, orthonormal basis $B_0$ of $\col W$\\
$r(x),N(x)$ & RMS radius $\sqrt{x^\top x/d+\eps}$ ($\eps=10^{-5}$) and normalized state $x/r(x)$\\
$M_{\ell hp}^{QK},P_{\ell h}$ & Complex rank-1 rotary score matrix (band $p$) and value--output product $O_{\ell h}V_{\ell h}$\\
$F_\ell,G_\ell$ & SwiGLU map and residual block update $G_\ell(v)=v+F_\ell(N(v))$\\
$Y_n,Y_n(c),\Delta_n(c)$ & Baseline $\co(a^n b)$, lag-1 replacement $\co(a^{n-1}cb)$, and contrast $Y_n(c)-Y_n$\\
$\nabla_n X$ & Rescaled adjacent-length difference $n(n+1)(X_n-X_{n-1})$\\
$x_{\ell,at},p_{at}$ & Limiting state after block $\ell$ on $a^n t$, with $x_{0,at}=E_t$ and $p_{at}=x_{L,at}$\\
$U_{\ell,a},v_{\ell,at}$ & Background attention shift and pre-FFN residual $x_{\ell-1,at}+U_{\ell,a}$\\
$P_\ell,S_{\ell,a}$ & Aggregate block value map $\sum_h P_{\ell h}$ and cumulative shift $\sum_{j=1}^{\ell} U_{j,a}$\\
$Z_{\ell,at},z_{\ell,at}$ & Normalized inputs $N(x_{\ell-1,at})$ to attention and $N(v_{\ell,at})$ to the FFN\\
$K_{\ell h},S_{\ell h,n},D_{\ell h,t}$ & Frozen exp-score, baseline denominator, and value contrast $P_{\ell h}(Z_{\ell,at}-Z_{\ell,aa})$\\
$J_\ell,R,L_\ell$ & Jacobians $DG_\ell(v_{\ell,ab})$, $D(WN)(p_{ab})$, and suffix $RJ_L\cdots J_\ell$ ($L_{L+1}=R$)\\
$\psi_{\ell h}(n)$ & Common scalar length profile $-n(n+1)K_{\ell h}(b,a;n)/(S_{\ell h,n}S_{\ell h,n-1})$\\
$M,D$ & Readout metric $M=C^{-\top}C^{-1}$ and factor $M=D^\top D$\\
$\Dbl,\Pi_i$ & Grid double-centering operator and radial projector $I-\xi_i\xi_i^\top/\|\xi_i\|^2$\\
\bottomrule
\end{tabularx}
\end{table}

\subsection{Proof of the Fixed-Depth Response Theorem}\label{app:signal-setup}

Working in exact real arithmetic with fixed weights and extending~\eqref{eq:score} to all nonnegative integer lags, we prove a unified expansion for Theorem~\ref{thm:response} covering both $Y_n$ and $Y_n(c)$:
\begin{equation}\label{eq:app-joint}
\begin{aligned}
 Y_n(c) &= W N(p_{ab}) + \sum_{\ell=1}^{L}\sum_{h=1}^H
          L_\ell \frac{B_{\ell h}(c)}{S_{\ell h,n}} + e_n(c),\\
 B_{\ell h}(c) &= K_{\ell h}(b,b;0)\, D_{\ell h,b}
                + K_{\ell h}(b,c;1)\, D_{\ell h,c},\\
 \|e_n(c)\| &= O(n^{-2}), \qquad \|e_n(c) - e_{n-1}(c)\| = O(n^{-3}).
\end{aligned}
\end{equation}
The adjacent-difference bound $O(n^{-3})$ is essential because $\nabla_n$ scales differences by $n(n+1)$. All implicit constants may depend on $L$ and the fixed weights, and are uniform over the finite vocabulary $[v]$.

\paragraph{Difference-Controlled Remainder Classes ($\mathcal{E}_i$).}
Write $u \in \mathcal{E}_i$ when $\|u_n\| = O(n^{-i})$ and $\|u_n - u_{n-1}\| = O(n^{-i-1})$ for $n \ge 2$, and $+\,\mathcal{E}_i$ for an additive remainder in this class. Four elementary closure properties hold:
\begin{enumerate}
\item \textbf{Index shift:} Replacing $n$ by $n - c_1$ for any fixed integer $c_1$ preserves $\mathcal{E}_i$.
\item \textbf{Bilinear products:} If $u \in \mathcal{E}_i$ and $w \in \mathcal{E}_j$, differencing one factor at a time shows $\beta(u_n, w_n) \in \mathcal{E}_{i+j}$ for any fixed bilinear map $\beta$.
\item \textbf{Linearly growing denominators:} If $S_n \ge c_0 n$ ($c_0 > 0$) with $|S_n - S_{n-1}| = O(1)$, then $1/S_n \in \mathcal{E}_1$.
\item \textbf{Smooth linearization:} For $u \in \mathcal{E}_1$ and any $C^2$ map $f$ near $x$, $f(x + u_n) = f(x) + Df(x)\,u_n + \mathcal{E}_2$, because the Taylor remainder has derivative $O(n^{-1})$ along the segment from $u_{n-1}$ to $u_n$ of length $O(n^{-2})$.
\end{enumerate}
Since $\eps > 0$, normalization is smooth with $\|N(x)\| \le \sqrt{d}$, and orthogonality of rotary matrices yields uniform positive lower and finite upper bounds on the kernel values $k_j(q,z) = \exp s_{\ell h}(q,z;j)$, together with uniform finite upper bounds on its first two input derivatives across all lags $j \ge 0$ (the derivatives themselves need not be bounded away from zero, e.g., when $Q=0$, $k_j \equiv 1$ and all derivatives vanish). In particular, $S_{\ell h,n}^{-1} \in \mathcal{E}_1$.

\paragraph{Induction Over Blocks $\ell = 1, \ldots, L$.}
For every triple $(a,b,c) \in [v]^3$, let $u_{\ell,n}(c)$ be the terminal residual after block $\ell$ on $a^{n-1}cb$ minus $x_{\ell,ab}$, starting from $u_{0,n}(c) = 0$. Suppose inductively that $u_{\ell-1,n}(c) \in \mathcal{E}_1$ uniformly over all triples. Fix a head of block $\ell$ and suppress its indices. By smoothness of $N(\cdot)$, the normalized input at the terminal token $b$ is $q_n = q + \mathcal{E}_1$ ($q = Z_{\ell,ab}$). By causality, lag~$1$ (token $c$) sees the baseline prefix $a^{n-1}c$, so the induction hypothesis applied to $(a,c,a)$ at length $n-1$ gives its normalized input $z_n = z + \mathcal{E}_1$ ($z = Z_{\ell,ac}$). All earlier positions ($j \ge 2$) equal $y = Z_{\ell,aa}$ identically by Lemma~\ref{lem:prefix}.

Subtracting the constant background value $P y$ leaves only lags $0$ and $1$ in the head numerator:
\[
 k_0(q_n, q_n)\, P(q_n - y) + k_1(q_n, z_n)\, P(z_n - y) = B(c) + \mathcal{E}_1.
\]
Write the actual softmax denominator as $S_n + \delta_n$. The discrepancies at lags $0$ and $1$ are constant plus $\mathcal{E}_1$, while the $n-1$ background lags sum to
\[
 H_n = \sum_{j=2}^{n} \bigl(k_j(q_n, y) - k_j(q, y)\bigr) = O(1),
\]
since each summand is $O(\|q_n - q\|) = O(n^{-1})$. Splitting its adjacent difference into the newly added lag-$n$ term and the $n-2$ shared lags gives
\begin{align*}
 H_n - H_{n-1}
 &= \bigl(k_n(q_n, y) - k_n(q, y)\bigr)\\
 &\quad + \sum_{j=2}^{n-1} \bigl(k_j(q_n, y) - k_j(q_{n-1}, y)\bigr),
\end{align*}
where the first term is $O(n^{-1})$ and each of the $n-2$ shared terms is $O(\|q_n - q_{n-1}\|) = O(n^{-2})$, yielding $|H_n - H_{n-1}| = O(n^{-1})$. Hence $\delta_n \in \mathcal{E}_0$. Since both $S_n$ and $S_n + \delta_n$ grow linearly with bounded increments,
\[
 \frac{1}{S_n + \delta_n} - \frac{1}{S_n}
 = \frac{-\delta_n}{S_n(S_n + \delta_n)} \in \mathcal{E}_2.
\]
Each head in block $\ell$ thus contributes $P y + B(c)/S_n + \mathcal{E}_2$. Adding the incoming residual $u_{\ell-1,n}(c)$ and linearizing $G_\ell$ at $v_{\ell,ab}$ gives
\[
 u_{\ell,n}(c) = J_\ell\left(u_{\ell-1,n}(c)
 + \sum_{h=1}^H \frac{B_{\ell h}(c)}{S_{\ell h,n}}\right) + \mathcal{E}_2 \in \mathcal{E}_1,
\]
closing the induction. Unrolling from $\ell = 1$ to $L$ and linearizing $WN$ at $p_{ab}$ proves~\eqref{eq:app-joint} with the ordered suffix products in~\eqref{eq:paths}.

\paragraph{Baseline, Contrast, and Scaled Differences.}
Setting $c = a$ annihilates $D_{\ell h, a} = 0$ and recovers~\eqref{eq:base}. Subtracting~\eqref{eq:base} from~\eqref{eq:app-joint} at length $n$ yields
\begin{equation}\label{eq:app-insertion}
 \Delta_n(c) = \sum_{\ell=1}^{L} \sum_{h=1}^H
 \frac{K_{\ell h}(b,c;1)}{S_{\ell h,n}}\, L_\ell D_{\ell h,c} + \mathcal{E}_2.
\end{equation}
Applying the rescaled adjacent-difference operator $\nabla_n$ to each reciprocal denominator $1/S_{\ell h,n}$ directly yields the common scalar profile~\eqref{eq:profile} and leaves an $O(n^{-1})$ remainder (without bounding the numerical conditioning of head separation at finite lengths $n \le 4{,}095$).

\subsection{Diagonal Score Calibration Proof and Masked Spectral Separation ($L=3, 6$)}\label{app:masked-spectra}

\begin{proof}[Proof of Proposition~\ref{prop:diag}]
Under the rank-$k$ assumption, $\col(\mathcal{M}_b) = \col(\diag(e^{s_b}) X_{\ell,a} V_{\ell h}^\top)$, so rescaling rows by $\diag(u)$ maps $\col(\mathcal{M}_b)$ into $\col(\mathcal{M}_{b_0})$ and hence $(I - P_0)\diag(u)\mathcal{M}_b = 0$. For any real vector $t$, expanding the squared Frobenius norm yields
\begin{align*}
 \|(I - P_0)\diag(t)\mathcal{M}_b\|_F^2
 &= \operatorname{tr}\!\bigl(\mathcal{M}_b^\top \diag(t)(I - P_0)\diag(t)\mathcal{M}_b\bigr)\\
 &= t^\top \big[(I - P_0) \circ (\mathcal{M}_b \mathcal{M}_b^\top)\big] t,
\end{align*}
which is positive semidefinite and vanishes at $t = u$. Replacing $\mathcal{M}_b$ with an orthonormal basis of $\col(\mathcal{M}_b)$ preserves the kernel. A one-dimensional kernel and consistent positive sign therefore fix $u$ up to positive scaling, determining $s_b(c) - s_{b_0}(c)$ up to a $c$-independent constant.
\end{proof}

\paragraph{Step 1: Constructing the Collision-Free $9\times 9$ Spectral Array.}
For $L=3,6$, we first project differences over $1100 \le n \le 4095$ onto $36$ local singular directions estimated from every $24$-th difference per anchor pair $(a,b)$. Index rows and columns of a symmetric $9\times 9$ array by the nine signed fast frequencies
\[
 (\nu_0, \ldots, \nu_8) = (0, \omega_0, \ldots, \omega_3, -\omega_0, \ldots, -\omega_3).
\]
At entry $(i,j)$, record the Gaussian-windowed Fourier vector at $\nu_i + \nu_j$, apply the first-order denominator correction of Appendix~\ref{app:num-freq}, double nonzero second harmonics, and normalize each nonzero index by a common scale (undone when reading single frequencies). Candidate $(\text{center}, \text{std}, \text{scale})$ triples are
\begin{align*}
 &(2680,258,0.003),\quad (2800,215,0.003),\quad (2410,242,0.0035),\\
 &(2620,285,0.002),\quad (2710,238,0.004),\quad (2250,209,0.0025).
\end{align*}
In the product approximation (Sect.~\ref{sec:heads-spectral}), each head contributes its output direction times the rank-one symmetric matrix $\zeta\zeta^\top$, where prior to scaling $\zeta = (1, u_0, \ldots, u_3,\allowbreak \ov{u_0}, \ldots, \ov{u_3})^\top$.

We mask out all opposite-frequency pairs $(i, i+4)$ ($1 \le i \le 4$), whose sums all collide at zero, as well as the near-collision $2\omega_3 \approx \omega_2 - \omega_3$ (omitting $(4,4), (3,8)$, their conjugates $(8,8), (7,4)$, and transposes). This leaves $37$ upper-triangular entries ($7$ diagonal and $30$ strictly upper-triangular). In the implementation, whitening retains both symmetric halves, spanning $7 + 2\cdot 30 = 67$ ordered index pairs $(i,j)$; stacking their real and imaginary parts, taking the top $r_{\rm h} = LH$ right singular vectors, and dividing by their singular values yields whitened rows $F_{ij} \in \C^{1 \times r_{\rm h}}$.

\paragraph{Step 2: Rank-One Minor Equations and the $267$-Dimension Bound.}
A real separating vector $w \in \R^{r_{\rm h}}$ isolating one head makes the observed entries $F_{ij} w$ rank one. Every fully observed $2\times 2$ minor therefore imposes a linear constraint on the symmetric outer product $A = w w^\top$:
\[
 (F_{ik} w)(F_{jl} w) - (F_{il} w)(F_{jk} w)
 = F_{ik} A F_{jl}^\top - F_{il} A F_{jk}^\top \simeq 0.
\]
Stacking real and imaginary parts in Frobenius-preserving symmetric coordinates yields a Gram matrix on $r_{\rm h}(r_{\rm h}+1)/2$ variables:
\begin{itemize}
\item At $L=3$ ($r_{\rm h}=12$), there are $78$ symmetric coordinates, and reshaping the $12$ smallest Gram eigenvectors directly supplies $12$ symmetric matrices $A_1, \ldots, A_{12}$.
\item At $L=6$ ($r_{\rm h}=24$), there are $300$ symmetric coordinates. Treating the $37$ retained entries as formal variables, grouping their $703$ unordered products with repetition by the multiset of their four indices yields $201$, $203$, and $32$ groups with $1$, $2$, and $3$ admissible pairings, respectively. Since a group with $j$ pairings produces at most $j-1$ independent differences, the minor equations span at most $203 + 2\cdot 32 = 267$ complex dimensions (and the same real upper bound since the mask is conjugation-closed). Thus even at full rank $267$, the kernel has dimension at least $300 - 267 = 33$---nine more than $r_{\rm h} = 24$.
\end{itemize}

\paragraph{Step 3: Third-Order Symmetric Tensor Lift ($L=6$).}
Let $B_1, \ldots, B_{33}$ be the symmetric matrices from the $33$ smallest Gram eigenvalues. Whenever $w w^\top \in \operatorname{span}(B_1,\ldots,B_{33})$, every matrix slice of the third-order tensor $w^{\otimes 3}$ also lies in that span. Parameterizing $T_{ijk} = \sum_{\alpha=1}^{33} c_{\alpha i} (B_\alpha)_{jk}$ (automatically symmetric in $j,k$) over $33 \cdot 24 = 792$ coefficients, we retain the $24$ eigenvectors with smallest eigenvalues of the symmetry penalty $\frac{1}{2}\sum_{ijk} |T_{ijk} - T_{jik}|^2$. Contracting the first index of each selected tensor with the DC vector $z_0 = \Re(F_{00}^\top)$ produces $24$ symmetric matrices $A_1, \ldots, A_{24}$ using only the already-observed spectral entries.

\paragraph{Step 4: Joint Diagonalization.}
Given $A_1, \ldots, A_{r_{\rm h}}$ (from Step~2 at $L=3$ or Step~3 at $L=6$), define $A(t) = [A_1 t, \ldots, A_{r_{\rm h}} t]$. Ideally, $\operatorname{span}(A_1,\ldots,A_{r_{\rm h}}) = \operatorname{span}(w_1 w_1^\top, \ldots, w_{r_{\rm h}} w_{r_{\rm h}}^\top)$, so $A(t) = W_s \diag(W_s^\top t) C_s$ for $W_s = [w_1, \ldots, w_{r_{\rm h}}]$ and invertible $C_s$. Provided every $w_j^\top z_0 \neq 0$,
\[
 A(t) A(z_0)^{-1}
 = W_s \diag\!\left(\frac{w_j^\top t}{w_j^\top z_0}\right)_{j=1}^{r_{\rm h}} W_s^{-1}.
\]
Evaluating $t$ at the real and imaginary parts of $F_{0i}^\top$ ($1 \le i \le 4$) yields eight matrices sharing the eigenvector matrix $W_s$; when $W_s$ is invertible and the joint eigenvalue tuples are distinct across heads, these common eigenvectors identify the separating directions up to permutation and scaling. Numerically, candidate joint eigenvectors are scored by their rank-one residual excluding the first row and column---covering $50$ ordered positions among the $67$ retained entries---after which we normalize $z_0^\top w_j = 1$ and invert the whitening and local projection on $W_s^{-\top}$ to recover the head directions. (Neither the dimension count nor the symmetry equations guarantee exact numerical separation in all models.)

\subsection{SwiGLU Factorization Hyperparameters and Repair Schedules}\label{app:ffn-details}

\paragraph{Joint Symmetric Slice Factorization Settings (Sect.~\ref{sec:ffn-factor}).}
In the dense two-block protocol, greedy alternating atom extraction runs from $112$ random unit output starts $q \in \R^d$ with $8$ alternations per round, admitting at most $12$ atoms per batch until $m=176$, followed by $3$ joint tangent-space corrections of up to $22$ conjugate-gradient iterations each (merging overlapping atoms and refilling vacancies after the first correction). In the compact six-block protocol, initial factorization uses $96$ random starts, $7$ alternations, batches of $16$ atoms, and $3$ tangent-space corrections of up to $14$ conjugate-gradient steps.

\paragraph{Weak-Neuron Repair Criteria and Multilayer Schedules (Sect.~\ref{sec:refit-units}).}
\begin{itemize}
\item \textbf{Three-Block Repair ($L=3$):} Flags neuron pairs with normalized symmetric-matrix inner product magnitude above $0.22$ or output cosine magnitude above $0.63$, as well as individual units below $54\%$ of the layer median output norm or $70\%$ of the median gate strength, accepting replacements whenever the centered residual decreases.
\item \textbf{Six-Block Schedule ($L=6$):} Across passes $2$ through $6$ (with unit input directions), a neuron is retained in $\mathcal{T}_\ell$ if $\|c\| \in (0.00115, 0.0037)$ and $|s| > 0.09$ (passes $2$--$5$) or $|s| > 0.11$ (pass $6$). With retained fraction $f_\ell = |\mathcal{T}_\ell|/m$, the adaptive block penalty in~\eqref{eq:ffngrid} is
\[
 \Lambda_\ell = \frac{\lambda}{1 - f_\ell + 0.04}\,
 \frac{\operatorname{tr}(X^\top X)}{L q}\, I_q,
\]
with $\lambda = 0.012$ (pass $2$), $0.009$ (passes $3$--$5$), and $0.005$ (pass $6$). A final repair additionally flags units with output norm below $69\%$ of the layer median or $|s| \notin [0.118, 0.215]$, temporarily removes suspect units, refreshes downstream states and projected radii, and accepts replacements only when the residual orthogonal to the observed rays decreases (up to two repair rounds). These thresholds are tuned to the evaluated model family.
\end{itemize}

\section{Details of the Dense Two-Block Protocol}\label{app:numerics}

This appendix collects the $L=2$-specific stages of the dense two-block protocol used on models A, B, and C: the $8\times 8$ matrix pencil and rectangle head matching (Sect.~\ref{app:num-freq}), shared-space deweighting and three-background geometry initialization (Sect.~\ref{app:num-insert}), reverse-order path-based SwiGLU separation and gate estimation (Sect.~\ref{sec:ffn-paths}), and the two-block refinement schedule, finite-length moment expansion, and float32 rounding diagnostics (Sect.~\ref{app:num-round}). The compact three- and six-block protocols instead use the masked spectral separation of Appendix~\ref{app:masked-spectra} and the coupled multilayer pipeline of Sects.~\ref{sec:heads}--\ref{sec:refine}.

\subsection{Matrix Pencil, Windowing, and Two-Block Head Assignment}\label{app:num-freq}

\paragraph{Matrix Pencil for Eight Sources ($L=2$).}
When $r_{\rm h} = 8$, let $f(\omega) \in \C^8$ denote the Gaussian-windowed Fourier sum of the projected length differences $\nabla_n y$ with phase $e^{-\ii\omega n}$. For each of the two fastest rotary bands $j \in \{0,1\}$, assemble two $8\times 8$ matrices over the four fast bands $p \in \{0,1,2,3\}$ with matching column order over $p \neq j$ and signs $\pm$:
\begin{align*}
 X_j &= \bigl[\, f(0),\; f(\omega_j),\; (f(\pm\omega_p))_{p \neq j} \,\bigr],\\
 Y_j &= \bigl[\, f(\omega_j),\; 2f(2\omega_j),\; (f(\omega_j \pm \omega_p))_{p \neq j} \,\bigr].
\end{align*}
Shifting every column frequency by $\omega_j$ multiplies source $i$'s row by its Bessel ratio $u_{ij}$ from~\eqref{eq:bessel}. Thus, for a real mixing matrix $A \in \R^{8\times 8}$ (head directions scaled by DC amplitudes),
\begin{equation}\label{eq:pencil}
 Y_j X_j^{-1} \simeq A \diag(u_{1j}, \ldots, u_{8j}) A^{-1}.
\end{equation}
Whenever~\eqref{eq:pencil} holds exactly with invertible $X_j, A$ and distinct joint eigenvalue tuples, the shared eigenvectors determine $A$ up to scaling and permutation; we normalize column scales via $f(0)$.

\paragraph{Window Selection and Eight-Dimensional Subspace.}
Primary sweeps use four Gaussian windows $(\text{center}, \text{std})$ in prefix positions: $(2700, 230)$, $(2800, 210)$, $(2550, 215)$, and $(2730, 250)$ over $n \ge 1344$ before differencing; fallback windows use $(1980, 230)$, $(2400, 320)$, $(1800, 180)$, and $(1500, 200)$ starting at $n = 200$. An initial SVD of differences subsampled every $32$ steps retains $32$ coordinates. Stacking the real DC component with the real and imaginary parts of the four fast lines yields nine rows; normalizing these rows and taking their top $8$ right singular vectors defines the projection space for~\eqref{eq:pencil}.

\paragraph{First-Order Finite-Window Denominator Correction.}
Let $\bar{t}$ denote the window-weighted mean of $1/n$. Summing the geometric series of a harmonic at $f \neq 0$ through $n$ and $n-1$ gives a combined oscillatory denominator factor $-\ii\cot(f/2)$ at order $1/n$. Because denominators appear inverted in~\eqref{eq:profile}, we divide nonzero single lines by $1 + \ii\bar{t}\cot(f/2)$ and combination lines at $f+g \neq 0$ by
\[
 1 + \ii\bar{t}\bigl[\cot(f/2) + \cot(g/2) + \cot\bigl((f+g)/2\bigr)\bigr],
\]
leaving zero frequency untouched. This approximates leading denominator leakage without a strict finite-window remainder bound.

\paragraph{Joint Diagonalization and Rectangle Matching.}
Collect the real and imaginary parts of~\eqref{eq:pencil} for $j=0,1$ into four real matrices $\{T_j\}_{j=1}^4$. Try $16$ real combinations with weights $\cos((i+1/4)c_j)$ ($0 \le i < 16$, $c=(0.74,1.31,1.89,2.43)$), rejecting eigenvector matrices with max imaginary magnitude above $10^{-7}$ or condition number above $10^4$. For each accepted trial basis $A$, form $D_j = A^{-1}T_jA$ and $g_{j,st} = (D_j)_{tt}-(D_j)_{ss}$, and perform up to three first-order updates $A \leftarrow A(I+H)$ with $H_{ss}=0$ and $H_{st} = (\sum_j g_{j,st}(D_j)_{st})/(\sum_j g_{j,st}^2 + 10^{-20})$, halting if any $|H_{st}|>0.3$. Pick the basis minimizing the mean relative combination-frequency residual.

To assign Block-1 heads via Property~\ref{prop:rankone}, any $2\times 2$ rectangle $\{a,a'\}\times\{b,b'\}$ obeys $x_p \coloneqq C_p(a,b)C_p(a',b') = C_p(a,b')C_p(a',b) \eqqcolon y_p$ across all bands $p$. On $\{3,4\}\times\{7,8\}$, we test all $8^4$ component choices using the normalized discrepancy $\|x-y\|_2/(\|x\|_2^2+\|y\|_2^2)^{1/2}$ across the four fast bands (vanishing denominators supply no evidence), greedily select four low-residual assignments disjoint in every cell, and propagate these Block-1 labels via intersecting rectangles. At each background, left singular subspace overlap in~\eqref{eq:insmat} matches the remaining four Block-2 heads across terminals (approximately, since diagonal weights vary with $b$), followed by least-squares alignment across backgrounds. Stacking the real and imaginary parts of the recovered Block-1 query and key factors across all $4$ heads and $4$ fast bands yields $64$ columns in the span of $N(E)$, supplying the initial normalized embedding subspace $Z$ used below.

\paragraph{Initializing Slower Bands.}
Once the eight directions are separated, linearizing the log magnitude of each scalar profile about constant scores acts on a small background score $g(n)$ via
\begin{equation}\label{eq:slow}
 (\mathcal{T} g)(n) = g(n) - \frac{1}{n+1}\sum_{j=1}^n g(j)
                           - \frac{1}{n}\sum_{j=1}^{n-1} g(j),
\end{equation}
after projecting out constant and $1/n$ nuisance columns. For Block~1, each slow band forms a complex rank-one table over a rectangle; projecting out the two temporal columns of one slow band leaves at most six real row/column directions from the other three, enabling iterative separation followed by explicit cumulative-denominator correction. Since a small anchor rectangle proved unstable on two instances, we expanded it to a $12\times 12$ core ($+81$ cells) with three corrections to initialize~\eqref{eq:qkupdate}.

\subsection{Deweighting, Scale Calibration, and Two-Block Geometry Initialization}\label{app:num-insert}

\paragraph{Shared-Space Deweighting.}
After Proposition~\ref{prop:diag}, removing terminal-dependent score weights leaves one unknown common log-weight vector $t_h$ per head ($h=1,\ldots,4$), representable in at most $16$ key coordinates. Let $U_h$ be the value-contrast basis of head $h$, $H$ the centering matrix over retained tokens, and $X$ a basis built from centered score matrices and fast bands. Forming
\[
 Z(t) = \bigl[\, X,\;\; \lambda H\diag(e^{-t_1})U_1,\; \ldots,\; \lambda H\diag(e^{-t_4})U_4 \,\bigr],
\]
all columns belong to one centered $d$-dimensional feature space at the true $t$. Given rank-$d$ projectors $(P_L, P_R)$, we linearize $\diag(e^{-t_h})(I-\diag(\delta t_h))$ and minimize $\|(I-P_L)Z(t+\delta t)(I-P_R)\|_F^2$ over at most $64$ coefficients per pass (four passes with $\lambda\in\{10,40\}$), avoiding inversion of a potentially singular value-basis concatenation.

\paragraph{Fixing the Overall Response Scale.}
Let $v_h$ be the baseline direction of head $h$ and $r_n$ its scalar length coordinate. Setting $c = b$ in $a^{n-1}cb$ reproduces the baseline value contrast $D_{\ell h,b}$, so $\nu = \langle \mathcal{M}_b(b,:), v_h^\top\rangle / \|v_h\|^2 \simeq e^{s_{bb}(1)-s_{bb}(0)}$ cancels the vector direction. With $d_c = s_{bc}(1)-s_{ba}(1)$, $w_0 = e^{d_b}/\nu$, $g_j = s_{ba}(j)-s_{ba}(1)$, and $\widetilde{S}_n = w_0 + \sum_{j=1}^n \exp(g_j)$, we fit the scalar scale $\kappa$ (absorbing the minus sign of~\eqref{eq:profile}) via
\begin{equation}\label{eq:amplitude}
 r_n \simeq \kappa\,\frac{n(n+1)\exp(g_n)}{\widetilde{S}_n \widetilde{S}_{n-1}}
\end{equation}
over $129 \le n \le 4095$ using all $16$ trigonometric columns plus constant, $1/n$, and $1/n^2$ terms, followed by two corrections. The calibrated row is $-\kappa e^{-d_c}\mathcal{M}_b(c,:) \simeq (X_{\ell,a})_{c,:}V^\top O^\top L_\ell^\top B_0$; incidental slow-band estimates here are discarded as too inaccurate.

\paragraph{Interior Metric and Three-Background Embedding Radii ($L=2$).}
With full-vocabulary short strings and Block-1 feature tables available at $L=2$, we build a dedicated two-step geometry initializer before entering Proposition~\ref{prop:metric}:
\begin{enumerate}
\item \textbf{Interior Starting Metric from Short Strings:} From the $2^{13}$ short random strings used to compute $B_0$, let $X$ stack the symmetric quadratic monomials of $y/\sqrt{d}$ and let $H_0$ contain centered indicators for sequence length and last token ID. Since $y^\top (C^{-\top}C^{-1})y/d = 1 - \eps/r(x^2)^2 < 1$, projecting out $\col H_0$ and fitting $Xm + H_0 c \simeq \one$ yields a symmetric matrix $M_0$. After verifying $M_0 \succ 0$, we rescale $M_0$ so that $\max_s (y_s^\top M_0 y_s / d) = 1 - 2^{-13}$, selecting a strictly interior starting metric.

\item \textbf{Relative Embedding Radii from Three Backgrounds:} Let $Z \in \R^{v \times d}$ be a full-rank Block-1 token basis (Appendix~\ref{app:num-freq}) and $\widetilde{Z}_{2,ab} \in \R^d$ the aligned Block-2 pre-attention column across backgrounds $a \in \{3,4,5\}$. From~\eqref{eq:grid}, the exact unnormalized Block-2 input is $x_{1,ab} = E_b + U_{1,a} + F_1(z_{1,ab})$. Temporarily omitting the modest $F_1$ term gives an affine ray model,
\begin{equation}\label{eq:rays}
 \tau_{ab} \widetilde{Z}_{2,ab} \simeq T_b + u_a, \qquad a \in \{3, 4, 5\},
\end{equation}
where $T_b$ is a linear image of $E_b$ and $\tau_{ab} > 0$ is the unknown ray length. Absorbing a global translation so $u_3 = 0$ and subtracting $a=3$ from $a=4,5$ eliminates $T_b$, leaving $D_b (\tau_{3b}, \tau_{4b}, \tau_{5b})^\top \simeq (u_4^\top, u_5^\top)^\top$ with
\[
 D_b = \begin{bmatrix}
 -\widetilde{Z}_{2,3b} & \widetilde{Z}_{2,4b} & 0\\
 -\widetilde{Z}_{2,3b} & 0 & \widetilde{Z}_{2,5b}
 \end{bmatrix}.
\]
Minimizing $\sum_b \|(I - D_b D_b^+) u\|^2$ over unit $u = (u_4^\top, u_5^\top)^\top$ and back-substituting recovers an affine table $T$ (assuming a well-separated smallest eigenvalue). Letting $Q_T$ have orthonormal columns spanning $[\one, T]$, rescaling the rows of $Z$ by the true relative embedding radii $\rho$ places them inside $\col Q_T$, yielding the Schur-product eigenproblem
\begin{equation}\label{eq:eradii}
 \min_{\|\rho\|=1} \|(I - Q_T Q_T^\top)\diag(\rho) Z\|_F^2
 = \min_{\|\rho\|=1} \rho^\top \big[(I - Q_T Q_T^\top) \circ (Z Z^\top)\big] \rho.
\end{equation}
Choosing the positive sign and unit mean recovers initial relative embedding lengths to within $1.34\%$, $1.58\%$, and $1.31\%$ on two-block models A, B, and C---accurate enough to seed the metric solve, though insufficient for logit-level fidelity.
\end{enumerate}

\subsection{Path-Based SwiGLU Separation and Gate Estimation ($L=2$)}\label{sec:ffn-paths}

When calibrated replacement responses cover many terminal IDs (as in our dense $L=2$ protocol), the suffix identity~\eqref{eq:pathfit} separates blocks in \emph{reverse} order: Block~$L$ encounters only $J_L$, while Block~$\ell$ encounters $K_\ell J_\ell$.

\paragraph{Step 1: Backward Inversion of Pre-FFN States.}
Starting from $\widehat{x}_{L,ab} = \widehat{p}_{ab}$, whenever the composite fixed-point map $v \mapsto \widehat{x}_{\ell,ab} - \widehat{F}_\ell(N(v))$ (including RMSNorm $N$) is locally contractive on the working neighborhood, we step backward without new queries via fixed-point substitution:
\begin{equation}\label{eq:ffnback}
 v_{\ell,ab} = \widehat{x}_{\ell,ab} - \widehat{F}_\ell\bigl(N(v_{\ell,ab})\bigr),
 \qquad \widehat{x}_{\ell-1,ab} = v_{\ell,ab} - \widehat{U}_{\ell,a}.
\end{equation}
The dense two-block protocol takes one initial substitution from $\widehat{p}_{ab}$ using the quadratic grid estimate, then iterates with the reconstructed SwiGLU in later passes. For the active block, write $v_i = v_{\ell,ab}$, $z_i = N(v_i)$, and $r_i = r(v_i)$.

\paragraph{Step 2: Linearizing the Insertion Jacobian via Two Rank-One Corrections.}
Let $B[z] \in \R^{d\times d}$ have $k$-th row $(B_k z)^\top$. The Jacobian of $v \mapsto v + B(N(v),N(v))$ is $J_i^B = I + \frac{2}{r_i} B[z_i](I - z_i z_i^\top / d)$. From~\eqref{eq:pathfit}, our measurements obey $M_i = \Pi_i T_i \simeq \Pi_i K_i J_i A$, where $K_i = K_{\ell,i}$ is the estimated suffix ($K_{L,i} = I$ for the last block) and $A$ is initialized with $J_i = I$. Given current estimates $(\bar{B}, \bar{A})$, filling the dropped radial direction $(I-\Pi_i)$, undoing $K_i$, and restoring the rank-one RMSNorm derivative term linearizes the data in $[1,\, 2 z_i^\top / r_i]$:
\begin{align}
 \widetilde{M}_i
 &= K_i^{-1}\!\left[M_i + (I - \Pi_i) K_i J_i^{\bar{B}} \bar{A}\right]
    + \frac{2}{d r_i} \bar{B}[z_i] z_i z_i^\top \bar{A} \nonumber\\
 &\simeq A + \sum_{j=1}^d \frac{2 (z_i)_j}{r_i}\, B[e_j] A .
 \label{eq:ffnlift}
\end{align}
This identity is exact for the quadratic model under exact fills and measurements; in practice it absorbs errors from fills, the omitted odd part, and $K_i^{-1}$.

\paragraph{Step 3: Symmetric Sylvester Extraction.}
Regressing $\{\widetilde{M}_i\}$ on $[1,\, 2 z_i^\top/r_i]$ updates $A$ and returns $d$ coefficient matrices $\{B[e_j]A\}$, whose $k$-th rows stack into $D_k \simeq B_k A$. Minimizing $\|HA - D_k\|_F^2 + \lambda\|H - S\|_F^2$ over symmetric $H$ (regularized toward the grid prior $S$ from~\eqref{eq:ffngrid}) yields the Sylvester equation
\begin{equation}\label{eq:ffnsyl}
 H A A^\top + A A^\top H + 2\lambda H = D_k A^\top + A D_k^\top + 2\lambda S,
\end{equation}
solved in closed form in an eigenbasis of $AA^\top$ by dividing entry $(i,j)$ by $\mu_i + \mu_j + 2\lambda$. We run three passes per block with $\lambda = 10^{-3}\operatorname{tr}(AA^\top)/d$.

\paragraph{Step 4: Path-Based Gate Estimation ($L=2$).}
In the dense two-block protocol, the odd SwiGLU component also perturbs the calibrated insertion paths~\eqref{eq:pathfit}. Assigning $g = s\alpha$ contributes the odd term $c u v \tanh(su/2)$, whose $z$-derivative divided by $s$ is
\begin{equation}\label{eq:ffngate}
 c \left[
 \frac{\tanh(s u / 2)}{s}(v\alpha + u\beta)
 + \frac{u v}{2}\bigl(1 - \tanh^2(s u / 2)\bigr)\alpha
 \right]^\top,
\end{equation}
with continuous $s=0$ limit $c(uv\alpha + \frac{1}{2}u^2\beta)^\top$ (swapping $\alpha \leftrightarrow \beta$ gives the competing column). Right-multiplying~\eqref{eq:ffngate} by $DN(v_i)A$, we apply $K_i^{-1}$ to the unprojected data, project both sides orthogonally to $K_i^{-1}\widehat{p}_i$, subtract the quadratic prediction, and regress out constant, $z_i/r_i$, background effects, and the residual component parallel to each predicted response. A first ridge solve (penalty $10^{-6}$ times mean Gram diagonal) with $s=0$ columns estimates $2m = 352$ coefficients; after updating $A$, we recompute columns at the estimated scales via~\eqref{eq:ffngate}, solve again, retain the orientation with larger $|\widehat{s}|\cdot\|\text{column}\|$ in each pair, refit the $176$ surviving scales, and clip $|\widehat{s}|$ to $[0.1, 3]$ times the median magnitude.

\subsection{Two-Block Refinement, Finite-Length Expansion, and Float32 Rounding}\label{app:num-round}

\paragraph{Two-Block Grid and Two-Band QK Refinement.}
In the dense two-block runs, inner grid solves operate on a $128\times 128$ subgrid while freezing both FFN input grids (summing only direct differentials $b_\ell$) and replacing $\mathcal{P}$ in~\eqref{eq:cg} with the positive semidefinite operator $(\Dbl \mathcal{P} \Dbl)^2$. Because double centering $\Dbl$ and cell-wise radial projection $\mathcal{P}$ do not commute in general, this combined weighting eliminates additive row and column shifts while attenuating---rather than strictly annihilating---terminal radial errors. Inputs are refreshed between inner solves, with later passes initializing~\eqref{eq:ffnback} at the forward prediction~\eqref{eq:serialff} and running nine fixed-point substitutions. For rotary score refinement, two bands are updated at a time per head: letting $M_i$ map real factor increments to the four coefficient changes and $R_i$ retain the four corresponding columns of~\eqref{eq:wide} after projecting out the other twelve rotary columns plus constant, $1/n$, and $1/n^2$ nuisance terms (with projected residual $t_i$), pooling solves
\begin{equation}\label{eq:qkupdate}
 \left(\sum_i M_i^\top R_i^\top R_i M_i + \lambda I\right)\delta
 = \sum_i M_i^\top R_i^\top t_i.
\end{equation}
The full two-block refinement runs $20$ outer rounds: $10$ initial rounds, $4$ rounds adding the nine-step FFN inversion, and $6$ final rounds with target length gaps of $64$ for QK and $48$ for VO selected from the already-collected lengths (yielding realized two-block QK gaps with minimum $38$, median $68$, and maximum $123$).

\paragraph{Finite-Length Block-2 Moment Expansion.}
In Sect.~\ref{sec:refine-qk}, the candidate's Block-2 query varies with $n$. Writing its score coefficients as $c + \delta_n$ and $w_j' = \exp(c^\top f_j)$, we precompute $A_n=\sum_{j\le n} w_j'$, $B_n=\sum_{j\le n} w_j' f_j$, and $C_n=\sum_{j\le n} w_j' f_j f_j^\top$ ($136$ lower-triangular entries) to expand
\[
 \sum_{j=1}^n \exp\!\bigl((c+\delta_n)^\top f_j\bigr)
 = A_n + B_n^\top \delta_n + \frac{1}{2}\delta_n^\top C_n \delta_n + R_n,
\]
with $|R_n| \le A_n e^{t_n} t_n^3 / 6$ ($t_n = \max_{j\le n} |\delta_n^\top f_j|$), evaluating the finite self-score separately. All moments belong strictly to the candidate.

\paragraph{Wide-Gap Trade-Off and Float32 Rounding.}
Differencing $m = n - k$ and $n$ amplifies rounding noise as $O((n+1)(n-k+1)/k)$. We use the harmonic mean of $m+1$ and $n+1$ for nuisance columns in~\eqref{eq:qkupdate}, and $a+b$, $a^2+ab+b^2$ ($a=1/(m+1)$, $b=1/(n+1)$) in the two-block value regression. Wider gaps cut rounding amplification as $1/k$ while attenuating pure oscillations of frequency $\omega$: for an unweighted average of $k$ consecutive steps, the exact attenuation factor is $|\sin(k\omega/2)/(k\sin(\omega/2))|$; under our length-factor normalization, step weights vary slowly with position, so this Dirichlet formula holds approximately in the regime $k \ll n$.

\begin{table}[!htbp]
\caption{Relative error induced by rounding reconstructed logits to float32 prior to differencing across gaps $k$ (ranges over two-block targets A, B, and C against each gap's float64 reference). The rightmost column subtracts the length mean for each terminal ID.}\label{tab:round}
\centering\small
\begin{tabular}{@{}rrr@{}}
\toprule
Gap $k$ & Relative error & Relative error after centering\\
\midrule
1 & $47.17$--$49.66\%$ & $18.1$--$24.5\times$\\
16 & $2.98$--$3.15\%$ & $1.54$--$1.81\times$\\
64 & $0.736$--$0.778\%$ & $45.0$--$54.0\%$\\
256 & $0.174$--$0.184\%$ & $13.5$--$19.6\%$\\
1024 & $0.0337$--$0.0357\%$ & $5.13$--$8.46\%$\\
\bottomrule
\end{tabular}
\end{table}

Table~\ref{tab:round} evaluates float32 rounding on $64$ terminal IDs ($a=3$, $n=3072,3080,\ldots,4088$) by reconstructing full logits from $B_0$, rounding to float32, casting back to float64, and comparing scaled differences against unrounded float64 references. The centered oscillatory signal---which carries rotary frequency information---is far more vulnerable to rounding.

\section{Query Ledger, Archive Audits, and Per-Target Evidence}\label{app:evidence}

\subsection{Exact Query Ledger and Resource Scaling}\label{app:ev-ledger}

Table~\ref{tab:cost} summarizes the logical query counts by family in $2^{xx}$ notation; the exact integer derivations follow below.

\begin{table}[!htbp]
\caption{Logical query budget per model in $2^{xx}$ notation (distinct complete token sequences added by each family in order, together with totals before deduplication across batches; rounded to two decimal places). At $L=2$, models A, B, and C vary slightly in adaptive replacement counts but all round to $2^{24.84}$ replacements, $2^{25.19}$ distinct queries, and $2^{25.20}$ pre-deduplication queries. At $L=3,6$, the readout basis $B_0$ is estimated directly from the sweeps and replacements with zero extra short-string queries.}\label{tab:cost}
\centering\small
\setlength{\tabcolsep}{3pt}
\begin{tabular*}{\linewidth}{@{\extracolsep{\fill}}lrrr@{}}
\toprule
Query family & $L=2$ & $L=3$ & $L=6$\\
\midrule
Length sweeps ($a^n b$) & $2^{22.85}$ & $2^{16.00}$ & $2^{16.00}$\\
Short random strings & $2^{12.99}$ & $0$ & $0$\\
Terminal grid & $2^{17.54}$ & $2^{16.81}$ & $2^{16.81}$\\
Single replacements ($a^{n-1}cb$) & $2^{24.84}$ & $2^{18.03}$ & $2^{18.57}$\\
Calibration endpoints & $2^{18.81}$ & $2^{19.75}$ & $2^{19.75}$\\
\midrule
\textbf{Distinct total} & $\bm{2^{25.19}}$ & $\bm{2^{20.34}}$ & $\bm{2^{20.47}}$\\
Before deduplication & $2^{25.20}$ & $2^{20.35}$ & $2^{20.48}$\\
\bottomrule
\end{tabular*}
\end{table}

\paragraph{Compact Multilayer Protocol ($L=3, 6$).}
Distinct complete token sequences are counted per model (with exact integer derivations alongside the $2^{xx}$ values reported in Table~\ref{tab:cost}):
\begin{enumerate}
\item \textbf{Length Sweeps ($2^{16.00}$):} For $a \in \{3,4,5,6\}$ and $b \in \{7,8,9,10\}$, all $4{,}096$ lengths ($0 \le n \le 4{,}095$) give $16 \cdot 4{,}095 + 4 = 65{,}524 \approx 2^{16.00}$ distinct strings after merging the four $n=0$ singletons.
\item \textbf{Single Replacements ($2^{18.03}$ at $L=3$; $2^{18.57}$ at $L=6$):} Inserting $c \in \{0,\ldots,95\}$ ($c \neq a$, since $c=a$ duplicates the sweep) at $176$ lengths ($L=3$) or $256$ lengths ($L=6$) across all $16$ anchor pairs adds $16\cdot 95\cdot 176 = 267{,}520 \approx 2^{18.03}$ or $16\cdot 95\cdot 256 = 389{,}120 \approx 2^{18.57}$ strings.
\item \textbf{Terminal Grid ($2^{16.81}$):} Querying backgrounds $0$--$63$ and $96$--$255$ ($224$ backgrounds), all $256$ terminals, and $n \in \{2047, 4095\}$ adds $224\cdot 256\cdot 2 - 32 = 114{,}656 \approx 2^{16.81}$ new strings.
\item \textbf{Calibration Endpoints ($2^{19.75}$):} Across $4{,}096$ pairs, $108$ adjacent differences span $884{,}736$ endpoints; $216$ already appear in the sweeps, and $3{,}583$ of the remaining endpoints (after excluding sweep overlaps) coincide with the terminal grid, adding $880{,}937 \approx 2^{19.75}$ new strings.
\end{enumerate}
Summing these four families gives $2^{20.34}$ ($1{,}328{,}637$) distinct queries ($2^{31.41}$ input tokens) per model at $L=3$, and $2^{20.47}$ ($1{,}450{,}237$) distinct queries ($2^{31.55}$ input tokens) per model at $L=6$ (pre-deduplication totals $2^{20.35}$ and $2^{20.48}$, respectively).

\paragraph{Dense Two-Block Protocol ($L=2$).}
Distinct totals for A, B, and C are $38{,}287{,}604$ ($2^{25.190}$), $38{,}327{,}129$ ($2^{25.192}$), and $38{,}177{,}189$ ($2^{25.186}$), all rounding to $2^{25.19}$ queries per model (pre-deduplication totals $38{,}540{,}544$, $38{,}578{,}944$, and $38{,}431{,}744$, all rounding to $2^{25.20}$):
\begin{enumerate}
\item \textbf{Length Sweeps ($2^{22.85}$):} Three background and three terminal anchors ($3\cdot 255 + 3\cdot 252 = 1{,}521$ off-diagonal pairs), plus $81$ extra cells of the $12\times 12$ calibration rectangle and $256$ balanced pairs ($6$ overlapping), yield $1{,}852$ families over $0 \le n \le 4{,}095$, costing $1{,}852\cdot 4{,}095 + 256 = 7{,}584{,}196 \approx 2^{22.85}$ queries.
\item \textbf{Short Random Strings ($2^{12.99}$ new):} Drawing $1{,}024$ strings at each length in $\{2,3,5,9,13,17,23,32\}$ ($2^{13} = 8{,}192$ draws) yields $8{,}185$ distinct strings, of which $28$ already occur in the sweeps, adding $8{,}157 \approx 2^{12.99}$ new queries.
\item \textbf{Terminal Grid ($2^{17.54}$ new):} Querying $n \in \{2047, 3071, 4095\}$ across all $256^2$ pairs adds $3(256^2 - 1{,}852) = 191{,}052 \approx 2^{17.54}$ queries.
\item \textbf{Single Replacements ($2^{24.84}$ new):} Three insertion backgrounds ($255$ terminals each) plus balanced pairs take the deduplicated union of adaptively selected lengths and their predecessors. Each unique $(\text{family}, n)$ slot adds $255$ queries: $(89{,}325 + 28{,}836 - 340)\cdot 255 = 30{,}044{,}355$ ($2^{24.841}$) for A, and $117{,}976\cdot 255 = 30{,}083{,}880$ ($2^{24.843}$) and $117{,}388\cdot 255 = 29{,}933{,}940$ ($2^{24.835}$) for B and C.
\item \textbf{Calibration Endpoints ($2^{18.81}$ new):} Twelve groups of $256$ pairs query $155$ distinct lengths from $78$ adjacent pairs in $[95, 4095]$; of $476{,}160$ records, $459{,}844 \approx 2^{18.81}$ are unseen (another twelve diagnostic groups are excluded).
\end{enumerate}

\paragraph{Computational Resource Scaling.}
In the dense protocol, query cost scales as $O(v)$ times the number of selected replacement slots, while the terminal grid scales as $O(v^2)$ at fixed lengths. On the estimator side, the dense metric~\eqref{eq:metric} has $d(d+1)/2 + 1$ unknowns, the joint quadratic regression~\eqref{eq:ffngrid} has $L d(d+1)/2$ columns over $224\cdot 256$ rows, and~\eqref{eq:cg} uses matrix-free products because each grid cell emits $d$ coordinates. We report logical query counts and archive sizes without claiming a controlled end-to-end wall-clock benchmark including live oracle inference.

\subsection{Archive Integrity and Replay Audits}\label{app:ev-archive}

\paragraph{Two-Block Archive and Metadata Audit.}
The replay archive comprises $8{,}693$ files ($59.27$~GB), with checksums for all $8{,}676$ captured data files matching their acquisition records (remaining files hold plans, bases, and support metadata). While the estimator uses only observed coordinates and public architecture constants, the collector, estimator, and evaluator shared a research environment without OS-level isolation. Because an early acquisition plan stored initialization seeds as metadata (while the frequency stage read only the family list and file digest), we stripped both seed metadata and $1{,}024$ early held-out rows and recomputed through head assignment; all $41{,}118$ arrays across $4{,}569$ files matched bit-for-bit. For reproducibility, two-block targets A, B, and C correspond to seeds \texttt{20261214}, \texttt{20261215}, and \texttt{20261216} (never used to regenerate weights inside the estimator). A spot check of $74$ archived strings per model ($222$ checks total) against unoptimized full forward passes yielded a maximum row-wise relative discrepancy of $2.393\times 10^{-15}$.

\paragraph{Solver and Replay Audits.}
For the three-block solver, we recorded digests of all $30$ source files and audited file-access logs to confirm that neither reference weights nor evaluation scores were read during reconstruction. At $L=6$, two independent replays on models~B and~C reconstructed projected differences, zeroed reserved observations, and ran all $14$ solver stages without old estimates or target scores:
\begin{itemize}
\item On six-block model~B, the replayed export matched all $334{,}656$ scalar entries of the original export identically.
\item On six-block model~C, we additionally enforced reusing the first observed answer for every repeated sequence; across the $7{,}939$ redundant observation rows (spanning $7{,}924$ distinct repeated strings), $1{,}776$ rows shifted slightly due to floating-point rounding differences across equivalent collector paths. We report this deduplicated replay separately: its exported checkpoint achieved short and long relative logit errors of $3.718\times 10^{-9}$ and $3.886\times 10^{-9}$, still with $100\%$ top-1 agreement.
\end{itemize}
Because the original profile archives stored projected differences, individual endpoint logits cannot generally be inferred from them. All runs executed in a shared research environment without OS-level isolation.

\subsection{Two-Block Held-Out Test Suite}\label{app:ev-eval}

Ordinary random strings ($1{,}700$ per model) span lengths 4, 6, 10, 15, 24, 48, 96, 192, 384, 768, 1536, 3072, and 4096, and structured families ($220$ each) span lengths 16, 128, 512, 2048, and 4096. Every ordinary and length-$6$ test string contains at least four distinct IDs, excluding all sweeps and single replacements. The ordinary suite is shared across A, B, and C, while length-$6$ small-margin strings are screened separately per frozen candidate.

\subsection{Per-Target Breakdown and Additional Two-Block Trials}\label{app:permodel}

Table~\ref{tab:individual} lists per-model relative Frobenius errors across all nine models (three per depth, using one global orthogonal alignment across all blocks of each model). Notice that a single worse block inside a model does not necessarily degrade ordinary logit accuracy---for instance, three-block model~B exhibits the largest $M^{QK}$ block error at $L=3$ ($30.2\times 10^{-9}$) yet achieves the smallest short-test logit error ($1.893\times 10^{-9}$).

\begin{table}[!htbp]
\caption{Per-model relative Frobenius errors across all nine models (three per depth). Multiply each entry by the power of ten above its column. Attention columns report the worst block per model. ``Last'' denotes ordinary two-block or short unseen deeper-model tests; ``Long'' denotes the all-position long-string test.}\label{tab:individual}
\centering\small
\setlength{\tabcolsep}{3pt}
\begin{tabular*}{\linewidth}{@{\extracolsep{\fill}}ccrrrrrr@{}}
\toprule
 & & \multicolumn{2}{c}{$\times 10^{-12}$} & \multicolumn{4}{c}{$\times 10^{-9}$}\\
\cmidrule(lr){3-4}\cmidrule(lr){5-8}
$L$ & Model & $E$ & $W$ & $M^{QK}$ & $P$ & Last & Long\\
\midrule
2 & A & 570 & 0.467 & 18.0 & 3.00 & 1.703 & ---\\
  & B & 609 & 0.450 & 14.6 & 2.67 & 1.615 & ---\\
  & C & 690 & 0.489 & 15.2 & 2.80 & 1.615 & ---\\
\midrule
3 & A & 2.58 & 1.01 & 19.5 & 5.45 & 1.953 & 1.534\\
  & B & 47.8 & 0.994 & 30.2 & 5.50 & 1.893 & 1.689\\
  & C & 2.56 & 0.821 & 19.5 & 5.26 & 1.936 & 1.473\\
\midrule
6 & A & 10.3 & 2.28 & 74.9 & 12.6 & 3.660 & 3.138\\
  & B & 2.63 & 2.46 & 67.8 & 11.7 & 3.680 & 3.463\\
  & C & 2.36 & 2.25 & 65.6 & 11.4 & 3.654 & 3.594\\
\bottomrule
\end{tabular*}
\end{table}

\begin{samepage}
\paragraph{Additional Two-Block Trials Under Evolving Solvers.}
Three separate batches evaluated fresh random two-block targets under a solver version fixed prior to each batch, using a strict pass criterion: ordinary relative logit error $\le 10^{-7}$, all ten aggregate parameter errors $\le 10^{-6}$, and all $352$ SwiGLU gates recovered with the correct role and sign. Batch~1 (initial version) passed $2/3$; Batch~2 (signed gate substitution) passed $1/3$; and Batch~3 (fixed detection and correction rules for suspect neuron pairs) passed $3/3$ without triggering the pair-repair branch. Ordinary top-1 winner changes across the $7{,}080$ tests per batch were $2$, $23$, and $0$, respectively. These counts include first-pass failures without retrospective repairs and are reported separately from the nine main models because the solver evolved between batches.
\end{samepage}

\end{document}